\documentclass[10pt]{article}
\usepackage[a4paper,hmargin=0.82in,vmargin=24.558mm]{geometry}
\usepackage[T1]{fontenc}
\usepackage{lmodern}
\usepackage{microtype}
\usepackage{amsmath,amssymb,amsthm,mathtools,array}

\usepackage{etoolbox}
\usepackage{enumitem}
\usepackage{placeins,needspace}
\newlist{mathparts}{enumerate}{1}
\setlist[mathparts]{label=\textup{(\roman*)},align=right,
  leftmargin=2.1em,labelwidth=1.75em,labelsep=.35em,
  itemindent=0pt,listparindent=0pt,topsep=2pt,itemsep=1pt,
  parsep=0pt,partopsep=0pt,beginpenalty=10000}
\newcommand{\parthead}[1]{\textnormal{\bfseries #1}}
\newcommand{\remparthead}[1]{\textnormal{\itshape #1}}
\usepackage[table]{xcolor}
\usepackage{tikz}
\usetikzlibrary{arrows.meta,calc,cd} \definecolor{inkFig}{HTML}{243648}
\definecolor{blueFig}{HTML}{205E86} \definecolor{orangeFig}{HTML}{A6491C}
\definecolor{lightFig}{HTML}{D8E2E9} \definecolor{quietFig}{HTML}{344656}
\tikzset{plate/.style={x=1cm,y=1cm,line cap=round,line join=round, font=\small,text=inkFig,draw=inkFig},
  head/.style={font=\bfseries\small,text=black,anchor=west,inner sep=0pt}, lab/.style={font=\small,inner sep=2pt}, minor/.style={font=\footnotesize,inner sep=2pt,text=quietFig},
  leader/.style={draw=quietFig,thin},ruleline/.style={draw=lightFig,thin}, vec/.style={-{Stealth[length=5pt,width=4pt]},draw=quietFig,thin},
  bluepath/.style={draw=blueFig,line width=1.05pt}, rustpath/.style={draw=orangeFig,line width=1.05pt}}
\newcommand{\modularsphere}[4]{%
 \foreach \j in {0,...,52}{
  \pgfmathsetmacro{\u}{\j/52}
  \pgfmathsetmacro{\tone}{3+65*(1-\u)^2}
  \fill[blueFig!\tone] ({#1-.33*#3*\u},{#2+.39*#4*\u})
       ellipse ({#3*(1-.97*\u)} and {#4*(1-.97*\u)});}
 \draw[blueFig,line width=.55pt] (#1,#2) ellipse (#3 and #4);}
\tikzset{hiddenMtwo/.style={orangeFig,line width=1.35pt,line cap=round,dash pattern=on 0pt off 2.4pt}}

\colorlet{refblue}{blue!65!black}
\colorlet{tabshade}{black!6}
\colorlet{correspondenceshade}{black!5}
\usepackage[colorlinks=true,urlcolor=refblue,citecolor=refblue,linkcolor=refblue,linktoc=page,bookmarksdepth=2]{hyperref}
\newtheorem{thm}{Theorem}[section]\newtheorem*{maincorrespondence}{Main Correspondence}
\newsavebox{\correspondencebox}
\newenvironment{correspondencepanel}{%
  \par\noindent\begingroup\setlength{\fboxsep}{7pt}%
  \begin{lrbox}{\correspondencebox}\begin{minipage}{\dimexpr\linewidth-2\fboxsep\relax}%
}{%
  \end{minipage}\end{lrbox}\colorbox{correspondenceshade}{\usebox{\correspondencebox}}\endgroup\par\smallskip%
}
\newtheorem{cor}[thm]{Corollary}
\newtheorem{prop}[thm]{Proposition}
\newtheorem{lem}[thm]{Lemma}
\theoremstyle{remark}
\newtheorem{rem}[thm]{Remark}
\theoremstyle{plain} 
\newcommand{\Z}{\mathbb Z}
\newcommand{\F}{\mathbb F}
\newcommand{\red}{\widetilde}
\newcommand{\EO}{\mathrm{EO}(2)}
\newcommand{\KU}{\mathrm{KU}}
\newcommand{\ch}{\operatorname{ch}}
\newcommand{\ev}{\operatorname{ev}}

\newcommand{\Rtr}{\operatorname{tr}_{\!R}}
\AtBeginDocument{\let\plainEqref\eqref\renewcommand{\eqref}[1]{\textcolor{refblue}{\plainEqref{#1}}}}

 \hypersetup{bookmarksopen=true,bookmarksopenlevel=0,pdftitle={Elliptic cohomology at the M2–M5 intersection},
pdfauthor={Hisham Sati}, pdfsubject={Elliptic cohomology, Real transfer, M-string elliptic genera and level-three modular forms},
pdfkeywords={Elliptic cohomology, Real Johnson-Wilson theory, equivariant transfer, M-strings, elliptic genera, modular forms, Wilson surfaces}}
\title{Elliptic cohomology at the M2--M5 intersection}
\author{Hisham Sati\\[3pt]
\small Mathematics, Division of Science, and Center for Quantum and Topological Systems,\\
\small New York University Abu Dhabi, Abu Dhabi, UAE\\
\small Courant Institute of Mathematical Sciences, New York University, New York, NY, USA
\\
\small 
\href{mailto:hsati@nyu.edu}{hsati@nyu.edu}
 }
\date{}
\begin{document}
\setlength{\abovecaptionskip}{4pt}
\setlength{\belowcaptionskip}{0pt}
\setlength{\textfloatsep}{10pt plus 2pt minus 2pt}
\setlength{\intextsep}{8pt plus 2pt minus 2pt}
\AtBeginEnvironment{figure}{\setlength{\abovecaptionskip}{3pt}\setlength{\belowcaptionskip}{0pt}}
\lefthyphenmin=2 \righthyphenmin=3 \widowpenalty=3500
\clubpenalty=3500 \displaywidowpenalty=3500
\addtolength{\skip\footins}{4pt}
\maketitle\vspace{-0.6em}
\begin{abstract}
Igor Kriz and the author \cite{KS} showed that the vanishing of the Diaconescu--Moore--Witten anomaly in type IIA string theory and compactified M-theory is equivalent to the orientability of spacetime with respect to complex-oriented elliptic cohomology. They defined an elliptic cohomology correction to the type IIA partition function and proposed that it describes interactions between M2-branes and M5-branes in the M-theory limit.
We give an explicit realization of this proposal by identifying a lattice of degree-ten elliptic cohomology coefficients on the spacetime side with modular forms extracted from protected M-string indices on the worldsheet.
\end{abstract}
\begingroup
\begin{quotation}

\end{quotation}
\endgroup

\begingroup
\setcounter{tocdepth}{1}
\makeatletter
\renewcommand*\l@section{\vskip 3pt\@dottedtocline{1}{0em}{2.2em}}
\makeatother
\begin{quotation}
\tableofcontents
\end{quotation}
\endgroup

\clearpage
\section{Introduction}\label{sec:introduction}
More than two decades ago, Kriz and the author \cite{KS} proposed an elliptic refinement of the type IIA partition function motivated by anomaly cancellation. They suggested that this refinement captures interactions between M2-branes and M5-branes in the M-theory limit. An M2-brane suspended between parallel M5-branes gives rise to a string on their worldvolume, called an M-string. The subsequent computation of its elliptic genus with twists preserving two-dimensional $(2,0)$ supersymmetry \cite{Mstrings} allows us to test the proposal by comparing spacetime coefficients with protected worldsheet observables.

\medskip\noindent\textit{Which features of the spacetime elliptic refinement can we recover from the M-string elliptic genus?}

\smallskip 
\begin{figure}[htbp]
\centering
\begin{tikzpicture}[plate, scale=0.9]
\node[head] at (.05,3.65) {(a) Suspended membranes};
\node[head] at (8.7,3.65) {(b) Worldsheet index};
\draw[ruleline] (8,0.1)--(8,3.77);
\foreach \x in {0.65,5.95}{
 \path[fill=blueFig!9,draw=blueFig,line width=.6pt] (\x,.48)--++(1.09,.54)--++(0,2.06)--++(-1.09,-.54)--cycle;
 \foreach \t in {.25,.55,.85}{\draw[blueFig!18,very thin] (\x+\t,.48+.495*\t)--++(0,2.06);}
}
\foreach \y in {.88,1.65}{
 \path[fill=orangeFig!17,draw=orangeFig!90] (.85,\y)--++(.69,.34)--++(5.30,0)--++(-.69,-.34)--cycle;
 \draw[orangeFig,line width=1.5pt] (.85,\y)--++(.69,.34);
 \fill[blueFig!20] (5.95,\y)--++(.20,0)--++(.69,.34)--++(-.89,0)--cycle;
 \draw[blueFig,line width=.6pt] (5.95,\y)--++(0,.34);
 \foreach \t in {.25,.55,.85}{
   \draw[blueFig!32,very thin] (5.95+\t,\y+.34)--(5.95+\t,{\y+.34*(\t-.2)/.69});}
 \draw[hiddenMtwo] (6.15,\y)--++(.69,.34);
}
\node[minor] at (1.16,3.2) {M5}; \node[minor] at (6.53,3.2) {M5};
\node[lab] at (3.88,2.55) {two M2 sheets};
\draw[leader] (3.9,2.36)--(4.16,1.87);
\draw[<->,inkFig,semithick] (1.25,.28)--(6.50,.28);
\node[minor,below] at (3.87,.26) {fivebrane separation};
\begin{scope}[shift={(11.45,1.88)}]
\draw[inkFig,line width=28.6pt] (0,0) ellipse (1.55 and .79);
\foreach \i in {0,...,44}{
 \pgfmathsetmacro{\u}{\i/44}
 \pgfmathsetmacro{\tone}{8+60*(1-\u)^2}
 \pgfmathsetlengthmacro{\tube}{(1-.96*\u)*27.8pt}
 \draw[blueFig!\tone,line width=\tube] ({-.08*\u},{.26*\u}) ellipse (1.55 and .79);}
\draw[blueFig,line width=1.05pt] (0,.422) ellipse (1.55 and .79);
\draw[orangeFig,densely dashed,line width=.65pt]
 plot[domain=130:310,samples=55,variable=\t]
 ({1.096+.347*cos(\t)},{-.559-.177*cos(\t)+.422*sin(\t)});
\draw[orangeFig,line width=1.15pt]
 plot[domain=-50:130,samples=55,variable=\t]
 ({1.096+.347*cos(\t)},{-.559-.177*cos(\t)+.422*sin(\t)});
\end{scope}
\node[lab,text=blueFig] at (9.05,2.98) {$A$};
\draw[leader] (9.25,2.90)--(10.06,2.65);
\node[lab,text=orangeFig] at (13.75,1.15) {$B$};
\draw[leader] (13.55,1.22)--(12.86,1.36);
\node[minor,align=center] at (11.45,.27) {spatial cycle $A$ \quad temporal cycle $B$};
\end{tikzpicture}
\caption{\footnotesize (a) Two M2-branes suspended between parallel M5-branes give string charge two. Their boundaries run along the common spatial string direction. Dots mark segments seen through the right M5-brane. (b) The Euclidean worldsheet torus carries spatial cycle $A$ and temporal cycle $B$.}\label{fig:branes}
\end{figure}
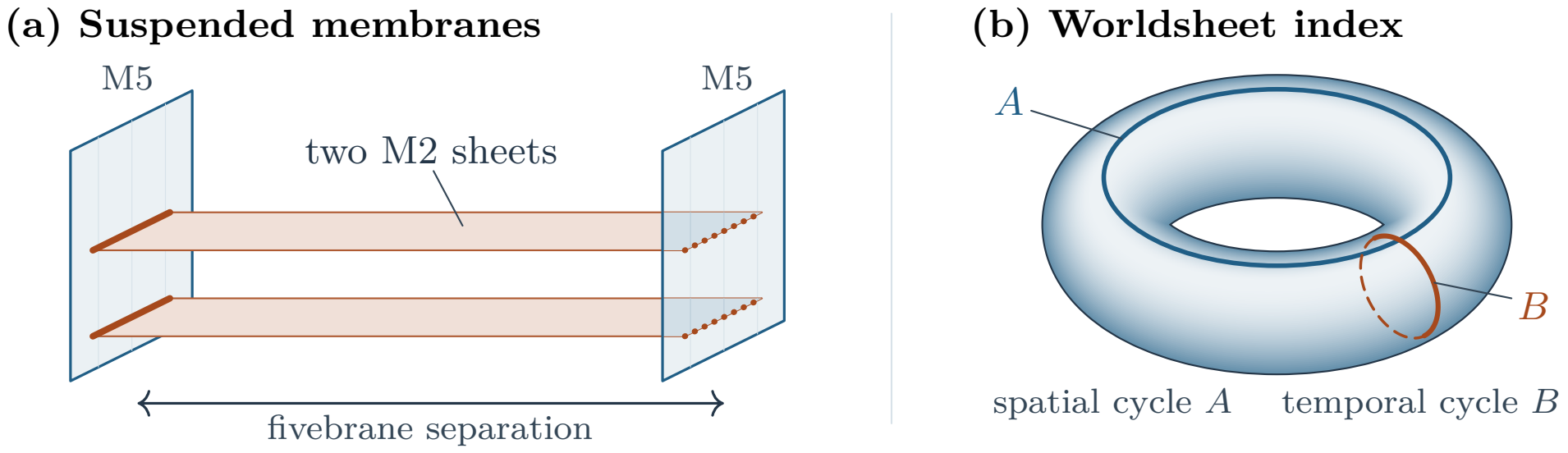

 \smallskip 
Pairing elliptic cohomology classes with the spacetime fundamental class gives coefficients that we compare with modular forms extracted from the M-string elliptic genus.

\vspace{-1mm} 
\paragraph{Cohomological setting.}
For spin spacetime the vanishing of the integral Stiefel--Whitney class $W_7(TX)$ motivates elliptic refinement \cite{KS,KSMod,KSIIB}; see \cite{SatiIgorFest} for a survey of context and perspective. For String backgrounds, the Witten genus refines the M5 anomaly polynomial $I_8$ in the M-theory one-loop term \cite[\S\S~2.2--2.3]{SatiE8String}. A related perspective is M-brane charge quantization in cohomotopy under Hypothesis H \cite[\S\S~2.8 and 3.8]{SSMf}.
We work with uncompleted Johnson--Wilson theory $E=E(2)$, the standard $2$-typical orientation and Real Hazewinkel lifts \cite[Rem.~3.1 and Def.~3.4]{Banerjee}, in the conventions of \cite[Appendix~B]{KS}. 

\smallskip  
In generalized cohomology, the coefficients are the cohomology classes of a point. We use homological grading, $E_d=E^{-d}(\mathrm{pt})$. Thus integrating a degree-zero class over a closed $E$-oriented ten-manifold gives an element of $E_{10}$.
The base ring $\Z_{(2)}$ consists of rational numbers with odd denominator, so we can divide by any odd integer while retaining information modulo two. The Hazewinkel generators $v_1,v_2$ determine the graded coefficient ring $E_*$. The invertible class $v_2$ gives periodicity of degree six, and the ratio $t=v_1^3/v_2$ has degree zero. The coefficient ring and its degree-zero subring $R$ are
\[
 E_*=\Z_{(2)}[v_1,v_2^{\pm1}],\quad |v_1|=2,\quad |v_2|=6,\quad R:=E_0=\Z_{(2)}[t],\quad t=v_1^3/v_2.
\]
Since our spacetime is ten-dimensional, integration of a degree-zero class gives a coefficient 
in $E_{10}$. To describe these coefficients, note that a monomial $v_1^av_2^b$ has
degree $2a+6b$. Thus degree ten requires $a+3b=5$, and every
such monomial is a multiple of $v_1^2v_2$ by a nonnegative
power of $t=v_1^3v_2^{-1}$. Consequently, each degree-ten coefficient has a unique expression $v_1^2v_2 f(t)$ with $f\in R$, and 
\[
 E_{10}=v_1^2v_2 R,\qquad
 v_1^2v_2t^{n-1}=v_1^{3n-1}v_2^{2-n},\quad n\geq1.
\]
These monomials form the basis used in the Real transfer
calculation of \cite[Eq.~(4.2) and after Eq.~(4.5)]{KS}.
The parameter $t$, denoted by $q$ in \cite{KS}, is distinct
from the worldsheet Fourier variable $q=e^{2\pi i\tau}$.

\smallskip
To isolate the contribution of the fluxes to the partition function, we choose a  
background on which the gravitational contribution is trivial and the
individual flux pairings can be evaluated explicitly. Our \emph{unit probe} is
$X=C\times S_A^4\times S_B^4$ (as in \cite{SatiCorners}).
We take a degree-one line bundle $\mathcal L_C$ on the elliptic curve $C$ and an $\mathrm{SU}(2)$ instanton bundle $V_i$ of charge one on each sphere $S_i^4$. Subtracting trivial bundles of the same rank gives the $K$-theory charges $x_A=(\mathcal L_C-1)(V_A-2)$ and $y_B=V_B-2$, with multiplication induced by tensor product. The Chern characters of $x_A,y_B$ start in degrees six and four, so their product contributes in degree ten.

\smallskip
The phase $\Omega$ entering the partition function need not be multiplicative under addition 
of fluxes. The \emph{polarization sign} measures this failure of
multiplicativity \cite{DMW,KS},
\[
 \varepsilon_{\rm pol}(x_A,y_B)
 =\frac{\Omega(x_A+y_B)}{\Omega(x_A)\Omega(y_B)}
 =(-1)^{\operatorname{ind}(D_{x_A\bar y_B})}.
\]
Here the Dirac operator is twisted by $x_A\bar y_B$, and the bar denotes conjugation. 
On the unit probe the index is one by \eqref{eq:probe-index}, giving the nontrivial
sign $-1$.


\newpage 

\smallskip 
There are two ways to approach the elliptic refinement. We may retain the divisor and instanton 
bundles separately, or we may start with the single $K$-theory charge
$x_A=(\mathcal L_C-1)(V_A-2)$ obtained by multiplying their reduced classes. Does the latter 
retain enough
information to recover the former elliptic construction?
To make this question precise, we consider reduced primary
operations $\Psi\colon\red\KU^0\to\red E^0$. These assign
an elliptic cohomology class to each reduced $K$-theory
class, commute with pullback and preserve zero. (Note that we require
neither additivity nor multiplicativity).
With the bundles given separately, their Euler classes
in elliptic cohomology give the degree-zero classes
\vspace{-2mm} 
\[
 {\mathcal{E}_A}=v_2c_1^E(\mathcal L_C)c_2^E(V_A),\qquad \mathcal{E}_B=v_1^2c_2^E(V_B).
\]
The factors $v_2$ and $v_1^2$ compensate for the
cohomological degrees six and four, respectively.
A stable trivialization of $TX$ defines integration
in $E$ (the framed pushforward), giving
\vspace{-2mm} 
\[
 \int_X^E \mathcal E_A\,\overline{\mathcal E_B}
 =v_1^2v_2.
\]
Keeping $\mathcal E_B$ fixed, we ask which coefficients
can arise when $\mathcal E_A$ is replaced by $\Psi(x_A)$.

\smallskip 
The polarization sign depends only on the Dirac index
modulo two. To extract analogous information from the
elliptic coefficients, we use the Real transfer introduced
in \cite{KS}. Conjugation defines an action of
$C_2=\Z/2$ on $E$, and the corresponding Real theory is
the homotopy fixed-point spectrum $\EO=E^{hC_2}$
($ER(2)$ in \cite{KW}). Analogously to realification in
$K$-theory, the additive transfer
$\Rtr\colon E\to\EO$ takes complex classes to Real classes.
In degree ten, the target is an $\F_2$-vector space with
basis
\vspace{-2mm} 
$$
b_{j+1}=\Rtr(v_1^2v_2t^j), \quad j\geq0.
$$
Thus the transfer records the coefficients of the
polynomial $f(t)$ modulo two. Writing $[b_j]$ for the
coefficient of $b_j$, so that $[b_j]b_\ell=\delta_{j\ell}$,
we obtain in particular, 
\vspace{-2mm} 
\[
 [b_1]\Rtr(v_1^2v_2f(t))=f(0)\bmod 2.
\]
It is this first coefficient that detects the obstruction
and recovers the polarization sign on the unit probe
(\S~\ref{sec:marked}).

\vspace{-2mm} 
\paragraph{The two integral lattices.}
We now turn to the worldsheet description and ask how the spacetime coefficients can be recovered from the
M-string elliptic genus. The genus depends on the complex
structure $\tau$ of the worldsheet torus, a mass parameter
$m$ and two rotation parameters $\epsilon_1,\epsilon_2$.
This is associated with 
the transverse $U(1)_m$ rotation with weights $(1,-1)$
\cite[Eq.~(2.7)]{Mstrings}, while the $\Omega$-background
rotates two planes with parameters $\epsilon_1,\epsilon_2$.
A distinguished role will be played by points of order
three on the elliptic curve. Indeed, we will show that
the mass dependence of the first two winding sectors singles out precisely the nonzero points
of order three.

\smallskip 
We choose the representative $P=[1/3]$, so that
$3P=0$ and $P\ne0$. The subgroup of modular transformations
preserving this marking is $\Gamma_1(3)$.
The Eisenstein series $\mathbf E_1,\mathbf E_3$ of weights one and three in \eqref{eq:eisenstein-generators} generate the modular forms for $\Gamma_1(3)$ over $\mathcal O=\Z_{(2)}[\zeta]$, where $\zeta=e^{2\pi i/3}$. The combination $K_5=\mathbf E_1^2\mathbf E_3$ will play a role below. A marked identification $C\cong C_\tau$ and the Hirzebruch coordinate on the formal group fix the substitution in \eqref{eq:level-three-substitution}. Its weight-normalized form $\phi_{\rm wt}$ sends degree $2j$ to weight $j$ via
\vspace{-1mm} 
$$
v_1\mapsto\mathbf E_1, \qquad v_2\mapsto\tfrac13(\mathbf E_3-4\mathbf E_1^3).
$$ 
Thus spacetime degree ten corresponds to modular weight five. Since $v_2$ is invertible in 
$E(2)_*$, a general coefficient can give a meromorphic modular form. To
compare with the holomorphic forms obtained from the
worldsheet, we restrict to coefficients whose images
are holomorphic. This gives the spacetime
\emph{holomorphic coefficient lattice} $\mathcal H_{10}$
and the worldsheet \emph{modular form lattice} $\mathcal M_5$,
\begingroup
\setlength{\abovedisplayskip}{5pt}\setlength{\belowdisplayskip}{5pt}
\setlength{\abovedisplayshortskip}{3pt}\setlength{\belowdisplayshortskip}{4pt}
\setlength{\jot}{0pt}
\[
 \begin{aligned}[t]
 \mathcal H_{10}&=\{d\in E(2)_{10}:\phi_{\rm wt}(d)\in\mathcal O[\mathbf E_1,\mathbf E_3]\}\\
 &=\Z_{(2)} v_1^2v_2\oplus \Z_{(2)} v_1^5,
 \end{aligned}
 \qquad \mathcal M_5=\Z_{(2)} K_5\oplus \Z_{(2)}\mathbf E_1^5 .
\]
\endgroup
Both lattices have rank two over $\Z_{(2)}$, so the comparison retains information about 
divisibility by two. We impose polynomiality before reduction modulo two,
since imposing it only afterwards gives a larger lattice $\mathcal H_{10}^{\rm red}$ (\S~\ref{sec:character}). The comparison is made at the level of coefficients
and assumes no map of spectra (Remark~\ref{rem:genus-map}).
A preimage under $\phi_{\rm wt}$ will be called a \emph{lift}. A bar on modular forms 
or series denotes reduction modulo two, and $[q]$ extracts the first
positive Fourier coefficient.

\smallskip
On the worldsheet, the winding number counts the M-strings. We compare the elliptic
genera $Z_1$ and $Z_2$ at windings of one and two, respectively, with
opposite rotation parameters $\epsilon_1=-\epsilon_2=h$. At $m=h$,
the one-string genus equals one, whereas the two-string genus has a
simple zero for $2h\ne0$. To compare their dependence on the mass near
this point, we set $u=m-h$, divide out the simple zero, and normalize
both genera to one at $u=0$. Denote the resulting functions by
$R_{1,h}$ and $R_{2,h}$. As shown in \S~\ref{Sec:3-tor},
the logarithmic derivatives \eqref{eq-logder} $D_j(h)$, $j=3,5$,
together characterize the nonzero points of order three.

\begin{correspondencepanel}
\begin{maincorrespondence}
\leavevmode
\begin{mathparts}
\itemsep=2pt
\item \parthead{Image of primary operations.} On the unit probe let $\mathcal I_{10}$ consist of the pushforwards of reduced primary operations on $x_A$ paired with $\overline {\mathcal{E}_B}$. Then $\mathcal I_{10}=v_1^2v_2(2,t)R=2v_1^2v_2R+v_1^5R$, where $(2,t)R$ is the ideal generated by $2$ and $t$ in $R$. Equivalently, $v_1^2v_2f(t)$ with $f\in R$ occurs exactly when $f(0)\in2\Z_{(2)}$.
\item \parthead{Integral correspondence.} The map $\phi_{\rm wt}$ induces an isomorphism of $\Z_{(2)}$-module pairs
\vspace{-2mm} 
\[
 \big(\mathcal H_{10},\mathcal H_{10}\cap\mathcal I_{10}\big)
 \ \xrightarrow{\ \phi_{\rm wt}\ }\ 
 \big(\mathcal M_5,2\Z_{(2)} K_5\oplus \Z_{(2)}\mathbf E_1^5\big).
\]
The image of $\mathcal H_{10}\cap\mathcal I_{10}$ consists exactly of forms with even $q$-coefficient. For $d\in\mathcal H_{10}$ the common quotient $\F_2$ is detected by $[b_1]\Rtr(d)=[q]\overline{\phi_{\rm wt}(d)}$.
\item \parthead{Three-torsion selection and lift.} On a smooth complex fiber with $2h\ne0$, the  condition $D_3(h)=D_5(h)=0$ in \eqref{eq:three-test} selects exactly the eight nonzero three-torsion points. At $P$, the fifth logarithmic derivative of $R_{2,P}$ alone gives $K_5$ after constant-term normalization. Its unique preimage in the Hirzebruch coordinate is $d_{\mathrm M}=3v_1^2v_2+4v_1^5$.
\end{mathparts}
\end{maincorrespondence}
\end{correspondencepanel}

 \smallskip
The correspondence identifies exactly what is lost
when the divisor and instanton data are combined into
the single charge $x_A$. Given the two bundles separately,
we can construct ${\mathcal{E}_A}$ directly. Even their
stable sum $[\mathcal L_C\oplus V_A]-3$ suffices
(Remark~\ref{rem:first-coefficient}). However, starting from
$x_A$ alone, no reduced primary operation
recovers this class on the unit probe.
The worldsheet detects this distinction through the
parity of the first Fourier coefficient. Moreover,
$
 d_{\mathrm M}-v_1^2v_2
 =2(v_1^2v_2+2v_1^5)
 $,
so the reconstructed integral lift and the marked
spacetime coefficient have the same Real transfer
$b_1$ and give the same polarization sign $-1$,
even though their modular images differ.

\smallskip
Theorem~\ref{thm:image} and Corollary~\ref{cor:separation} prove (i). Part (ii) follows from Theorems~\ref{thm:hol}, \ref{thm:exact-weight-five} and the exact rows in \S~\ref{sec:reconstruction}, and (iii) from Theorems~\ref{thm:two}, \ref{thm:exact-weight-five}.

\smallskip 
The correspondence extends beyond the first two winding sectors. We show that a natural 
determinant insertion allows us to retain the integral information needed to
recover the polarization sign, and that the normalized
odd logarithmic mass derivatives of the leading Laurent
coefficients are independent of the winding number
within the sequence $3k+2$. We also recover the
correspondence from Wilson-surface indices and from
M-strings suspended in adjacent intervals between three
parallel M5-branes. Finally, we give a geometric
interpretation of the coefficients $3$ and $4$ in
$d_{\mathrm M}$ in terms of the dimension and relative
quadratic index of the $\mathrm{SU}(2)$ triplet.

\vspace{-3mm} 
\paragraph{Further literature.}
Topological modular forms with a marked point of order three give $\mathrm{TMF}_1(3)$ \cite{MR}. See also \cite{DebrayYu,LurieTate,SatiCurves,SSCycl,GPPV,TacHet,TYHet}. The companion paper \cite[\S\S~2, 5]{SatiTmf} uses the Witten--Tate constant term for electric charge. Here we use the first positive Fourier coefficient $[q]\overline K_5$.
The twelve-dimensional picture of M-theory uses a tertiary index on framed corners \cite{SatiFramedCorners} that applies to self-dual strings \cite[Theorem~1(vii) and \S~3.5]{SatiFramedMBranes}. Level-three modularity occurs in a 
representative of the toroidal corner's $f$-invariant \cite[Eq.~(3.22)]{SatiFramedMBranes}. 
For M-string probes on a magnetized M5-brane, flux quantization in twisted Cohomotopy is formulated in~\cite{BSSFlux}; here we ask which spacetime flux data the M-string elliptic genus detects.

\smallskip\noindent\textbf{Organization.}
In \S\S~\ref{sec:marked}--\ref{sec:character} we compute the image of primary operations and show how modular forms detect the Real transfer. In \S~\ref{sec:two-strings} we characterize nonzero three-torsion, reconstruct the integral lift and distinguish $K_5$ by its supersingular vanishing order. In \S\S~\ref{sec:insertion}--\ref{sec:refined-line} we study the flag family and the determinant insertion, prove winding independence of the normalized odd logarithmic mass derivatives of the leading Laurent coefficients at winding $3k+2$ and separate the fixed-point contributions \cite{HanHooks,PaegelowFixed}. Assuming the pole classification in \cite{AKKS} is complete, we study the full Wilson-surface index through winding two, the obstruction to integral weights and reconstruction from connected indices in \S\S~\ref{sec:residue}--\ref{sec:adjacent}. In \S~\ref{sec:triplet} we interpret the lift via a family index and derive constraints on its microscopic realization.

\setlength{\jot}{2pt}
\setlength{\abovedisplayskip}{5.5pt plus 2pt minus 2pt}
\setlength{\belowdisplayskip}{5.5pt plus 2pt minus 2pt}
\setlength{\abovedisplayshortskip}{2pt plus 1pt}
\setlength{\belowdisplayshortskip}{4pt plus 2pt}
\FloatBarrier
\section{The marked Euler class and the Real transfer}
\label{sec:marked}

Can we recover the elliptic Euler class of a divisor and an instanton from their combined $K$-theory charge $x_A$ alone? For the pairing of Kriz and the author \cite{KS}, we show that no reduced primary operation on $x_A$ recovers this class on the unit probe. A single mod-two coefficient detects the obstruction and determines the polarization sign.

\subsection{The product manifold and the image of primary operations}\label{sec:probe-normalization}\label{sec:bott-evaluation}
We generalize the unit probe by varying the divisor degree and the two instanton numbers independently. On $X=C\times S_A^4\times S_B^4$ take a line bundle $\mathcal L_C$ of degree $m_C$ on the elliptic curve $C$ and $\mathrm{SU}(2)$ bundles $V_i$ with $\int_{S_i^4}c_2(V_i)=k_i$ for $i=A,B$.\footnote{We use untwisted $E(2)$. For comparison, the degree-four twists of height-two Morava $\mathbb E_2$ in \cite[Def.~5.12]{SatiWesterland} are trivializable here. Every degree-four class is a sum of sphere pullbacks, the twisting map is additive and $\pi_4 BGL_1(\mathbb E_2)=\pi_3\mathbb E_2=0$.} Orient the spheres so the quaternionic Hopf line has second Chern number $+1$. Suppressing pullbacks, set
\begin{equation}\label{eq:probe-charges}
 x_A=(\mathcal L_C-1)(V_A-2),\qquad y_B=V_B-2 .
\end{equation}
Subtracting ranks isolates the mixed charge $x_A$, which vanishes on either factor of $C\times S_A^4$ separately. Writing $\ch_j$ for the degree-$2j$ component, we obtain the terms contributing to the ten-dimensional index,
\[
 \ch_3(x_A)=-c_1(\mathcal L_C)c_2(V_A),\qquad
 \ch_2(y_B)=-c_2(V_B).
\]
The torus is parallelizable and each sphere becomes so on adding a trivial real line. Thus $TX$ is stably trivial, $W_7(TX)=\beta w_6(TX)=0$ ($\beta$ is the integral Bockstein), and the gravitational factor $\widehat A(TX)$ equals one. The Atiyah--Singer formula gives $\operatorname{ind}(D_{x_A\bar y_B})=\int_X\widehat A(TX)\ch(x_A)\ch(\bar y_B)$. The fundamental $\mathrm{SU}(2)$ representation is pseudoreal, so $\bar V_B\cong V_B$ and
\begin{equation}\label{eq:probe-index}
 \operatorname{ind}(D_{x_A\bar y_B}) =\left(\int_C c_1(\mathcal L_C)\right)
  \left(\int_{S_A^4}-c_2(V_A)\right) \left(\int_{S_B^4}-c_2(V_B)\right)
 =m_C k_A k_B .
\end{equation}
The polarization sign $\varepsilon_{\rm pol}(x_A,y_B)$ is therefore $(-1)^{m_C k_A k_B}$ \cite[Eq.~(2.6)]{KS}. We call $m_C=k_A=k_B=1$ the unit probe.

An oriented stable product framing, a trivialization of $TX$ after adding trivial real directions, defines integration in $E$. The complex orientation of $E$ defines the Chern and Euler classes of the bundles.

\paragraph{Bott reduction and evaluation.}
The mixed charge reduces to a single six-sphere. Collapsing the $1$-skeleton of $C\cong T^2$ gives a degree-one map to $S^2$, from which the unit line pulls back by classification via $c_1$. The product of reduced classes descends to the smash product, which collapses the two coordinate subspaces to a point. Thus on the unit probe $x_A$ pulls back along
\[
 p\colon C\times S_A^4\longrightarrow S^2\times S_A^4\longrightarrow S^2\wedge S_A^4\cong S^6 .
\]
Bott periodicity gives $\red\KU^0(S^6)\cong\Z$. Represent its generator by $\beta_6\colon S^6\to BU$, where $BU$ classifies virtual complex bundles of rank zero. With $\int_{S^6}\ch_3(\beta_6)=1$, the sign of $\ch_3(x_A)$ gives $x_A=p^*(-\beta_6)$, pulled back further to $X$.

A reduced primary operation $\red\KU^0\to\red E^0$ is determined by its value on the universal virtual bundle. We impose no additivity, stability or tensor-product law. On connected finite based CW complexes every classifying map factors up to homotopy through a finite skeleton of $BU$. The compatible universal values on these skeleta determine a unique class in $\red E^0(BU)$, since even cells and even coefficients give $E^{-1}(BU^{(2n)})=0$ by cellular induction, eliminating the Milnor $\lim^1$ term. Conversely, pullback of any such class defines an operation.

By suspension a reduced degree-zero class on $S^6$ is a degree-six coefficient. We therefore evaluate
\[
 \ev_{\beta_6}:\red E^0(BU)\longrightarrow\red E^0(S^6)=E_6=v_2R .
\]
The marked Euler class in \S~\ref{sec:marked-transfer} requires $v_2$. Can any operation, even a nonlinear one, produce it?

\begin{thm}[Exact image of primary operations on the Bott generator]\label{thm:image}
For the standard $2$-typical orientation of $E(2)$ with Hazewinkel generators $v_1,v_2$,
\[
 \operatorname{im}(\ev_{\beta_6})=v_2(2,t)R=2v_2R+v_1^3R.
\]
Equivalently, $v_2f(t)$ occurs exactly when $f(0)$ is even in $\Z_{(2)}$. In particular,
\[
 v_2\notin\operatorname{im}(\ev_{\beta_6}),\qquad
 E_6/\operatorname{im}(\ev_{\beta_6})\cong\F_2 .
\]
\end{thm}
\begin{proof}
Bott integrality gives the factor of two. One unit of $K$-theory charge on $S^6$ has third Chern number two. Indeed, the stable range for $U(3)$ gives $\beta_6=W-3$ with $W$ of rank three. Since $c_1(W)=c_2(W)=0$, we have $\ch_3(W)=c_3(W)/2$, so $c_3(W)=2s$ with $\int_{S^6}s=1$ \cite[Chap.~20, Cor.~9.8]{Bott}. Write $s_E$ for the corresponding suspension generator of $\red E^6(S^6)$.

\emph{Upper bound.} Restriction along $BU(3)\to BU$ by rank subtraction gives a power series in the elementary symmetric functions $c_i^E$ of the oriented roots with zero constant term \cite[Part~II]{Adams}. Products of two reduced classes vanish because the reduced diagonal $S^6\to S^6\wedge S^6$ is null-homotopic. Thus only linear terms in $c_i^E$ survive. Their coefficients lie in $E_{2i}$ and $c_i^E(W)\in E_{6-2i}s_E$. For $i=1,2$, a monomial $v_1^av_2^b$ in $E_{2i}$ satisfies $a+3b=i$ with $a\ge0$, hence equals $v_1^it^{-b}$ with $b\le0$. Thus the first two terms, divided by $s_E$, lie in
\[
 E_2\cdot E_4=(v_1R)(v_1^2R)=v_2tR.
\]
The top Euler class is $2s_E$ by its ordinary leading class and the absence of higher filtration, giving the remaining contribution in $2v_2R$.

\emph{Realization of the generators.} The operation $v_2c_3^E$ realizes $2v_2$. The other generator comes from the nonlinearity of the individual Chern classes. The rational Chern--Dold character expresses them in ordinary cohomology with coefficients in $E_*\otimes\mathbb Q$, replacing each ordinary Chern root $x$ by the formal group exponential
\[
 f(x)=\exp_E(x)=x-\tfrac12 v_1x^2+\tfrac12 v_1^2x^3+O(x^4),
\]
by inversion of $\log_E(z)=z+\tfrac12 v_1z^2+O(z^4)$ \cite[Appendix~A2]{Ravenel}. The cubic term of the second elementary symmetric function is
\[
 -\tfrac12 v_1\sum_{i<j}(x_i^2x_j+x_ix_j^2)=-\tfrac12 v_1(c_1c_2-3c_3).
\]
Also $\sum_i x_i^3=3c_3=6s$ on $S^6$. The resulting coefficients are $2$-locally integral. Since $\red E^{2i}(S^6)\cong E_{6-2i}$ is torsion-free, rationalization is injective. We therefore obtain the integral identities
\[
 (c_1^E,c_2^E,c_3^E)(W)=(3v_1^2,3v_1,2)s_E .
\]
Here $c_1^E(W)$ is the ordinary sum of the oriented roots. Their formal group sum gives $c_1^E(\det W)=0$. Thus $\tfrac13 v_1^2c_2^E$ realizes $v_1^3=v_2t$. Trivial summands leave the Chern classes unchanged, so both operations descend to virtual rank-zero classes. Their $R$-linear combinations realize the whole ideal.
\end{proof}

Note that Bott integrality supplies $2v_2$ and the nonlinear orientation supplies $v_1^3$. We can therefore recover twice the required coefficient, while a single copy represents the nonzero obstruction class.

\subsection{The Thom construction and the transfer obstruction}\label{sec:marked-transfer}
Retaining the divisor and instanton separately gives an intersection of multiplicity one. On the unit probe take $\mathcal L_C=\mathcal O_C(P_C)$ for $P_C\in C$ and $V=\mathcal L_C\oplus V_A$ on $C\times S_A^4$. The degree fixes the pairing, while $P_C$ marks the comparison with the worldsheet curve in \S\S~\ref{sec:character}--\ref{sec:two-strings}. The divisor section and the projection of a fixed nonzero vector onto the moving quaternionic Hopf line have one joint transverse zero $(P_C,p_A)$ with normal space the complex fiber of $V$.

\smallskip 
The Thom class represents the zero section in the normal directions. For the disk and sphere bundles $D(V),S(V)$, pulling it back along the zero section gives the Euler class,
\[
 \begin{gathered}
 s_0\colon C\times S_A^4\xrightarrow{\ 0_V\ }D(V)\longrightarrow D(V)/S(V)=\operatorname{Th}(V),\\
 u_E(V)\in\red E^6(\operatorname{Th}(V)),\qquad
 s_0^*u_E(V)=e_E(V)=c_1^E(\mathcal L_C)c_2^E(V_A).
 \end{gathered}
\]
Multiplication by $v_2$ shifts this class to degree zero. In $K$-theory the same intersection gives the alternating sum of exterior powers $\lambda_{-1}(V^\vee)=\sum_j(-1)^j[\Lambda^j V^\vee]$, namely
\[
 e_K(V)=\lambda_{-1}(V^\vee)=(1-(\mathcal L_C)^{-1})(2-V_A)=-x_A .
\]
Indeed $(\mathcal L_C-1)^2=0$ on $C$ and $V_A^\vee\cong V_A$ has trivial determinant. Precomposing with negation permutes all reduced primary operations, even nonlinear ones. Thus $e_K(V)$ and $x_A$ have the same operation image. Pulling the elliptic classes back to $X$ gives
\[
 {\mathcal{E}_A}=v_2c_1^E(\mathcal L_C)c_2^E(V_A),\qquad {\mathcal{E}_B}=v_1^2 c_2^E(V_B).
\]
The joint zero gives ${\mathcal{E}_A}$ the top-cell coefficient $v_2$, excluded by Theorem~\ref{thm:image}. Every degree-six unit is a $\Z_{(2)}$-unit times $v_2$. Degree four has no unit, but its $R$-module generator $v_1^2$ carries the obstruction unchanged into degree ten via the isomorphism
\vspace{-1mm} 
\[
 E_6=v_2R\xrightarrow{\ \cdot v_1^2\ }E_{10}=v_1^2v_2R,
 \qquad v_2(2,t)R\longmapsto v_1^2v_2(2,t)R .
\]
This requires no inversion of $v_1$. Remark~\ref{rem:first-coefficient} treats other normalizations.

\medskip
\noindent\textbf{The Real transfer.} For conjugation $\iota$, the additive transfer $\Rtr$ ($\tau$ in \cite[Eq.~(4.5)]{KS}) passes to homotopy orbits and then applies the norm to reach homotopy fixed points, $E\to E_{hC_2}\xrightarrow{N}E^{hC_2}$. Forgetting the Real structure gives $\operatorname{res}\Rtr(x)=x+\iota(x)$. Since $\iota(v_i)=-v_i$, conjugation fixes $t$ and negates $v_1^2v_2$. Thus the restriction vanishes in degree ten. Restriction can erase torsion, so the transfer itself can be nonzero. Set
\[
 b_{j+1}=\Rtr(v_1^2v_2t^j)=\Rtr(v_1^{3j+2}v_2^{1-j})\quad(j\ge0).
\]
The monomials $v_1^2v_2t^j$ form a $\Z_{(2)}$-basis of $E_{10}$. Their transfers form an $\F_2$-basis of $\EO_{10}$ by \cite[Eq.~(4.2) and after Eq.~(4.5)]{KS} ($n=j+1$). For $f(t)=\sum_j a_jt^j\in R$ we obtain
\[
 \begin{gathered}
 [b_j]\colon\EO_{10}\longrightarrow\F_2,\qquad
 [b_j]\big(\textstyle\sum_\ell c_\ell b_\ell\big)=c_j,\qquad [b_j]b_\ell=\delta_{j\ell},\\
 \Rtr(v_1^2v_2f(t))=\sum_j \bar a_j b_{j+1},\qquad [b_1]\Rtr(v_1^2v_2f(t))=\bar f(0).
 \end{gathered}
\]
The full transfer records every coefficient modulo two. Its first coordinate detects just the parity of the constant term, the obstruction of Theorem~\ref{thm:image}. Hence
\[
 \ker\Rtr=2E_{10}\subset\ker([b_1]\Rtr)=v_1^2v_2(2,t)R\subset E_{10}.
\]
For example, $\Rtr(v_1^5)=b_2\ne0$ has zero first coefficient. For $\mathcal X\in E^0(X)$ define
\[
 \mathcal P_{{\mathcal{E}_B}}(\mathcal X):=\Rtr\!\bigg(\int_X^E \mathcal X\,\overline{{\mathcal{E}_B}}\bigg)\in\EO_{10}.
\]
Conjugation fixes the suspension coefficient $k_Bv_1^2$ of ${\mathcal{E}_B}$. The framing realizes integration by precomposition with the stable Pontryagin--Thom collapse $S^{10}\to\Sigma^\infty X_+$. This commutes with transfer, so we can integrate first in the polarization term of \cite[Eqs.~(4.3)--(4.5)]{KS}. Pairing with the second instanton thus turns the six-dimensional obstruction into a ten-dimensional observable.

\smallskip 
Recall that a reduced primary cohomology operation
\[
 \Psi\colon\widetilde{KU}^{\,0}(-)
 \longrightarrow\widetilde{E}^{\,0}(-)
\]
assigns an elliptic cohomology class $\Psi(x)$ to each
reduced $K$-theory class $x$, commutes with pullback and
preserves zero. We now compare the Real transfer obtained
from $\Psi(x_A)$ with that obtained directly from the
marked Euler class ${\mathcal{E}_A}$.

\begin{cor}[Separation by the first transfer coefficient]\label{cor:separation}
On the unit probe with ${\mathcal{E}_B}$ fixed, as $\Psi$ ranges over all reduced primary operations,
\[
 \mathcal P_{{\mathcal{E}_B}}({\mathcal{E}_A})=b_1,\qquad
 \big\{\mathcal P_{{\mathcal{E}_B}}(\Psi(x_A)):\Psi\text{ a reduced primary operation}\big\}
 =\bigoplus_{j\ge2}\F_2 b_j .
\]
More precisely, the first transfer coefficient induces an isomorphism
\begin{equation}\label{eq:top-quotient}
 E_{10}/\bigl(v_1^2v_2(2,t)R\bigr)\xrightarrow{\ \cong\ }\F_2,\qquad [v_1^2v_2f(t)]\longmapsto [b_1]\Rtr(v_1^2v_2f(t))=\bar f(0),
\end{equation}
where the denominator is exactly the set of pushforwards of these primary operations paired with ${\mathcal{E}_B}$. For arbitrary $m_C,k_A,k_B$
the marked pairing is $(m_C k_A k_B\bmod 2)b_1$.
\end{cor}
\begin{proof}
The three Euler factors account for all ten dimensions of $X$. Only their ordinary top Chern numbers contribute, so the framed integral is $m_C k_A k_B v_1^2v_2$. Transferring gives the stated multiple of $b_1$.

On the unit probe $x_A=p^*(-\beta_6)$. A degree $-1$ self-map of $S^6$ realizes $-\beta_6$ by precomposition and changes the sign of its $E$-evaluation by naturality, even for a nonadditive operation. Theorem~\ref{thm:image} and multiplication by $v_1^2$ therefore identify the paired pushforwards with $v_1^2v_2(2,t)R$. The transfer basis formula gives exactly the span of $b_j$ for $j\ge2$, and $R/(2,t)=\F_2$ gives \eqref{eq:top-quotient}.
\end{proof}

\paragraph{Recovery of the polarization sign.}
Combining \eqref{eq:probe-index} and Corollary~\ref{cor:separation} gives
\[
 \varepsilon_{\rm pol}(x_A,y_B)=(-1)^{\operatorname{ind}(D_{x_A\bar y_B})}
 =(-1)^{m_Ck_Ak_B}
 =(-1)^{[b_1]\mathcal P_{{\mathcal{E}_B}}({\mathcal{E}_A})}.
\]
On the unit probe $[b_1]b_1=1$, so the marked pairing reproduces the Dirac-index sign $-1$. Every reduced primary operation on $x_A$ gives $+1$ under the same pairing.

\begin{rem}[Dependence on the input and normalization]\label{rem:first-coefficient}
\leavevmode
\begin{mathparts}
\item \remparthead{Presentation of the charge.} The obstruction concerns the product $x_A$. The stable sum $[V]-3$ already suffices, since Whitney multiplicativity gives $v_2c_3^E(V-3)={\mathcal{E}_A}$.
\item \remparthead{Normalization of the second input.} On the unit probe replacing ${\mathcal{E}_B}$ by $Q(t){\mathcal{E}_B}$, $Q\in R$, multiplies both the marked pushforward $v_1^2v_2$ and the operation image $v_1^2v_2(2,t)R$ by $Q$. The first coordinate separates them exactly when $Q(0)$ is odd. If $\bar Q\ne0$, let $r=\operatorname{ord}_t\bar Q$ be the smallest exponent with odd coefficient. Then $[b_{r+1}]$ detects the marked class because operation inputs give multiples of $t\bar Q$ modulo two. If $\bar Q=0$, all transfers vanish.
\end{mathparts}
\end{rem}

The spacetime calculation singles out the constant coefficient in $t$ modulo two. In \S~\ref{sec:character} we show when holomorphicity allows us to recover it from the first positive Fourier coefficient in $q$.

\section{Detection of the Real transfer by level-three modular forms}
\label{sec:character}
\setlength{\abovedisplayskip}{4.75pt plus 2pt minus 2pt}
\setlength{\belowdisplayskip}{4.75pt plus 2pt minus 2pt}

Corollary~\ref{cor:separation} identifies the spacetime obstruction with the constant coefficient of a polynomial in $t$ modulo two. The M-string genus gives a Fourier series in the momentum variable $q$. We show how holomorphicity allows the coefficient of $q$ to recover the obstruction and hence the polarization sign.

\subsection{The marked curve and the level-three coefficient homomorphism}
Two holonomies, with angles defined modulo large gauge transformations, specify a flat $U(1)$ background on the Euclidean worldsheet $\Sigma_\tau=\mathbb C/(\Z+\tau\Z)$, $\operatorname{Im}\tau>0$. In units of $2\pi$ the angles give the coordinate $\theta_B+\tau\theta_A$ on the dual curve parametrizing degree-zero holomorphic line bundles,
\[
 C_\tau=\operatorname{Pic}^0(\Sigma_\tau)\cong\mathbb C/(\Z+\tau\Z)
 \cong\mathbb C^\times/q^\Z,\qquad q=e^{2\pi i\tau}.
\]
Exponentiation $z\mapsto e^{2\pi iz}$ turns translation by $\tau$ into multiplication by $q$. The mass $m$ and relative rotation $h=\epsilon_-=(\epsilon_1-\epsilon_2)/2$ parametrize commuting symmetries on separate copies of $C_\tau$ with elliptic transformation laws under lattice shifts \cite[\S~4.1]{Mstrings}. In $Y=e^{2\pi im}$ the mode $Y^\ell$ carries transverse $U(1)_m$ charge $\ell$. At opposite rotations $(h,-h)$ with $2h\ne0$, the two-string genus has a simple zero at $m=h$. We fix $h=P=[1/3]$ and vary $u=m-h$. Theorem~\ref{thm:two} independently recovers the order-three condition from windings one and two.

\smallskip 
We identify the probe $(C,P_C)$ of \S~\ref{sec:marked-transfer} with $(C_\tau,P)$. The degree-one line $\mathcal L_C\cong\mathcal O_{C_\tau}([P])$ contributes one to the divisor pairing regardless of the position of $P$. Subtracting the origin gives the flat line $\mathcal O_{C_\tau}([P]-[0])$ of exact tensor order three. The worldsheet derivatives depend on this marking.

\smallskip 
The group $\Gamma_1(3)$ fixes $P$, while $\Gamma_0(3)=\{\pm I\}\Gamma_1(3)$ preserves $\langle P\rangle$ and allows $P\leftrightarrow-P$. Their projective images agree. For trivial character $-I$ would impose $F(\tau)=(-1)^jF(\tau)$ in weight $j$. Its absence from $\Gamma_1(3)$ allows weights one, three and five \cite[\S~5]{KSMod}.

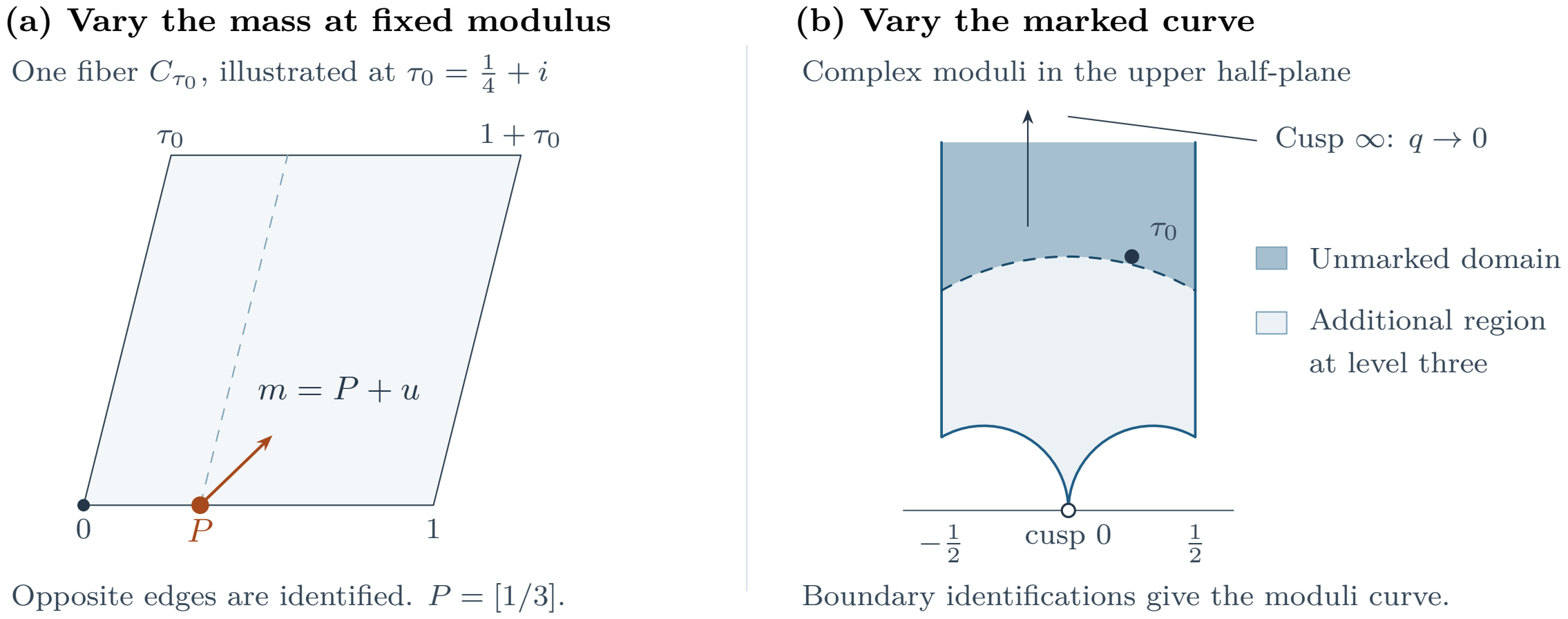
\begin{figure}[htbp]
\centering
\begin{tikzpicture}[plate]
\node[head] at (.05,5.64) {(a) Vary the mass at fixed modulus};
\node[head] at (7.62,5.64) {(b) Vary the marked curve};
\node[minor,anchor=west] at (.05,5.15) {One fiber $C_{\tau_0}$, illustrated at $\tau_0=\tfrac14+i$};
\node[minor,anchor=west] at (7.62,5.15) {Complex moduli in the upper half-plane};
\draw[ruleline] (7.17,.20)--(7.17,5.42);
\begin{scope}[shift={(.82,1.02)},x=3.35cm,y=3.35cm]
\filldraw[fill=blueFig!5,draw=quietFig] (0,0)--(1,0)--(1.25,1)--(.25,1)--cycle;
\draw[blueFig!55,dashed] (.333333,0)--(.583333,1);
\fill[inkFig] (0,0) circle (1.7pt);
\node[minor,below] at (0,-.017) {$0$};
\node[minor,below] at (1,-.017) {$1$};
\node[minor,above] at (.25,1) {$\tau_0$};
\node[minor,above] at (1.25,1) {$1+\tau_0$};
\fill[orangeFig] (.333333,0) circle (2.4pt);
\node[lab,below,text=orangeFig] at (.333333,-.017) {$P$};
\draw[orangeFig,-{Stealth[length=4.5pt]},line width=.8pt] (.345,.012)--(.54,.20);
\node[lab,anchor=south] at (.73,.27) {$m=P+u$};
\end{scope}
\node[minor,anchor=west] at (.05,.13) {Opposite edges are identified. $P=[1/3]$.};
\begin{scope}[shift={(10.25,.97)},x=2.43cm,y=2.43cm]
\fill[blueFig!9] (-.5,1.45)--(-.5,.288675)
 arc[start angle=120,end angle=0,radius=.333333] arc[start angle=180,end angle=60,radius=.333333]--(.5,1.45)--cycle;
\fill[blueFig!40] (-.5,1.45)--(-.5,.866025)
 arc[start angle=120,end angle=60,radius=1]--(.5,1.45)--cycle;
\draw[quietFig!85] (-.65,0)--(.65,0);
\draw[blueFig,line width=.7pt] (-.5,1.45)--(-.5,.288675)
 arc[start angle=120,end angle=0,radius=.333333] arc[start angle=180,end angle=60,radius=.333333]--(.5,1.45);
\draw[blueFig!80!black,dashed,semithick] (-.5,.866025) arc[start angle=120,end angle=60,radius=1];
\draw[inkFig,-{Stealth[length=4pt]}] (-.16,1.12)--(-.16,1.58);
\fill[inkFig] (.25,1) circle (2pt);
\node[minor,anchor=west] at (.29,1.10) {$\tau_0$};
\filldraw[draw=inkFig,fill=white,line width=.6pt] (0,0) circle (1.8pt);
\node[minor,below] at (0,-.025) {cusp $0$};
\node[minor,below] at (-.5,-.025) {$-\tfrac12$};
\node[minor,below] at (.5,-.025) {$\tfrac12$};
\end{scope}
\node[minor,anchor=west] at (12.15,4.52) {Cusp $\infty$: $q\to0$};
\draw[leader] (12.05,4.51)--(10.25,4.74);
\filldraw[fill=blueFig!40,draw=blueFig!55] (12.05,3.28) rectangle (12.34,3.49);
\node[minor,anchor=west] at (12.48,3.39) {Unmarked domain};
\filldraw[fill=blueFig!9,draw=blueFig!55] (12.05,2.66) rectangle (12.34,2.87);
\node[minor,anchor=west] at (12.48,2.77) {Additional region};
\node[minor,anchor=west] at (12.48,2.39) {at level three};
\node[minor,anchor=west] at (7.62,.13) {Boundary identifications give the moduli curve.};
\end{tikzpicture}
\caption{\footnotesize (a) Mass displacement at $h=P=[1/3]$ on $C_{\tau_0}$. (b) A fundamental domain for the projective image of $\Gamma_1(3)$, with cusps $0,\infty$. The darker region is the unmarked domain. We expand in $q$ at $\infty$.}\label{fig:moduli}
\end{figure}

Figure~\ref{fig:moduli}(a) shows mass differentiation at fixed modulus, followed by evaluation at $m=P$. Varying $\tau$ as in (b) gives holomorphic modular forms provided the transformation law holds and the functions are regular in the upper half-plane and at both cusps, the two inequivalent degeneration limits.

\paragraph{The level-three coefficient homomorphism.}
Over $\mathcal O=\Z_{(2)}[\zeta]$, $\zeta=e^{2\pi i/3}$, the graded ring of $\Gamma_1(3)$ modular forms is $\mathcal O[\mathbf E_1,\mathbf E_3]$ \cite[\S~2.2]{vB}, where
\begin{equation}\label{eq:eisenstein-generators}
 \mathbf{E}_1=1+6\sum_{d\ge1}\chi_3(d)\frac{q^d}{1-q^d},\qquad \mathbf{E}_3=1-9\sum_{d\ge1}\chi_3(d)d^2\frac{q^d}{1-q^d}.
\end{equation}
The quadratic character comes from the holonomy phases, $\chi_3(d)=(\zeta^d-\zeta^{-d})/(\zeta-\zeta^{-1})$, equal to $0,1,-1$ for $d\equiv0,1,2\pmod3$, respectively. The series in \eqref{eq:eisenstein-generators} occur for framed M-theory corners \cite[\S~3.4]{SatiFramedCorners} and arise from logarithmic mass derivatives in \S~\ref{sec:two-strings}.1. Their weights leave just $\mathbf E_1^5$ and $\mathbf E_1^2\mathbf E_3$ in weight five. To compare with spacetime we use the level-three genus assignments \cite[\S~2.2, pp.~2856--2857]{vB}
\begin{equation}\label{eq:level-three-substitution}
 \phi(v_1)=c\mathbf{E}_1,\qquad \phi(v_2)=\tfrac19 c(4\mathbf{E}_1^3-\mathbf{E}_3), \qquad c=\tfrac13(1+2\zeta)=\tfrac{1}{\sqrt3}i .
\end{equation}
Since $v_2$ is invertible, we must also invert its image. This gives the coefficient homomorphism
\[
 \phi\colon E(2)_*\longrightarrow
 \mathcal O[\mathbf E_1,\mathbf E_3,(4\mathbf E_1^3-\mathbf E_3)^{-1}]
\]
sending degree $2j$ to weight $j$, in particular $v_1^2v_2$ and $v_1^5$ to weight five. Since $c^2=-1/3$,
\[
 \phi(t)=\frac{3\mathbf E_1^3}{\mathbf E_3-4\mathbf E_1^3}=-1+9q+O(q^2),\qquad
 \phi(v_1^2v_2)=\tfrac19 c^3\mathbf E_1^2(4\mathbf E_1^3-\mathbf E_3).
\]
Thus $\phi(t)$ can have a pole where $\mathbf E_3/\mathbf E_1^3=4$, although $\phi(v_1^2v_2)$ is holomorphic. This smooth fiber specializes to the second cusp modulo two (Table~\ref{tab:pole-comparison}).

To match the Fourier normalization of the mass derivatives we remove the weight factor by setting $\phi_{\rm wt}(x)=c^{-j}\phi(x)$ for $x\in E(2)_{2j}$. This gives
\[
 \phi_{\rm wt}(v_1)=\mathbf E_1,\qquad
 \phi_{\rm wt}(v_2)=\tfrac13(\mathbf E_3-4\mathbf E_1^3),\qquad
 \phi_{\rm wt}(t)=\phi(t).
\]
Since $c\equiv1\pmod{2\mathcal O}$, both maps give the same mod-two invariant. Theorem~\ref{thm:exact-weight-five} uses $\phi_{\rm wt}$ for the integral lift.

\smallskip 
\begin{rem}[The coefficient homomorphism and the full Hirzebruch genus]\label{rem:genus-map}
Does the full Hirzebruch genus $\phi_{\rm H}$ factor through $E(2)_*$? It agrees with $\phi$ on $v_1,v_2$, but the map from the Brown--Peterson ring $BP_*$ to $E(2)_*$ kills the next Hazewinkel generator $v_3$, whereas \cite[Eq.~(7)]{vB} gives
\[
 \phi_{\rm H}(v_3)=3\phi(v_1)\phi(v_2)\bigl(\phi(v_2)+\phi(v_1)^3\bigr)\ne0.
\]
Thus the full genus cannot factor through this quotient and localization. Identifying marked complex fibers alone leaves open the comparison of formal groups over the coefficient ring \cite[\S~2.2]{SatiCurves}.
\end{rem}

\subsection{Holomorphic modular forms and sharp Fourier coefficient bounds}
For $d=v_1^2v_2 f(t)$, \eqref{eq:top-quotient} reads off $\bar f(0)$. Yet at the Fourier cusp $q=0$ the reduced value of $t$ is $1$. How can momentum one recover the value at zero? Holomorphicity will force $\bar f$ to be at most linear. In \cite{KS} the parameter $t$ was denoted by $q$ (see also \cite[after Eq.~(6.15)]{SatiMStructures}).

\smallskip 
Since $x^2+x+1$ is irreducible modulo two, $k=\mathcal O/2\mathcal O\cong\F_4$. The transfer coefficients remain in $\F_2$. Put $(A,B)=(\overline{\mathbf E}_1,\overline{\mathbf E}_3)$. Reducing \eqref{eq:level-three-substitution} with $c\equiv1$, $4\equiv0$ and $-1\equiv1$ gives
\[
 \bar\phi\colon E(2)_*\longrightarrow k[A,B,B^{-1}],\qquad
 v_1\longmapsto A,\quad v_2\longmapsto B .
\]
Writing $f(t)=\sum_j a_jt^j\in R$, we obtain
\[
 \mathsf t=\bar\phi(t)=A^3/B,\qquad F=\bar\phi(d)=A^2B\,\bar f(\mathsf t).
\]
At $q=0$ the standard invariant differential on the Tate curve lets us express forms as Fourier series (the Tate trivialization). By \eqref{eq:eisenstein-generators}, the factor $6$ vanishes modulo two and $-9$ reduces to one, giving
\[
 A(q)=1,\qquad B(q)=1+q+O(q^2),\qquad \mathsf t(q)=1+q+O(q^2).
\]
The equality $A(q)=1$ holds in this trivialization. Globally $A$ is the weight-one Hasse invariant. Its zero distinguishes the higher mass derivatives in \S~\ref{sec:two-strings}.

\begin{figure}[!ht]
\centering
\begin{tikzpicture}[font=\small]
\modularsphere{0}{0}{1.18}{1.18}
\draw[blueFig!70,dashed] (-1.18,0) arc(180:0:1.18 and .31);
\draw[blueFig!85] (-1.18,0) arc(180:360:1.18 and .31);
\draw[blueFig!55] (0,-1.18) arc(-90:90:.44 and 1.18);
\node at (-.34,.62) {$\mathbb P^1_k$};
\foreach \x/\y/\h/\titletext/\coordtext/\reading/\pointcolor in {
0/1.18/.96/{Supersingular point}/{$z=\infty,\ \mathsf t=0$}/{Read $[\eta^2]F_\eta$}/orangeFig,
1.18/0/0/{Cusp at infinity}/{$z=1,\ \mathsf t=1$}/{Read $[q]F(q)$}/blueFig,
0/-1.18/-.96/{Width-three cusp}/{$z=0,\ \mathsf t=\infty$}/{Bound the pole order}/blueFig}{
\draw[quietFig!70] (\x,\y)--(1.42,\h)--(1.85,\h);
\fill[\pointcolor] (\x,\y) circle(2.4pt);
\node[anchor=west,font=\small\bfseries,text=blueFig] at (1.93,\h) {\titletext};
\node[anchor=west] at (6.13,\h) {\coordtext};
\node[anchor=west] at (9.08,\h) {\reading};}
\end{tikzpicture}
\caption{\footnotesize Schematic of the coarse modular line $\mathbb P^1_k$ in characteristic two, not the topology of the modular stack. On the cover $B=1$, $A=\eta$, write $F_\eta=F(\eta,1)$; for holomorphic weight-five $F=\bar\phi(d)$ the two indicated coefficients agree.}\label{fig:modular-geometry}
\end{figure}
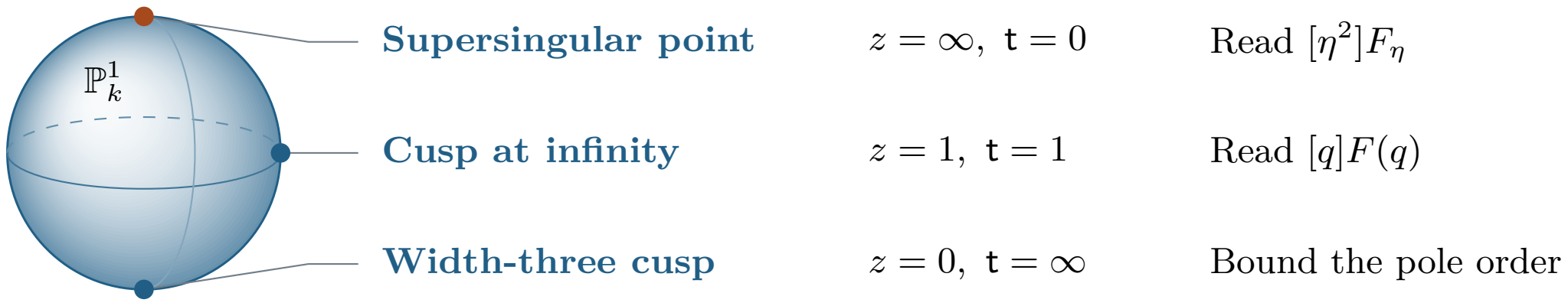

\smallskip 
The weights give the rescaling $(A,B)\mapsto(\lambda A,\lambda^3 B)$ on the compactified modular stack $\mathbb P(1,3)$ \cite[Prop.~4.5]{HM}. Thus $z=B/A^3=1/\mathsf t$ is a coordinate on the coarse modular line. The cubic $y^2+a_1xy+a_3y=x^3$ with marked flex $(0,0)$ in Proposition~\ref{thm:flex-response} has $a_1=\mathbf E_1$, $27a_3=\mathbf E_3$. Its discriminant $a_3^3(a_1^3-27a_3)$ reduces to $B^3(A^3-B)$. The Fourier cusp is at $z=1$ and the second cusp at $z=0$ has width three (translation period three in its adapted coordinate). At $z=\infty$ the smooth fiber is supersingular, meaning that $A$ vanishes (Figure~\ref{fig:modular-geometry}).

\smallskip 

The form $F$ is regular wherever $B\ne0$. Near the second cusp, dividing by $A^5$ removes the weight and gives
\[
 \frac{F}{A^5}=z\bar f(1/z)
 =\bar a_0 z+\bar a_1+\bar a_2z^{-1}+\bar a_3z^{-2}+\cdots .
\]
Distinct negative powers cannot cancel. Degree $r\ge2$ gives a pole of order $r-1$, so $F$ is holomorphic exactly when $\deg\bar f\le1$, including $\bar f=0$. Near the supersingular point choose a cube root of $B$ on a local cover and rescale to $B=1$, $A=\eta$. Then $F_\eta=\eta^2\bar f(\eta^3)=\bar a_0\eta^2+\bar a_1\eta^5+\cdots$. The first possible coefficient $[\eta^2]F_\eta=\bar f(0)$ is the obstruction. Equation~\eqref{eq:height-detector} recovers the full transfer this way.

\smallskip 
For holomorphic $F$ the first two momentum sectors determine the entire transfer. With unrestricted poles no fixed number of sectors suffices even for its first coordinate.
\begin{thm}[Detection by holomorphic modular forms]\label{thm:hol}
Let $d=v_1^2v_2\sum_{j\ge0}a_jt^j\in E_{10}$ and $F=\bar\phi(d)$.

\smallskip
\begin{mathparts}
\item \parthead{Holomorphic modular forms.} If $F\in k[A,B]$, the first Fourier coefficient determines the quotient homomorphism \eqref{eq:top-quotient}. More precisely,
\[
 [b_1]\Rtr(d)=[q]F(q),\qquad [b_2]\Rtr(d)=[q^0]F(q)+[q]F(q).
\]
All higher transfer coefficients vanish.

\item \parthead{Meromorphic correction.} For arbitrary $d$,
\[
 [q]F(q)=[b_1]\Rtr(d)+\sum_{m\ge1}\bar a_{2m}.
\]
\item \parthead{Sharpness.} For every $N\ge1$ some reduced primary operation on $x_A$ gives a pushforward $d^{(N)}$ on the unit probe with ${\mathcal{E}_B}$ fixed such that
\[
 \bar\phi\big(d^{(N)}\big)(q)\equiv\bar\phi(v_1^2v_2)(q)\pmod{q^N}, \qquad [b_1]\Rtr\big(d^{(N)}\big)=0 .
\]
\end{mathparts}
\end{thm}
\begin{proof}
\leavevmode
\begin{mathparts}
\item Holomorphicity forces $\bar a_j=0$ for $j\ge2$. Both monomials have constant term one, but only $A^2B$ contributes at momentum one, since $A(q)=1$ and $B(q)=1+q+O(q^2)$. Thus
\[
 F=\bar a_0 A^2 B+\bar a_1 A^5,\qquad F(q)=(\bar a_0+\bar a_1)+\bar a_0 q+O(q^2).
\]
Since $\Rtr(d)=\bar a_0b_1+\bar a_1b_2$, this proves (i), with domain
\[
 \mathcal H_{10}^{\rm red}=\big\{d\in E_{10}:\bar\phi(d)\in k[A,B]\big\} =\Z_{(2)} v_1^2v_2+\Z_{(2)} v_1^5+2E_{10}.
\]
The kernel on this domain is $\mathcal H_{10}^{\rm red}\cap v_1^2v_2(2,t)R$. Integral reconstruction (Theorem~\ref{thm:exact-weight-five}) requires the stronger polynomial condition before reduction.

\smallskip
\item Expanding $F(q)=(1+q+O(q^2))\bar f(1+q+O(q^2))$ to first order gives
\[
 [q]F=\bar f(1)+\bar f'(1)=\sum_{j\ge0}(1+j)\bar a_j
 =\sum_{m\ge0}\bar a_{2m}.
\]
Consequently
\[
 [q]F=[b_1]\Rtr(d)\quad\Longleftrightarrow\quad
 \sum_{m\ge1}[b_{2m+1}]\Rtr(d)=0 .
\]
Holomorphicity removes all higher terms. For meromorphic inputs they may cancel, but already $f=t^2$ gives a counterexample to unrestricted detection. Here $d=v_1^2v_2t^2$ is in the operation image, so $[b_1]\Rtr(d)=0$. Yet $F=A^8/B$ has a simple pole at the second cusp and $F(q)=1+q+O(q^2)$, giving $[q]F=1$.

\smallskip
\item The polynomial $(1+t)^N$ has constant term one, while its reduced image vanishes to order $N$ at the Fourier cusp. Hence $d^{(N)}=v_1^2v_2(1-(1+t)^N)\in v_1^5R$ is realized by Corollary~\ref{cor:separation} with zero first transfer coefficient, and
\[
 \bar\phi\big(v_1^2v_2-d^{(N)}\big)(q)=A(q)^2B(q)(1+\mathsf t(q))^N=q^N+O(q^{N+1}),
\]
as claimed.\qedhere
\end{mathparts}
\end{proof}

Without a pole bound no finite set of momentum levels detects the obstruction uniformly. With a bound we can determine the optimal cutoff.

\begin{prop}[Sharp Fourier bound for a prescribed pole order]\label{prop:bounded-pole}
Suppose $F=\bar\phi(d)$ has pole order at most $p\in\Z_{\ge0}$ at the second cusp. The Fourier coefficients $[q^0]F,\ldots,[q^{p+1}]F$ determine $[b_1]\Rtr(d)$. This cutoff is optimal. In general the coefficients through $q^p$ do not suffice.
\end{prop}
\begin{proof}
The pole bound gives $\deg\bar f\le p+1$, allowing $\bar f=0$. Divide $F(q)$ by the unit $A(q)^2B(q)$. Since $s=\mathsf t(q)-1=q+O(q^2)$ has linear coefficient one, formal substitution is invertible. The coefficients through $q^{p+1}$ therefore determine the entire polynomial $\bar f(1+s)=\sum_{r=0}^{p+1}c_rs^r$. Evaluating this polynomial at $s=-1=1$ in characteristic two gives $[b_1]\Rtr(d)=\bar f(0)=\sum_r c_r$.
The class $d^{(p+1)}$ from Theorem~\ref{thm:hol}(iii) has reduced pole order at most $p$, agrees with $v_1^2v_2$ through $q^p$, and lies in the image of primary operations, whereas $v_1^2v_2$ does not. Thus the cutoff is optimal.\qedhere
\end{proof}
Each additional pole order raises the cutoff by one. For holomorphic $F$, the expansion $1+q+O(q^2)$ uniquely selects $A^2B$ and recovers $b_1$. In \S~\ref{sec:two-strings} we identify the corresponding M-string observable and its integral lift. We require polynomiality before reduction, since even pole coefficients vanish modulo two.

\section{Three-torsion and the weight-five modular form}
\label{sec:two-strings}

We derive $K_5$ directly from the M-string genus. Windings one and two select three-torsion independently of the chosen level structure. At the mark, the fifth logarithmic mass derivative gives the weight-five form detecting the polarization sign and fixes its lift in the Hirzebruch coordinate.

\subsection{Three-torsion selection and mass derivatives at the marked point}
\label{Sec:3-tor}
\paragraph{The one- and two-string genera.}
Dividing out the two tensor multiplet contributions isolates the BPS states of wrapped M-strings between the fivebranes \cite[\S~4.1, Eqs.~(4.6)--(4.8)]{Mstrings}. At opposite rotations this gives
\[
 \frac{Z^{(2)}}{(Z^{(1)})^2}
 =1+\sum_{j\ge1}(-Q_f)^j Z_j(m),\qquad
 Z_j(m)=Z_j(m;h):=\widehat Z^{(2)}_j(\tau,m;h,-h).
\]
The superscript counts fivebranes. With $Q_f=e^{2\pi i t_f}$ the fugacity associated with fivebrane separation, $(-Q_f)^j q^NY^\ell$ records winding $j$, momentum $N$ and transverse charge $\ell$ in the sign convention of \cite{Mstrings}. We differentiate in $m$ at fixed $\tau,h$ and write $\theta(z)=\vartheta_1(z\mid\tau)$.

\begin{figure}[!ht]
\centering
\begin{tikzpicture}[x=1cm,y=1cm,font=\small,line cap=round]
\foreach \x/\heading in {0/{(a) Winding sectors},5.25/{(b) Translation by $h$},10.5/{(c) Marked flex}}{
 \node[font=\small\bfseries] at (\x,1.92) {\heading};}
\foreach \x in {2.62,7.88} \draw[black!22] (\x,-1.75)--(\x,2.13);
\node at (-1.42,.78) {$j=1$};
\node at (-1.42,-.56) {$j=2$};
\begin{scope}[line width=.65pt]
\draw[blueFig,fill=blueFig!12] (.28,.51) rectangle ++(.54,.54);
\draw[blueFig,fill=blueFig!12] (-.47,-.83) rectangle ++(1.08,.54);
\draw (.07,-.83)--(.07,-.29);
\draw[orangeFig,fill=orangeFig!14] (1.15,-1.1) rectangle ++(.54,1.08);
\draw (1.15,-.56)--(1.69,-.56);
\end{scope}
\node[font=\small,text height=1.7ex,text depth=.5ex] at (0,-1.56) {One fixed point, then two};
\begin{scope}[shift={(5.25,.12)}]
\foreach \a/\t in {90/0,210/h,330/{2h}}{
\draw[blueFig,-{Stealth[length=5pt]},thick] ({\a+5}:1.03) arc[start angle=\a+5,end angle=\a+113,radius=1.03];
\fill[orangeFig] (\a:1.03) circle (2pt);
\node at (\a:1.33) {$\t$};}
\node at (0,0) {$3h=0$};
\end{scope}
\node[font=\small,text height=1.7ex,text depth=.5ex] at (5.25,-1.56) {$0\mapsto h\mapsto 2h\mapsto 0$};
\begin{scope}[shift={(10.5,.44)},x=1.72cm,y=1.36cm]
\draw[dashed,orangeFig] (-1.12,0)--(1.16,0) node[below left,yshift=-2pt,font=\footnotesize] {$y=0$};
\pgfmathsetmacro{\rootC}{0.629960525}
\draw[blueFig,thick] plot[domain=-1.085:1.23,samples=141,variable=\t]
 ({\t*\t-\rootC},{-.5+\t*sqrt((\t*\t-\rootC)^2-\rootC*(\t*\t-\rootC)+\rootC^2)});
\fill[orangeFig] (0,0) circle (2pt) node[above left,yshift=2pt] {$P$};
\end{scope}
\node[font=\small,text height=1.7ex,text depth=.5ex] at (10.5,-1.56) {$y^2+y=x^3$};
\end{tikzpicture}
\caption{\footnotesize The balanced comparison and the marked flex. The row and column contribute equally at opposite rotations. At nonzero three-torsion the translates form a closed orbit. In the illustrative nonsingular cubic in (c), setting $y=0$ gives $x^3=0$, so the tangent meets the curve three times at $P=(0,0)$.}\label{fig:orbit-flex}
\end{figure}
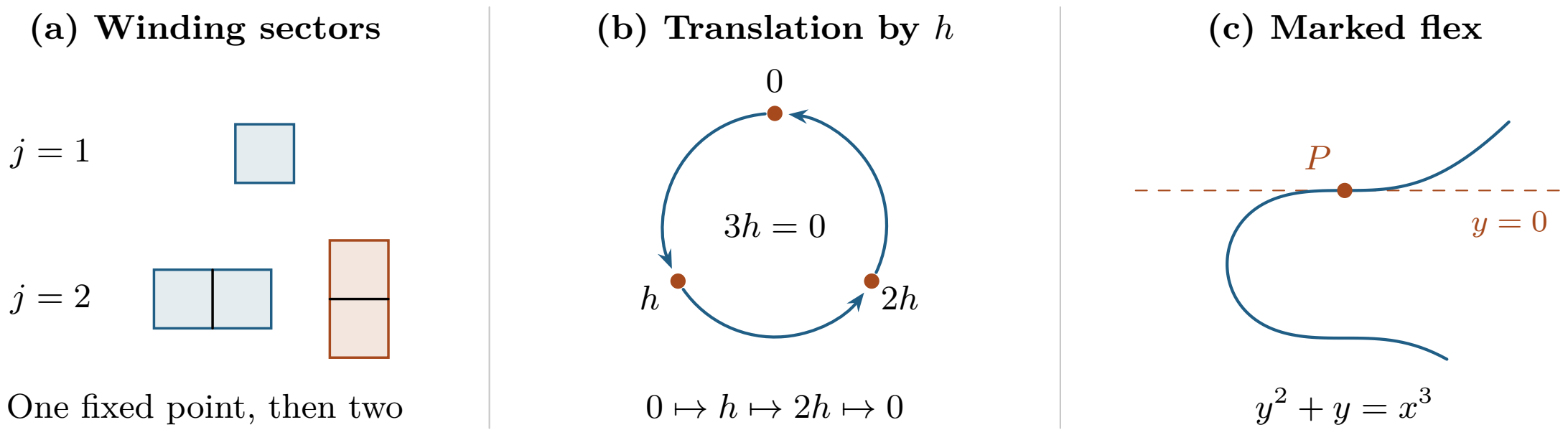

We localize on $\operatorname{Hilb}^j(\mathbb C^2)$, the space of length-$j$ subschemes of the rotation plane. Its torus-fixed monomial ideals correspond to Young diagrams $\lambda$ with $j$ boxes (Figure~\ref{fig:orbit-flex}(a)). At winding one $Z_1(m)=\theta(m)^2/\theta(h)^2$. At winding two the row $(2)$ and column $(1,1)$ give
\begin{equation}\label{eq:two-charge}
 Z_2(m)=\frac{2\theta(m)^2\theta(m+h)\theta(m-h)} {\theta(h)^2\theta(2h)^2}.
\end{equation}
Box $(i,a)$ contributes the matter-to-tangent ratio $\theta(-m+sh)\theta(-m-sh)/\theta(Lh)^2$, with $s=\lambda_i-a-i+1$ and hook length $L=\lambda_i-a+\lambda_a^t-i+1$ ($\lambda^t$ denotes transpose). Both diagrams have hook lengths $2,1$ and contribute equally since their shifts $\{1,0\}$ and $\{0,-1\}$ differ by sign. We require $2h\ne0$ to avoid zero denominators.

\paragraph{Balanced logarithmic mass derivatives.}
At $m=h$, $\theta(m-h)$ vanishes simply at both fixed points. Thus
\[
 Z_1(h)=1,\qquad Z_2(h)=0,\qquad Z_2'(h)=\frac{2\theta'(0)}{\theta(2h)}\ne0 .
\]
The factor two motivates the insertion in \S~\ref{sec:det}. To avoid a logarithmic pole, divide out the zero at $u=m-h=0$ and normalize both functions to one there in characteristic zero,
\[
 R_{1,h}(u)=\frac{Z_1(h+u)}{Z_1(h)},\qquad
 R_{2,h}(u)=\frac{Z_2(h+u)}{u Z_2'(h)}.
\]
By \eqref{eq:two-charge}, the multiplicities of the theta factors at arguments $u,h+u,2h+u$ in $a\log R_{2,h}+b\log R_{1,h}$ are $a,2a+2b,a$. Equalizing them selects $(2,-1)$ up to scale. Thus
\begin{equation}
\label{eq-logder}
 \frac{R_{2,h}(u)^2}{R_{1,h}(u)}
 =\left(
 \frac{\theta(u)}{u\theta'(0)}
 \frac{\theta(h+u)}{\theta(h)}
 \frac{\theta(2h+u)}{\theta(2h)}
 \right)^2,\qquad
 D_j(h)=\left.\partial_u^j\log\frac{R_{2,h}(u)^2}{R_{1,h}(u)}\right|_{u=0}.
\end{equation}
Theta multipliers add at most quadratic terms to the logarithm. Thus $D_3,D_5$ are the first odd derivatives invariant under these changes. They descend under period shifts of $h$ and test orbit closure (Figure~\ref{fig:orbit-flex}(b)). We use additive $u$ and the lift $P=1/3$ for $\kappa_1$. Proposition~\ref{prop:mass-current} uses $Z_2/Z_1^2$ instead to cancel elliptic multipliers.
Let $\wp$ have lattice $\Z+\tau\Z$ and invariants $g_2,g_3$. On $Y_\wp^2=X_\wp^3-g_2X_\wp/4-g_3/4$, $(X_\wp,Y_\wp)=(\wp,\wp'/2)$, the tangent at $h$ has slope $\sigma_{\rm tan}(h)=\wp''(h)/(2\wp'(h))$ and third intersection $-2h$ by the group law. Triple contact (a flex) means $3h=0$ (Figure~\ref{fig:orbit-flex}(c)). We scale the differential to match \eqref{eq:eisenstein-generators}.

\begin{prop}[Theta derivatives at the marked flex]\label{thm:flex-response}
Put $P=1/3$, $\lambda=-2\sqrt3\,\pi$ and $L_{\theta}=\log\theta$ locally. For the invariant differential $\lambda\,dz$ the Weierstrass cubic with marked flex is
\[
 y^2+a_1xy+a_3y=x^3,\qquad P=(0,0),\qquad a_1=\mathbf{E}_1,\quad 27a_3=\mathbf{E}_3.
\]
In the theta trivialization,
\[
 L_{\theta}'(P)={\tfrac{1}{\sqrt3}}\pi\mathbf{E}_1,\qquad L_{\theta}'''(P)={\tfrac{8}{3\sqrt3}}\pi^3\mathbf{E}_3,\qquad
 L_{\theta}^{(5)}(P)=36L_{\theta}'(P)^2 L_{\theta}'''(P).
\]
\end{prop}
\begin{proof}
With differential $dz$, set $x_0=\wp-\wp(P)$ and $y_0=Y_{\wp}-Y_{\wp}(P)-\sigma_{\rm tan}(P)x_0$. Triple contact gives $3\wp(P)=\sigma_{\rm tan}(P)^2$ and the flex form $y_0^2+2\sigma_{\rm tan}(P)x_0y_0+\wp'(P)y_0=x_0^3$ \cite[Props.~3.1--3.2]{MR}.

The duplication identity
\[
 \wp'(z)=-\theta'(0)^3\frac{\theta(2z)}{\theta(z)^4}
\]
follows by comparing the three simple zeros at the nonzero half-periods and the principal part at zero. Logarithmic
differentiation and $2P=1-P$ give $2\sigma_{\rm tan}(P)=2L_{\theta}'(2P)-4L_{\theta}'(P)=-6L_{\theta}'(P)$.
As $L_\theta''+\wp$ is elliptic without poles, $L_\theta'''=-\wp'$. The factor $36$ follows from $\wp'''=12\wp\wp'$ and triple contact,
\[
 L_\theta^{(5)}(P)=12\wp(P)L_\theta'''(P)=36L_\theta'(P)^2L_\theta'''(P),\qquad
 \wp(P)=\tfrac13\sigma_{\rm tan}(P)^2=3L_\theta'(P)^2.
\]

Finally the logarithmic derivative of the theta product is
\[
 L_{\theta}'(z)=\pi\cot(\pi z)+4\pi\sum_{d\ge1} \sin(2\pi dz)\frac{q^d}{1-q^d}
\]
near $P$. Since $\sin(2\pi d/3)=\sqrt3\,\chi_3(d)/2$, this series and its second derivative give the first and third derivatives in the statement. For $x=x_0/\lambda^2$, $y=y_0/\lambda^3$, we get $a_1=2\sigma_{\rm tan}(P)/\lambda=\mathbf E_1$, $a_3=\wp'(P)/\lambda^3=\mathbf E_3/27$ and $dx/(2y+a_1x+a_3)=\lambda\,dz$. The unit $\lambda/(2\pi i)=1+2\zeta$ preserves the mod-two comparison.
\end{proof}

The common zeros of $D_3,D_5$ select $h$. The individual two-string derivatives $\kappa_j$ there need not vanish. The flex identity gives their normalized factorization $K_5=K_1^2K_3$.

\begin{thm}[Detection of three-torsion and the fifth logarithmic derivative]\label{thm:two}
Let $C_\tau$ be smooth and $2h\ne0$.
\begin{mathparts}
\item \parthead{Simultaneous vanishing criterion.} The balanced logarithmic derivatives satisfy
\begin{equation}\label{eq:three-test}
 D_3(h)=D_5(h)=0\quad\Longleftrightarrow\quad 3h=0 .
\end{equation}
Each common zero has multiplicity one over $\mathbb C$. Among nonzero constant linear combinations of $\log R_{2,h},\log R_{1,h}$, a vanishing third derivative at one nonzero flex determines the balanced combination up to scale.
\item \parthead{Exceptional zeros.} For $g_2\ne0$ four additional points satisfy $D_3=0$ alone. Generically twelve additional points satisfy $D_5=0$ alone.
\item \parthead{Mass derivatives at the marked point.} At the lift $P=1/3$ put $R_P=R_{2,P}$. Then
\begin{equation}\label{eq:relative-two}
 R_P(u)=\frac{\theta(P+u)}{\theta(P)} \frac{\vartheta_1(3u\mid3\tau)}
            {3u\,\vartheta_1'(0\mid3\tau)} .
\end{equation}
Write $\kappa_j=\left.\partial_u^j\log R_P(u)\right|_{u=0}$. For odd $j$, $\kappa_j=L_{\theta}^{(j)}(P)$.
Thus $\kappa_5=36\kappa_1^2\kappa_3$. Normalizing by $K_j=\kappa_j/[q^0]\kappa_j$ for $j=1,3,5$ removes the numerical factors and gives
\[
 K_1=\mathbf{E}_1,\qquad K_3=\mathbf{E}_3,\qquad K_5={\tfrac{\sqrt3}{32\pi^5}}\kappa_5=K_1^2K_3=27a_1^2a_3 .
\]
\end{mathparts}
\end{thm}
\begin{proof}
\leavevmode
\begin{mathparts}
\item By \eqref{eq:two-charge} the logarithm defining $D_j$ is, up to a constant, $2\log(\theta(u)/u)+2L_{\theta}(h+u)+2L_{\theta}(2h+u)$. The first term
is even. Hence $L_{\theta}'''=-\wp'$ and $\wp'''=12\wp\wp'$ give
\begin{align*}
 D_3(h)&=-2\big(\wp'(h)+\wp'(2h)\big),\\
 D_5(h)-12\wp(2h)D_3(h)&=-24\wp'(h)\big(\wp(h)-\wp(2h)\big).
\end{align*}
At a nonzero flex the third derivative of $a\log R_{2,h}+b\log R_{1,h}$ is $-(a+2b)\wp'(h)$ by parity at $2h=-h$. Its vanishing forces $(a,b)$ proportional to $(2,-1)$.

Since $\wp'(h)\ne0$ and $\wp$ identifies points up to sign, a common zero requires $2h=\pm h$. Only $2h=-h$ is admissible, and parity then gives
both vanishings. The derivative in $h$ of the second right-hand side is $-72\wp'(h)^2$ there. This proves reducedness.
\item The tangent identities $\wp(2h)=\sigma_{\rm tan}(h)^2-2\wp(h)$ and $\sigma_{\rm tan}'=6\wp-2\sigma_{\rm tan}^2$ give
\[
 D_3(h)=-4\sigma_{\rm tan}(h)\big(\wp(h)-\wp(2h)\big).
\]
For $g_2\ne0$ the two nonzero roots of $6\wp^2-g_2/2=0$ each lift to two horizontal tangencies with $\wp'\ne0$ (otherwise the cubic has a multiple root). There $\wp(2h)=-2\wp(h)\ne\wp(h)$, so $D_5\ne0$. For $g_2=0$ the horizontal tangencies are flexes.

For the fifth derivative put $x=\wp(h)$, $p=4x^3-g_2x-g_3=\wp'(h)^2$ and $b=3x^2-g_2/4$. Then
\[
 D_5=-24(x-\wp(2h))\bigl(\wp'(h)+2\sigma_{\rm tan}(h)\wp(2h)\bigr).
\]
Multiplying the second factor by $p\wp'(h)$ gives $H=p^2+2b^3-4xbp$. Six simple roots avoiding $p=0$ and the flex locus $3xp-b^2=0$ suffice, since each lifts to two points. These conditions are open by the discriminant and resultants, so one smooth example suffices. At $g_2=0$ the flex polynomial is $3x(x^3-g_3)$ and $H=22x^6+4g_3x^3+g_3^2$ has discriminant $-72g_3^2\ne0$ in $x^3$. At $x^3=0,g_3/4,g_3$ it takes values $g_3^2,\tfrac{27}{8}g_3^2,27g_3^2$, respectively. This gives twelve additional points generically.
\item For $h=P$ the mass numerator in \eqref{eq:two-charge} is proportional to $\theta(P+u)\theta(u-P)\theta(u)\theta(u+P)$.
The last three factors multiply to a constant times $\vartheta_1(3u\mid3\tau)$. The sines give a multiple of $\sin(3\pi u)$ and $\prod_{j=0}^2(1-\zeta^j X)=1-X^3$ combines the oscillators into powers of $q^3$. The degree-three isogeny $u\mapsto3u$ induces $C_\tau/\langle P\rangle\cong C_{3\tau}$. Dividing by the linear term gives \eqref{eq:relative-two}. Its second factor is even, so its logarithm contributes no odd derivatives. Proposition~\ref{thm:flex-response} now gives the stated identities and $K_5=\mathbf E_1^2\mathbf E_3$ is holomorphic at both cusps. Four differentiations of the series for $L_\theta'$ give
\begin{equation}\label{eq:K5}
 K_5=1+3\sum_{d\ge1}\chi_3(d)d^4\frac{q^d}{1-q^d} =1+3q+O(q^2).\qedhere
\end{equation}
\end{mathparts}
\end{proof}

\begin{rem}[The even factor and winding independence]
At $P$ the odd winding-one derivatives are $2\kappa_j$, so both normalized fifth derivatives give $K_5$ despite the simple zero unique to winding two. By \eqref{eq:relative-two},
\[
 \frac{R_{2,P}(u)^2}{R_{1,P}(u)} =\left(\frac{\vartheta_1(3u\mid3\tau)}
             {3u\,\vartheta_1'(0\mid3\tau)}\right)^2 .
\]
This factor is even in $u$ and expands in $q^3$. Each removed three-box rim hook supplies one copy. Thus at winding $3k+2$ the normalized leading Laurent coefficient retains the same odd logarithmic derivatives (Theorem~\ref{thm:winding-core}).
\end{rem}

\subsection{The Real transfer and integral reconstruction}\label{sec:reconstruction}
The odd momentum-one coefficient $3$ in \eqref{eq:K5} determines the polarization sign. Together with the constant term it recovers the full Real transfer modulo two in the holomorphic sector (Theorem~\ref{thm:hol}). Before reduction the same two coefficients determine the integral lift under the polynomiality hypothesis of Theorem~\ref{thm:exact-weight-five}.
\begin{cor}[Detection of the transfer by the fifth logarithmic derivative]\label{cor:response-transfer}
On the unit probe of Corollary~\ref{cor:separation}, identify the divisor point with $P$ by the chosen marked isomorphism. Then
\[
 \bar\phi(v_1^2v_2)=\overline K_5,\qquad [b_1]\Rtr(v_1^2v_2)=[q]\overline K_5=1\quad\text{in }\F_2 .
\]
More generally, for $d\in E(2)_{10}$ with holomorphic reduced image $F=\bar\phi(d)$, one has $\Rtr(d)=b_1$ if and only if
$F(q)=1+q+O(q^2)$.
\end{cor}
\begin{proof}
The reduction of $\mathbf{E}_1^2\mathbf{E}_3$ is $A^2B=\bar\phi(v_1^2v_2)$, and the coefficient $3$ in \eqref{eq:K5} reduces to one.
For $F(q)=\xi_0+\xi_1q+O(q^2)$, Theorem~\ref{thm:hol} gives $\Rtr(d)=\xi_1 b_1+(\xi_0+\xi_1)b_2$. Independence of $b_1,b_2$ gives
the criterion.
\end{proof}

Thus momentum one reproduces the Dirac-index sign on the unit probe (Corollaries~\ref{cor:separation}, \ref{cor:response-transfer}),
\[
 \varepsilon_{\rm pol}(x_A,y_B)=(-1)^{\operatorname{ind}(D_{x_A\bar y_B})}
 =(-1)^{[b_1]\mathcal P_{{\mathcal{E}_B}}({\mathcal{E}_A})}
 =(-1)^{[q]\overline K_5}=-1 .
\]
\begin{rem}[Normalization before reduction modulo two]\label{rem:normalization-order}
Both $Z_2(P+u)$ and $Z_2'(P)$ contain the factor of two in \eqref{eq:two-charge}. Reducing first loses the information needed to form $R_P$. We normalize in characteristic zero and then reduce. The determinant insertion of Theorem~\ref{thm:integral} makes the linear coefficient invertible at two.
\end{rem}

\begin{thm}[Integral reconstruction and sharp congruence]\label{thm:exact-weight-five}
\leavevmode
\begin{mathparts}
\item \parthead{Integral inversion.} Suppose $d\in E(2)_{10}$ and $\phi_{\rm wt}(d)\in\mathcal O[\mathbf{E}_1,\mathbf{E}_3]$. Writing $\phi_{\rm wt}(d)=\xi_0+\xi_1q+O(q^2)$, one has
\begin{equation}\label{eq:inverse-coeff}
 d=\tfrac19\bigl((30\xi_0-\xi_1)v_1^2v_2+(39\xi_0-\xi_1)v_1^5\bigr).
\end{equation}
\item \parthead{Unique reconstruction.} The unique input in this coordinate with $\phi_{\rm wt}(d)=K_5$ is
\[
 d_{\mathrm M}=3v_1^2v_2+4v_1^5=(3+4t)v_1^2v_2,\qquad \Rtr(d_{\mathrm M})=\Rtr(v_1^2v_2)=b_1 .
\]

\item \parthead{Sharp congruence.} The constant-term normalization $F_0=\phi(v_1^2v_2)/[q^0]\phi(v_1^2v_2)$ satisfies $F_0\equiv K_5\pmod4$, with
$[q](F_0-K_5)=36\not\equiv0\pmod8$.
\item \parthead{Failure without polynomiality.} For every $N\ge1$, $d_{\mathrm M}^{(N)}=d_{\mathrm M}\big(1-(1+t)^N\big)$ comes from a primary operation after pairing and has zero first transfer coefficient, yet
$\phi_{\rm wt}\big(d_{\mathrm M}^{(N)}\big)=K_5-9^Nq^N+O(q^{N+1})$.
\end{mathparts}
\end{thm}
\begin{proof}
\leavevmode
\begin{mathparts}
\item Since $\mathbf E_3=\phi_{\rm wt}(3v_2+4v_1^3)$ and $\mathbf E_1=\phi_{\rm wt}(v_1)$, the polynomial substitution is invertible over $\mathcal O$ and its localization is injective. Polynomiality therefore forces $d=\alpha v_1^2v_2+\beta v_1^5$ with $\alpha,\beta\in\Z_{(2)}$ by weight. From \eqref{eq:eisenstein-generators} and \eqref{eq:K5}, $K_5$ and $\mathbf E_1^5$ have Fourier determinant $30-3=27$. Modulo $q^2$ the basis images are $\tfrac13(K_5-4\mathbf E_1^5)\equiv-1-39q$ and $\mathbf E_1^5\equiv1+30q$. Hence
\[
 \vcenter{\hbox{\scalebox{0.85}{$\begin{pmatrix}\xi_0\\\xi_1\end{pmatrix}$}}}=
 \vcenter{\hbox{\scalebox{0.85}{$\begin{pmatrix}-1&1\\-39&30\end{pmatrix}$}}}
 \vcenter{\hbox{\scalebox{0.85}{$\begin{pmatrix}\alpha\\\beta\end{pmatrix}$}}}.
\]
Since the determinant $9$ is a unit at two, inversion gives \eqref{eq:inverse-coeff} over $\Z_{(2)}$ and modulo every $2^r$ for $r\ge1$.
\item Multiplying the formula for $\mathbf E_3$ by $\mathbf E_1^2$ gives $K_5=\phi_{\rm wt}(3v_1^2v_2+4v_1^5)$ directly. Equivalently, \eqref{eq:inverse-coeff} sends $(1,3)$ to $(3,4)$, reducing to $(1,0)$ for the transfer.
\item We have
\[
 F_0=\phi_{\rm wt}(-v_1^2v_2)=\tfrac13(4\mathbf{E}_1^5-K_5),\qquad F_0-K_5=\tfrac43(\mathbf{E}_1^5-K_5).
\]
The linear coefficient $(4/3)(30-3)=36$ distinguishes the forms modulo eight.
\item Since $d_{\mathrm M}^{(N)}\in v_1^5R$, Corollary~\ref{cor:separation} applies. By the expansion of $\phi_{\rm wt}(t)$ in \S~\ref{sec:character},
\[
 K_5-\phi_{\rm wt}\big(d_{\mathrm M}^{(N)}\big) =K_5\big(1+\phi_{\rm wt}(t)\big)^N=9^N q^N+O(q^{N+1}).\qedhere
\]
\end{mathparts}
\end{proof}

In the parameter $t$ of Kriz and the author \cite[\S~4]{KS}, the lift is $(3+4t)v_1^2v_2$. Only the constant term survives transfer here. The integers $3,4$ give the target for the family index in \S~\ref{sec:triplet}.

\paragraph{Proof of the Main Correspondence Theorem, part (ii).}
In the notation of the Introduction, Theorem~\ref{thm:exact-weight-five}(i) and Corollary~\ref{cor:separation} give
\[
 \mathcal H_{10}=\Z_{(2)} v_1^2v_2\oplus \Z_{(2)} v_1^5,\qquad
 \mathcal H_{10}\cap\mathcal I_{10}=2\Z_{(2)} v_1^2v_2\oplus \Z_{(2)} v_1^5 .
\]
In the bases $(v_1^2v_2,v_1^5)$ and $(K_5,\mathbf E_1^5)$ the substitution matrix
$\bigl(\begin{smallmatrix}1/3&0\\-4/3&1\end{smallmatrix}\bigr)$ has unit determinant $1/3$ and sends the intersection onto $\mathcal J_5=2\Z_{(2)}K_5\oplus\Z_{(2)}\mathbf E_1^5$. Thus primary operations give exactly the forms with even momentum-one coefficient. Indeed, put $\lambda(d)=[b_1]\Rtr(d)$ and $\mu(F)=[q]\bar F$. The linear coefficients $3,30$ give the commutative diagram with exact rows
\[
\begin{tikzcd}[column sep=3.7em,row sep=1.15em]
  0 \arrow[r] &
  \mathcal H_{10}\cap\mathcal I_{10} \arrow[r,hook] \arrow[d,"\cong"'] &
  \mathcal H_{10} \arrow[r,two heads,"\lambda"] \arrow[d,"\phi_{\rm wt}"',"\cong"] &
  \F_2 \arrow[r] \arrow[d,equal] & 0 \\
  0 \arrow[r] &
  \mathcal J_5 \arrow[r,hook] &
  \mathcal M_5 \arrow[r,two heads,"\mu"'] &
  \F_2 \arrow[r] & 0
\end{tikzcd}
\]
The two integral Fourier coefficients distinguish the lifts by Theorem~\ref{thm:exact-weight-five}(i). Their difference $d_{\mathrm M}-v_1^2v_2=2(v_1^2v_2+2v_1^5)$ lies in the kernel of the full Real transfer.

\paragraph{Global regularity and reconstruction from finitely many Fourier coefficients.}
On $\mathbf E_1\ne0$ put $z=\mathbf E_3/\mathbf E_1^3$. In characteristic zero,
\[
 \frac{\phi_{\rm wt}(v_1^2v_2f(t))}{\mathbf{E}_1^5} =\frac{z-4}{3}f\left(\frac{3}{z-4}\right).
\]
For $\deg f=r\ge2$ the pole of order $r-1$ at $z=4$ lies on a smooth fiber since $z^3(1-z)\ne0$. Thus cusp regularity alone is insufficient. Table~\ref{tab:pole-comparison} tracks specialization to $z=0$. For $d_{\mathrm M}^{(N)}$ the order drops from $N$ to $N-1$ (regular for $N=1$). Doubling the $f=t^2$ example of Theorem~\ref{thm:hol}(ii) gives $2v_1^8v_2^{-1}$ with a simple interior pole and zero reduction, proving $\mathcal H_{10}\subsetneq\mathcal H_{10}^{\rm red}$.

\smallskip 
The full localized image determines $d$ by injectivity. Yet without polynomiality, primary operations after pairing can reproduce any finite list of $2$-local Fourier coefficients. For $H\in\Z_{(2)}[[q]]$ expand $H/\mathbf E_1^5$ in $s=1+\phi_{\rm wt}(t)=9q+O(q^2)$ and truncate below degree $N$ to $p_N(s)$ over $\Z_{(2)}$. Then
\[
 \phi_{\rm wt}\bigl(v_1^5p_N(1+t)\bigr)\equiv H\pmod{q^N},
 \qquad v_1^5p_N(1+t)\in v_1^5R .
\]
The image of primary operations after pairing is therefore dense in the $q$-adic topology on these expansions.

\smallskip 
\begin{table}[!ht]
\centering\small\renewcommand{\arraystretch}{1.22}
\rowcolors{2}{tabshade}{white}
\begin{tabular}{lcc}
\hline\noalign{\vskip 2pt}
\textbf{Quantity} & \textbf{Characteristic zero} & \textbf{Characteristic two}\\\noalign{\vskip 1pt}\hline\noalign{\vskip 2pt}
Weight-zero coordinate $z$ & $\mathbf E_3/\mathbf E_1^3$ & $B/A^3$\\
Image of $t$ & $3/(z-4)$ & $1/z$\\
Possible pole & $z=4$ & $z=0$\\
Geometric location & Smooth interior fiber & Width-three cusp\\
Reconstruction & Integral representative & Mod-two obstruction\\
\hline
\end{tabular}
\caption{\footnotesize The interior pole allowed by inversion of $v_2$ specializes to the second cusp modulo two. Its order can drop under reduction.}\label{tab:pole-comparison}
\end{table}

\begin{rem}[Dependence on the complex orientation]\label{rem:flex-orientation}
\leavevmode
\begin{mathparts}
\item \remparthead{Weierstrass coordinate.} At the identity of the flex cubic take the local parameter $r=-x/y$ and put $w=-1/y$. Then $w=r^3+a_1rw+a_3w^2$ and
\[
 \omega=\frac{dr}{1-a_1r-2a_3w}
 =\bigl(1+a_1r+a_1^2r^2+(a_1^3+2a_3)r^3+O(r^4)\bigr)\,dr .
\]
Integrating gives the logarithm with Cartier $2$-typical coefficients $\ell_1=a_1/2$, $\ell_2=(a_1^3+2a_3)/4$. Hazewinkel's recursion $v_1=2\ell_1$, $v_2=2\ell_2-\ell_1v_1^2$ \cite[Appendix~A2]{Ravenel} gives
\[
 v_1^{\mathrm W}=a_1,\qquad v_2^{\mathrm W}=a_3,\qquad (v_1^{\mathrm W})^2v_2^{\mathrm W}={\tfrac1{27}}K_5 .
\]
\item \remparthead{Integral representative.} Cusp normalization gives $K_5$ in the Weierstrass coordinate. The Hirzebruch substitution $\phi_{\rm wt}(v_2)=9a_3-\tfrac43a_1^3$ gives the lift $3v_1^2v_2+4v_1^5$. Precomposing the normalized logarithm with $u\mapsto u+su^4+O(u^5)$ adds $2s$ to $v_2$ and fixes $v_1$. Through degree four, $s=\tfrac23a_1^3$ and $s=\tfrac23a_1^3-4a_3$ yield $9a_3$ and $a_3$, respectively.

The ratio $(v_2+\tfrac43v_1^3)/v_2=1+\tfrac43t$ has no polynomial inverse in $R$. Thus the generator change fails to induce an automorphism of the periodic ring before completion. Its inverse factor $\sum_{j\ge0}(-4t/3)^j$ exists after $2$-adic completion. Interpreting $3,4$ microscopically requires the Hirzebruch coordinate of \S~\ref{sec:det} and the normalization of Corollary~\ref{rem:calibration}.
\end{mathparts}
\end{rem}

\subsection{Supersingular characterization of the weight-five form}
Why does the fifth derivative stand out? Degree ten requires weight five. Geometrically, the reductions $\overline K_{2j+3}=A^{2j}B$ all have Fourier series $B(q)$ since $A(q)=1$, yet only $\overline K_5$ vanishes to order two like $\bar\phi(v_1^2v_2)$.
The formal logarithm in $r=-x/y$ begins with $r+a_1r^2/2$, so the formal group doubling map is $[2](r)=2r-a_1r^2+O(r^3)$. Thus the Hasse invariant $A=a_1\bmod2$ cuts out the supersingular divisor where $a_3$ is a unit. We measure orders with the differential fixed on the chart $B=1$, using $\eta=A$. The coarse parameter is $\eta^3$.

\begin{prop}[Odd logarithmic derivatives and supersingular vanishing orders]\label{thm:odd-flex}
For $j\ge0$ put $K_{2j+3}=\kappa_{2j+3}/[q^0]\kappa_{2j+3}$. This is a polynomial of weight $2j+3$ in $K_1,K_3$ over
$\mathbb Z_{(2)}$ and satisfies
\[
 K_{2j+3}\equiv \mathbf{E}_1^{2j}\mathbf{E}_3 \pmod4.
\]
Its reduction has vanishing order $2j$ along the supersingular divisor on the smooth chart. Thus $K_5$ is the unique member of
this family of order two there.
\end{prop}
\begin{proof}
Each pair of differentiations of the cubic raises the weight by two. For the invariant derivative $D=\lambda^{-1}\partial_z$ dual to $\lambda\,dz$ in Proposition~\ref{thm:flex-response}, put
\[
 V=Dx=2y+a_1x+a_3,\qquad W(x)=V^2=4x^3+(a_1x+a_3)^2.
\]
Then $DV=J(x)=W'(x)/2=6x^2+a_1(a_1x+a_3)$ and $J'(x)=12x+a_1^2$, where primes denote derivatives in $x$. Since $\lambda^2x=\wp-\wp(P)$ and
$L_{\theta}'''=-\wp'$, we have $D^{n-2}x(P)=-\lambda^{-n}\kappa_n$ for odd $n\ge3$.
The scalar cancels in the normalization.

Starting with $f_0(x)=1$, set
\[
 f_{j+1}=W f_j''+3Jf_j'+J'f_j,\qquad H_{2j+3}=a_3 f_j(0).
\]
Since $D^2(f_jV)=f_{j+1}V$ and $V(P)=a_3$, we have $H_{2j+3}=D^{2j+1}x(P)$ of weight $2j+3$ for weights $(2,1,3)$ on $(x,a_1,a_3)$. Inductively $f_j$ is constant in $x$ modulo four, so $f_{j+1}\equiv a_1^2 f_j$ since $J'\equiv a_1^2$. Thus $H_{2j+3}\equiv a_1^{2j}a_3\pmod4$. Its cusp value at $(1,1/27)$ is a unit congruent to $1/27$ modulo four. Normalizing and substituting $(K_1,\tfrac1{27}K_3)$ gives the asserted polynomial and congruence. Since $a_3$ is a unit here, the order is exactly $2j$.
\end{proof}

The supersingular expansion recovers the entire transfer even when the reduced image has a pole at the second cusp.
\begin{prop}[The Real transfer at the supersingular point]\label{prop:supersingular-transfer}
Over $k[[\eta]]$ consider the family $y^2+\eta xy+y=x^3$. For $d=v_1^2v_2f(t)\in E_{10}$ let $F_\eta$ be the restriction of $F=\bar\phi(d)$ to this family. Then
\begin{equation}\label{eq:height-detector}
 F_\eta=\eta^2\bar f(\eta^3),\qquad [\eta^{2+3j}]F_\eta=[b_{j+1}]\Rtr(d)\quad(j\ge0).
\end{equation}
The coefficient $d$ arises from a reduced primary operation on the unit stable product after pairing with ${\mathcal{E}_B}$ if and only if $\eta^5\mid F_\eta$. If $F$ is holomorphic, then
\[
 [\eta^2]F_\eta=[q]F(q).
\]
\end{prop}
\begin{proof}
The discriminant $\eta^3-27$ is a unit and $(A,B)=(\eta,1)$. Here $\overline K_{2j+3}$ restricts to $\eta^{2j}$ and $\bar\phi(v_1^2v_2t^j)=A^{2+3j}B^{1-j}$ to $\eta^{2+3j}$. Since $\Rtr(v_1^2v_2t^j)=b_{j+1}$, expansion of $f$ gives \eqref{eq:height-detector}. The next possible exponent after two is five. Thus the condition $\eta^5\mid F_\eta$ is equivalent to $\bar f(0)=0$ (Corollary~\ref{cor:separation}); for holomorphic $F$, Theorem~\ref{thm:hol} identifies the first transfer coefficient with $[q]F(q)$.
\end{proof}

Degree ten and supersingular vanishing order two single out $K_5$. To extract it integrally despite the factor of two in \eqref{eq:two-charge}, we introduce a determinant Euler insertion in \S~\ref{sec:insertion} and extend the calculation to higher winding (Theorem~\ref{thm:winding-core}).

\section{The determinant Euler class and integral normalization}
\label{sec:insertion}\label{sec:det}
\setlength{\abovedisplayskip}{4.25 pt plus 2pt minus 2pt}\setlength{\belowdisplayskip}{4.25 pt plus 2pt minus 2pt}

At opposite rotations, the two fixed points contributing
to the winding-two genus give identical terms. The
resulting factor of two poses a problem for integral
normalization, since dividing by two loses the parity
information needed to recover the polarization sign.
We therefore introduce an insertion associated with
the determinant of the tautological bundle. At the
marked point it replaces the factor of two by three,
which is invertible in $\Z_{(2)}$, while preserving
the normalized logarithmic mass derivatives.

\subsection{The flag pushforward and determinant insertion}\label{sec:det-euler}
Write $Z_h(m)=Z_2(m;h)$ and $Z_P(m)=Z_2(m;P)$, $P=1/3$. For $2h\ne0$, \eqref{eq:two-charge} has a double zero at $m=0$ and simple zeros at $m=\pm h$. We follow $m=h$ to $P$, where its degree-one divisor gives $\mathcal L_C=\mathcal O_C(P_C)$ under the marked identification.

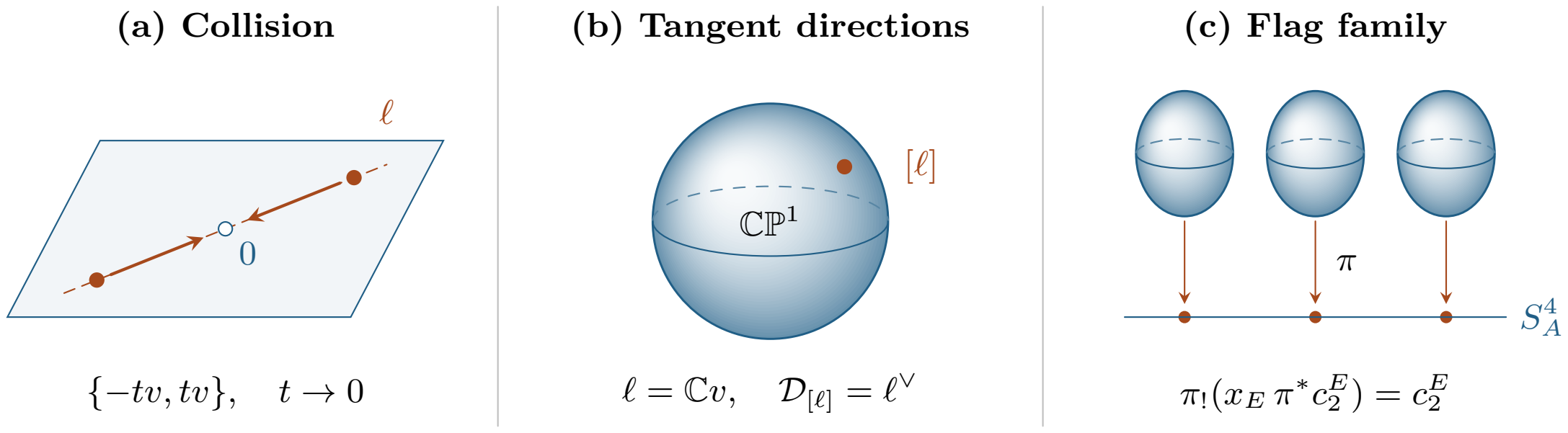
\begin{figure}[!htb]
\centering
\begin{tikzpicture}[font=\small,>=stealth,line cap=round]
\foreach \x/\t in {0/{(a) Collision},5/{(b) Tangent directions},10/{(c) Flag family}}
 \node[font=\small\bfseries] at (\x,1.95) {\t};
\foreach \x in {2.5,7.5} \draw[black!25] (\x,-1.7)--(\x,2.15);
\draw[blueFig,fill=blueFig!6] (-2,-.7)--(1.15,-.7)--(2,.92)--(-1.15,.92)--cycle;
\draw[orangeFig,densely dashed] (-1.48,-.48)--(1.48,.7) node[above=7pt] {$\ell$};
\foreach \s in {-1,1}{
\fill[orangeFig] (1.18*\s,.11+.47*\s) circle(2pt);
\draw[orangeFig,->,thick] (1.05*\s,.11+.42*\s)--(.2*\s,.11+.08*\s);}
\draw[blueFig,fill=white] (0,.11) circle(1.8pt) node[below right] {$0$};
\node at (0,-1.4) {$\{ -tv,tv\},\quad t\to0$};
\modularsphere{5}{.18}{1.08}{1.08}
\draw[blueFig!75,dashed] (3.92,.18) arc(180:0:1.08 and .32);
\draw[blueFig] (3.92,.18) arc(180:360:1.08 and .32);
\fill[orangeFig] (5.68,.68) circle(2pt) node[right=12pt] {$[\ell]$};
\node [inner sep=1pt] at (5,.18) {$\mathbb{CP}^1$};
\node at (5,-1.4) {$\ell=\mathbb Cv,\quad\mathcal D_{[\ell]}=\ell^\vee$};
\foreach \x in {8.8,10,11.2}{
\modularsphere{\x}{.8}{.445}{.575}
\draw[blueFig!75,densely dashed,thin] (\x-.445,.8) arc(180:0:.445 and .135);
\draw[blueFig] (\x-.445,.8) arc(180:360:.445 and .135);
\draw[orangeFig,->] (\x,.18)--(\x,-.58);
\fill[orangeFig] (\x,-.7) circle(1.6pt);}
\draw[blueFig] (8.25,-.7)--(11.75,-.7) node[right] {$S_A^4$};
\node at (10.29,-.2) {$\pi$};
\node at (10,-1.4) {$\pi_!(x_E\,\pi^*c_2^E)=c_2^E$};
\end{tikzpicture}
\caption{\footnotesize From a collision to the flag pushforward. The limiting length-two algebra remembers the line spanned by $v$. Its square-zero ideal is the dual of that line. The fibers in (c) vary over the instanton sphere, with $c_2^E=c_2^E(V_A)$.}\label{fig:punctual-family}
\end{figure}

When two points collide at the origin of the rotation plane $\mathbb C^2$, their length-two subscheme retains a tangent line. Varying the plane over $p\in S_A^4$ gives flags $0\subset\ell\subset V_{A,p}$ (Figure~\ref{fig:punctual-family}). In the sigma model realizing the genus \cite[\S~4.1.4]{Mstrings}, removing the external mass character leaves the fermion bundle $\mathcal T\oplus\mathcal T^\vee$, where $\mathcal T_I=\mathbb C[x,y]/I$ on $\operatorname{Hilb}^2(\mathbb C^2)$. The first Chern class of $\mathcal D=\det\mathcal T$ supplies the two degrees lost in integration over the collision directions $\mathbb{CP}^1$.

\begin{thm}[Recovery of the marked Euler class on the flag family]\label{thm:flag}
Let $V_A$ be a Hermitian ${\rm SU}(2)$ bundle and let $\pi:Y_A=\mathbb P(V_A)\to S_A^4$ parametrize lines, with tautological
line $\ell$.
\begin{mathparts}
\item \parthead{Punctual family.} The relative family of length-two subschemes supported at the origin of each plane is $Y_A$. On it $\mathcal T|_{Y_A}\simeq\mathbf1\oplus\ell^\vee$, $\mathcal D|_{Y_A}=\ell^\vee$ and,
as smooth complex bundles,
\[
 \mathcal T\oplus\mathcal T^\vee \cong\underline{\mathbb C}^{\,2}\oplus(\ell^\vee\oplus\ell),
 \qquad \ell^\vee\oplus\ell\cong\pi^*V_A .
\]
\item \parthead{Oriented pushforward.} For $x_E=c_1^E(\ell^\vee)$ the vertical complex orientation gives
\[
 \pi_!(x_E)=1+\eta_A,\qquad \eta_A\in\red E^0(S_A^4),\qquad \eta_A\,c_2^E(V_A)=0.
\]
\item \parthead{Marked class.} Put $\Pi=1_C\times\pi$. With the fiberwise complex orientation, the $E=E(2)$ pushforward satisfies
\begin{equation}\label{eq:flag-push}
 \Pi_!\!\left(x_E\,v_2c_1^E(\mathcal L_C)\,e_E(\ell^\vee\oplus\ell)\right) =v_2c_1^E(\mathcal L_C)c_2^E(V_A)={\mathcal{E}_A}.
\end{equation}
\end{mathparts}
\end{thm}
\begin{proof}
\begin{mathparts}
\item The quotient consists of constants and linear functions on $\ell$, the latter forming the square-zero ideal $\ell^\vee$. Scheme-theoretically, in the chart $(1,x)$ write $x^2=a+bx$, $y=c+dx$. Over the double origin the trace and determinant of $x$ and the trace of $y$ give $b=-a=2c+db=0$, hence $c=0$ over $\mathbb C$. Conversely $a=b=c=0$ makes both multiplication matrices strictly triangular. The slope $d$ becomes $d^{-1}$ in the $(1,y)$ chart. This ${\rm SU}(2)$-equivariant construction glues over the sphere. The determinant trivialization gives $\pi^*V_A/\ell\cong\ell^\vee$ and the metric splits the sequence, so the rotating pair has Euler class $\pi^*c_2^E(V_A)$.
\item On a fiber a section of $\mathcal O(1)$ has one transverse positive
zero, so $\pi_!(x_E)=1+\eta_A$ with $\eta_A\in\red E^0(S_A^4)$. As in Theorem~\ref{thm:image}, the reduced diagonal of $S^4$ is null. Since $c_2^E(V_A)$ is also
reduced, $\eta_A\,c_2^E(V_A)=0$.
\item Pulling the mass class and the second Chern class outside the pushforward leaves the factor $1+\eta_A$. Its reduced term vanishes by (ii), proving \eqref{eq:flag-push}.\qedhere
\end{mathparts}
\end{proof}

Equation~\eqref{eq:flag-push} recovers the marked class inaccessible from the product charge alone on the unit probe. Proposition~\ref{prop:triplet-comparison} uses this family to realize the integral lift.

\vspace{-1mm}

\begin{rem}[Holonomy on the flag and on a single fiber]\label{rem:single-fiber}
\leavevmode
\begin{mathparts}
\item \remparthead{Global obstruction.} A global order-three rotation with distinct eigenvalues would split $V_A$ into lines, impossible for $c_2(V_A)\ne0$ since every complex line over $S^4$ is trivial.
\item \remparthead{Flags and localization.} The splitting $\ell\oplus\ell^\perp$ allows such a rotation on $\pi^*V_A$. Localization uses the two fixed flags in one fiber, labelled by the characters of $\ell^\vee$, with matter weights $0,0,h,-h$ before the mass shift. We do not assume a common global pushforward.
\end{mathparts}
\end{rem}

\vspace{-2mm} 
\paragraph{Determinant insertion.}
Give the coordinate functions $x,y$ weights $\epsilon_1=h,\epsilon_2=-h$ and $\mathcal D$ no external mass charge. Its $K$-theory Euler class $\mathcal K=\lambda_{-1}(\mathcal D^\vee)=1-\mathcal D^{-1}$ has supercharacter $1-d^{-1}$ at character $d$. At the index level this describes a neutral even state and an odd state of character $d^{-1}$. Write $T=e^{2\pi i h}$ and $Z_h=2B_h$. To form $Z_h^{\mathcal K}(m)=Z_2^{\mathcal K}(m;h)$ we weight each contribution $B_h$ before summing at each momentum.

\begin{prop}[Determinant insertion at winding two]\label{prop:det-insertion}
\leavevmode
\begin{mathparts}
\item \parthead{Family index.} For the vertical Dolbeault orientation,
\[
 \mathcal K|_{Y_A}=1-\ell,\qquad \pi_!^K(1-\ell)=1 .
\]
\item \parthead{Genus with insertion.} At opposite rotations,
\begin{equation}\label{eq:det-twist}
 Z_h^{\mathcal K}(m)=(2-T-T^{-1})B_h(m),\qquad Z_P^{\mathcal K}(m)=3B_P(m).
\end{equation}
In characteristic zero the first mass derivative at $P$ changes by $3/2$, while $K_5$ is unchanged.
\end{mathparts}
\end{prop}
\begin{proof}
\begin{mathparts}
\item Theorem~\ref{thm:flag}(i) gives $\mathcal D|_{Y_A}=\ell^\vee$. The fiberwise constants give the trivial index line, and $H^*(\mathbb P^1,\mathcal O(-1))=0$.
Thus the same determinant line that contributes $x_E$ in \eqref{eq:flag-push} gives the normalized family index.
\item The row and column algebras have bases $(1,x)$ and $(1,y)$, so their determinants have characters $T,T^{-1}$.
The two equal contributions $B_h$ acquire the respective factors $1-T^{-1},1-T$. At $P$, $T=\zeta$, and their sum is
$(1-\zeta)(1-\zeta^{-1})=2-\zeta-\zeta^{-1}=3$, a unit at two.
This computation requires no division by two. The common multiplier cancels in $Z_P^{\mathcal K}(P+u)/(u(Z_P^{\mathcal K})'(P))=Z_P(P+u)/(uZ_P'(P))=R_P(u)$.\qedhere
\end{mathparts}
\end{proof}

\smallskip
\noindent\emph{Choice of Euler class.}
The insertion in Proposition~\ref{prop:det-insertion}
is the $K$-theoretic Euler class of the determinant line.
Its elliptic counterpart is represented by a theta
section of the Thom line
\cite[\S\S~2.6.2--2.6.3]{AOStable}, with multiplicative
theta function
\[
 \Theta(d^{-1};q)
 =(1-d^{-1})\prod_{n\ge1}(1-d^{-1}q^n)(1-dq^n).
\]
We retain only its cusp limit
$\Theta(d^{-1};0)=1-d^{-1}$
\cite[\S~9.1]{SmirnovHilb} as the insertion at every
momentum, while keeping the full oscillator contribution
of the M-string genus.

\subsection{The relative logarithmic derivative and integral normalization}
Can we recover the sum of Euler weights from the genera without insertions? The ratio $Z_2/Z_1^2$ cancels the mass multipliers, and logarithmic differentiation removes the mass-independent amplitude. With $Y=e^{2\pi i m}$ and $D_Y=Y\partial_Y$, \eqref{eq:two-charge} gives
\[
 \mathcal J_h(Y)=D_Y\log\frac{Z_2(m)}{Z_1(m)^2} =D_Y\log\frac{\theta(m+h)\theta(m-h)}{\theta(m)^2}.
\]
Ellipticity forces the exponent $2$: under $m\mapsto m+\tau$, $D_Y\log Z_j$ changes by $-2j$. The theta ratio and $\wp(m)-\wp(h)$ share the elliptic divisor $[h]+[-h]-2[0]$, so differ by a mass-independent factor. Hence
\[
 2\pi i\,\mathcal J_h(Y)\,dm=\frac{\wp'(m)}{\wp(m)-\wp(h)}\,dm .
\]
The two simple zeros and double pole give residues $1,1,-2$ at $h,-h,0$, fixing the odd elliptic coefficient uniquely since an odd constant vanishes.

\begin{prop}[Fourier and local expansions of the logarithmic derivative]\label{prop:mass-current}
\leavevmode
\begin{mathparts}
\item \parthead{Fourier modes in $m$.} For real $h$ with $2h\ne0$ on the curve, expand $\mathcal J_h$ in the modes $Y^d=e^{2\pi i d m}$ on $|q|<|Y|<1$. For $d\ge1$ its normalized Laurent coefficients are
\begin{equation}\label{eq:current-harmonics}
 (1-q^d)[Y^d]\mathcal J_h(Y)=\mathcal E_d(h), \qquad \mathcal E_d(h)=(1-T^{-d})+(1-T^d).
\end{equation}
The factor $1-q^d$ removes the geometric momentum sum at charge $d$, leaving the two Euler weights evaluated at $T^d$. Thus $\mathcal E_d(P)$ is zero for $3\mid d$ and three otherwise.
\smallskip 
\item \parthead{Local expansion.} At $P=1/3$ set $y=e^{2\pi i u}$, $D_y=y\partial_y$, $\delta=\zeta-\zeta^{-1}$ and
$\mathcal J_P^\circ(y)=\mathcal J_P(\zeta y)-y/(y-1)$. The subtraction removes $D_y\log(y-1)$, the contribution of the simple zero. This germ is regular at $y=1$, and
\begin{equation}\label{eq:current-jet}
 K_5=\left.\delta^{-1}D_y^4\mathcal J_P^\circ(y)\right|_{y=1}, \qquad [q^N]K_5=\sum_{d\mid N}d^4\chi_3(d)\mathcal E_d(P)
 \quad(N\ge1).
\end{equation}
Since $\chi_3(d)\mathcal E_d(P)=3\chi_3(d)$, this gives $3\sum_{d\mid N}d^4\chi_3(d)$ as in \eqref{eq:K5}. In particular $[q]K_5=\mathcal E_1(P)=3$ recovers the sum in \eqref{eq:det-twist}.
\end{mathparts}
\end{prop}
\begin{proof}
The Jacobi product gives the normally convergent expansion
\[
 \mathcal J_h(Y)=\sum_{d\ge1}\mathcal E_d(h) \frac{Y^d-q^dY^{-d}}{1-q^d}
\]
on the stated annulus, proving \eqref{eq:current-harmonics}. The chamber matters: the unit circle contains poles, and on $1<|Y|<|q|^{-1}$ ellipticity $\mathcal J_h(Y)=\mathcal J_h(qY)$ multiplies the positive coefficient of $Y^d$ by $q^d$.

For the local expansion put $U=y-1$ and write $J_1=D_y\log Z_1(P+u)$, $J_2=D_y\log(Z_2(P+u)/U)$.
Both are regular at $y=1$. Passing from division by $u$ to division by $U$ changes the logarithm by a linear term and an even germ,
since $U=2e^{\pi i u}\sinh(\pi i u)$. Thus Theorem~\ref{thm:two} and $\partial_u=2\pi iD_y$ give
\[
 \left.D_y^4(2J_2-J_1)\right|_{y=1} =\frac{D_5(P)}{(2\pi i)^5}=0,\qquad
 \left.\delta D_y^4J_2\right|_{y=1}=K_5 .
\]
Each $J_i$ already contains one derivative, so four more give the fifth. In $\mathcal J_P^\circ=J_2-2J_1=2(2J_2-J_1)-3J_2$ the first term of the last expression then vanishes at $y=1$. Since $\delta^2=-3$, this proves the first identity in \eqref{eq:current-jet}.

For $N\ge1$, $[q^N]\mathcal J_h=\sum_{d\mid N}\mathcal E_d(h)(Y^d-Y^{-d})$ is a finite Laurent polynomial, so continues to $Y=\zeta y$ near $y=1$ despite the excluded pole on the annular boundary. The pole subtraction is independent of $q$. Applying $D_y^4$ and $(\zeta^d-\zeta^{-d})/\delta=\chi_3(d)$ gives the divisor sum.
\end{proof}

Note that the logarithmic derivative determines only the sum of the weights, not their ordering or absolute amplitude. The latter requires $B_h$ and the insertion in \eqref{eq:det-twist}, recovered by the defect residues of Proposition~\ref{thm:y-residues}.

\paragraph{Integral normalization.}
Over $\mathcal O=\Z_{(2)}[\zeta]$ we expand in the multiplicative coordinate $U=y-1=Y/\zeta-1$. The resulting mass germ is a series in $U$ with $q$-series coefficients. For $u=m-P$ write $W_{\mathcal K}(U)=Z_P^{\mathcal K}(P+u)=s_{\mathcal K}U+a_2U^2+\cdots$. The mass derivative is
\[
 D_m:=(2\pi i)^{-1}\partial_m=D_Y=D_y=y\partial_y=(1+U)\partial_U .
\]
Thus $[U]F=(D_mF)|_{m=P}$ for every regular mass germ $F$.

\begin{thm}[Integral normalization of the mass expansion at the marked point]\label{thm:integral}
\leavevmode
\begin{mathparts}
\item \parthead{Invertibility of the linear coefficient.} The genus with insertion $W_{\mathcal K}$ lies in $U\mathcal O[[q,U]]$ and has invertible linear coefficient
\[
s_{\mathcal K}=[U]W_{\mathcal K} =\frac{3}{\delta}\mathcal B_3(q),\qquad
 \mathcal B_3(q)=\prod_{n\ge1}\frac{(1-q^n)^3}{1-q^{3n}} .
\]
\item \parthead{Integral normalization.} The normalized mass expansion $S=W_{\mathcal K}/(Us_{\mathcal K})=1+\alpha_{\mathcal K}U+\cdots$ lies in $1+U\mathcal O[[q,U]]$, and
\begin{equation}\label{eq:integral-K5}
 K_5=\delta\left. D_y^4\!\bigl(D_y S/S\bigr)\right|_{y=1}.
\end{equation}
Its linear coefficient is
\[
 \alpha_{\mathcal K}=[U]S=a_2/s_{\mathcal K}=\frac{[U^2]W_{\mathcal K}}{[U]W_{\mathcal K}}
 =\frac{\mathbf E_1-\delta}{2\delta},\qquad [q]\alpha_{\mathcal K}=\frac{3}{\delta}.
\]
\item \parthead{Reduction modulo two.} After reduction modulo two, $\overline K_5=\bar\alpha_{\mathcal K}+\bar\alpha_{\mathcal K}^{\,2}$. Thus on the unit probe
\begin{equation}\label{eq:short-reading}
 [b_1]\Rtr(v_1^2v_2)=[q]\left(\frac{[U^2]\overline W_{\mathcal K}}{[U]\overline W_{\mathcal K}}\right).
\end{equation}
\end{mathparts}
\end{thm}
Thus the polarization sign needs only the first two mass coefficients. Divide their series in $q$ as in \eqref{eq:short-reading} before extracting the coefficient of $q$.
\begin{proof}
Write $\Theta(a;q)=(1-a)\prod_{n\ge1}(1-aq^n)(1-a^{-1}q^n)$ and $\mathcal P_3(q)=\prod_{n\ge1}(1+q^n+q^{2n})$. Substituting the theta product in \eqref{eq:two-charge} and \eqref{eq:det-twist} gives
\[
 W_{\mathcal K}={\tfrac13}\zeta y^{-2}\Theta(\zeta y;q)\Theta(y^3;q^3)\mathcal P_3(q)^{-4},
\]
using $\prod_{i=0}^2\Theta(\zeta^iy;q)=\Theta(y^3;q^3)$ and $\Theta(\zeta;q)\Theta(\zeta^2;q)=3\mathcal P_3(q)^2$. The factor $1-y^3$ gives divisibility by $U$; its linear coefficient $-3$, together with $\zeta(\zeta-1)=3/\delta$, gives the stated linear coefficient (using $\mathcal P_3=\prod_{n\ge1}(1-q^{3n})/(1-q^n)$). Since $\mathcal B_3(0)=1$ and $3/\delta=-\delta$ is a unit, $s_{\mathcal K}$ is invertible, whereas the original slope $\tfrac23 s_{\mathcal K}$ is even.

For $x=2\pi iu$, \eqref{eq:relative-two} gives $S=xR_P(u)/(e^x-1)$. The logarithms differ by $-x/2$ plus the even germ $\log\big((x/2)/\sinh(x/2)\big)$. Theorem~\ref{thm:two}(iii) then gives \eqref{eq:integral-K5}; the first derivative gives $\alpha_{\mathcal K}=\kappa_1/(2\pi i)-1/2=(\mathbf E_1-\delta)/(2\delta)$ by Proposition~\ref{thm:flex-response}. Integrality is explicit since $(\mathbf E_1-\delta)/2=-\zeta+3\sum_{d\ge1}\chi_3(d)q^d/(1-q^d)$.

The regularized logarithmic derivative of Proposition~\ref{prop:mass-current} is consequently
\begin{equation}\label{eq:relative-integral}
 \mathcal J_P^\circ(y)=\frac{D_yS}{S}-2\frac{D_yR_{1,P}}{R_{1,P}}
 \equiv\frac{D_yS}{S}\pmod2 .
\end{equation}
Here $R_{1,P}=\theta(P+u)^2/\theta(P)^2$ is a unit by the theta product; the congruence is taken between regular integral germs, not by reducing the original genus before division.

Over $\mathcal O/2\cong\F_4$, the operator satisfies $D_y^2=D_y$ since $n^2\equiv n\pmod2$ on each monomial $y^n$, hence on polynomials in $U$ and their limits. For $J=D_y\bar S/\bar S$, the quotient rule yields $D_yJ=J+J^2$. Using $\bar\delta=1$ in \eqref{eq:integral-K5} gives $\overline K_5=\bar\alpha_{\mathcal K}+\bar\alpha_{\mathcal K}^{\,2}$. The square has only even Fourier momenta, so $[q]\overline K_5=[q]\bar\alpha_{\mathcal K}$. Corollary~\ref{cor:response-transfer} gives \eqref{eq:short-reading}.
\end{proof}

Multiplication by a mass-independent unit preserves
invertibility and leaves the normalized mass expansion unchanged.

\vspace{-1mm} 
\paragraph{Selection of the vacuum charge.}
The normalized mass dependence alone does not determine
the insertion uniquely. Indeed, we may shift the charges
of both vacuum states by the same integer $j$, replacing
$\mathcal K$ by
\[
 \mathcal K^{[j]}=\mathcal D^j-\mathcal D^{j-1},
 \qquad
 \chi^{[j]}(d)=d^j(1-d^{-1}).
\]
Which of these shifts preserve the geometric and
worldsheet properties of the original insertion?
We require that the family index remain equal to one,
as in Proposition~\ref{prop:det-insertion}, and that
the first mass derivative at $P$ remain nonzero,
so that the genus can be normalized.
Write $\chi_{\rm vac}^{[j]}(T)$ for the sum of the
characters at $d=T,T^{-1}$ and put
$z_A=[V_A]-2\in\red K^0(S_A^4)$.

\medskip
\noindent{\bf Fermionic interpretation.}
The two vacuum states of a complex fermion have
opposite fermion parity and, in the symmetric convention,
charges $\pm\tfrac12$. Their supercharacter is therefore
$d^{1/2}(1-d^{-1})$ \cite[Eqs.~(2.15)--(2.16), (2.26)]{HKY}.
Since $d^{1/2}$ is not a character of $\mathrm{U}(2)$,
an integral determinant character requires a common
charge shift by $j-\tfrac12$. This gives precisely
the family $d^j(1-d^{-1})$ considered in
Proposition~\ref{thm:vacuum}. The geometric and
worldsheet conditions above select $j=0$.

\begin{prop}[Determinant-character shift from the family index and first derivative]\label{thm:vacuum}
For any Hermitian ${\rm SU}(2)$ bundle $V_A$ on $S_A^4$, one has
\[
 \pi_!^K(\mathcal K^{[j]}|_{Y_A})=1+{\tfrac12}j(j+1)z_A,\qquad
 \chi_{\rm vac}^{[j]}(T)=T^j+T^{-j}-T^{j-1}-T^{1-j}.
\]
At $T=\zeta$ the multiplier is $3,-3,0$ for $j\equiv0,1,2\pmod3$, respectively.
If $z_A\ne0$, as on the unit probe, only the unshifted character ($j=0$) occurs with family index $1$ and nonzero first mass derivative at $P$.
\end{prop}
\begin{proof}
For $L=\ell^\vee$, the identity $L+L^{-1}=\pi^*[V_A]$ gives the recurrence $H_{j+1}=(2+z_A)H_j-H_{j-1}$ for $H_j=\pi_!^K(L^j-L^{j-1})$. Fiber cohomology gives $H_0=1$, $H_1=[V_A^\vee]-1=1+z_A$. Since $z_A^2=0$, induction in both directions gives the index formula. Torsion-freeness of $\red K^0(S_A^4)$ then leaves $j=0,-1$ when $z_A\ne0$ and $H_j=1$.

At $T=\zeta$, $T^r+T^{-r}$ equals $2$ for $3\mid r$ and $-1$ otherwise. Summing the fixed-point characters gives the three multipliers. The shifted trace is $\chi_{\rm vac}^{[j]}(\zeta)B_P$, where $B_P$ has invertible linear coefficient $s_{\mathcal K}/3$ by Theorem~\ref{thm:integral}(i). This excludes $j=-1$ and selects $j=0$.
\end{proof}

If $z_A=0$, all shifts have index one, and $j\equiv0,1\pmod3$ have nonzero first derivative: uniqueness within this family uses the nontrivial probe.

\smallskip 
\noindent {\bf Geometric realization.} In the quotient algebra with cyclic vector $I$ and coordinate multiplications $B_1,B_2$ \cite[Prop.~2]{SmirnovHilb}, the determinant section $I\wedge B_1B_2I$ is neutral under $U(1)_m$ and has trivial rotation character at opposite rotations. It vanishes on $Y_A$, with Koszul class $1-\mathcal D^{-1}$.

\subsection{The mixed cubic derivative and the Hirzebruch orientation}
The mixed derivative isolates the factor $\mathbf E_3$ in the lift of Theorem~\ref{thm:exact-weight-five}. Multiplication by $K_1^2$ then recovers $K_5$. A rotation pole identifies the corresponding Hirzebruch series.

\paragraph{Mixed mass--rotation derivative.}
In the Chern-character analogy, $2\pi iu$ corresponds to $c_1(\mathcal L_C)$ and $2\pi is$ to $x=c_1(\ell^\vee)$, with $x^2=-\pi^*c_2(V_A)$. Thus $us^2$ probes the product of the first and second Chern classes in \eqref{eq:flag-push}. Vary $(m;\epsilon_1,\epsilon_2)=(h+u;h+s,-h-s)$ and remove the moving simple zero at $u=s$ by setting
\[
 \mathcal G_h(u,s)=\frac{\widehat Z_2(\tau,h+u;h+s,-h-s)}{u-s},\qquad
 \mathcal C(h)=\left.\partial_u\partial_s^2\log\mathcal G_h(u,s)\right|_{(0,0)} .
\]
This derivative is insensitive to nonvanishing mass-independent factors and quadratic changes of Jacobi trivialization. At winding one the unregularized logarithm separates into mass and rotation terms, so its mixed derivative vanishes \cite[Eq.~(4.8)]{Mstrings}.

\begin{prop}[The mixed cubic derivative at winding two]\label{prop:mixed-flag}
For $2h\ne0$ on $C_\tau$, $\mathcal G_h$ is regular and nonvanishing at the origin and $\mathcal C(h)=-\wp'(2h)$. At $P=1/3$ one has
\begin{equation}\label{eq:mixed-response}
 \frac{\mathcal C(P)}{[q^0]\mathcal C(P)}=\mathbf E_3=\phi_{\rm wt}(3v_2+4v_1^3),\qquad
 K_1^2\,\frac{\mathcal C(P)}{[q^0]\mathcal C(P)}=K_5 .
\end{equation}
\end{prop}
\begin{proof}
In \eqref{eq:two-charge} the other factors are units at the origin and depend separately on $u$ or $s$. Only $\theta(2h+u+s)\theta(u-s)/(u-s)$ contributes to the mixed derivative. This product is a unit, and the second factor has even logarithm near zero. Thus $\mathcal C(h)=L_\theta^{(3)}(2h)=-\wp'(2h)$. Using $2P=1-P$ and Proposition~\ref{thm:flex-response},
\[
 \mathcal C(P)=-L_\theta^{(3)}(P)=-{\tfrac{8}{3\sqrt3}}\pi^3\mathbf E_3 .
\]
The remaining identities follow from $K_1=\mathbf E_1$, $K_5=\mathbf E_1^2\mathbf E_3$ and the substitution of \S~\ref{sec:character}.
\end{proof}

Alternatively, vary the rotation in the slope of one unweighted contribution. For $U_h=e^{2\pi i(m-h)}-1$, \eqref{eq:two-charge} gives $\sigma(h)=[U_h]B_h=\theta'(0)/(2\pi i\theta(2h))$. Logarithmic differentiation and $2P=1-P$ give
\[
 \partial_h^3\log\sigma(h)=-8\mathcal C(h),\qquad
 \left.\partial_h^5\log\sigma(h)\right|_{h=P}=32\kappa_5 .
\]
Indeed, $L_\theta^{(5)}(2P)=-L_\theta^{(5)}(P)=-\kappa_5$ by Theorem~\ref{thm:two}(iii). The Wilson-surface and connected indices independently recover $\mathbf E_3=\mathcal B_3^3$ (Proposition~\ref{prop:full-flex}, Corollary~\ref{cor:connected-slopes}).

\paragraph{The marked relative divisor and the pole in the rotation parameter.}
To identify the characteristic series, match the labelled oscillator divisor to the marked line. Write $e=(\epsilon_1+\epsilon_2)/2$, $h=(\epsilon_1-\epsilon_2)/2$ and $\mathcal L_P=\mathcal O([P]-[0])$ for the order-three relative line of the unit divisor probe in \S~\ref{sec:character}. Pair $e+m$ with the $\epsilon_2$ plane and $e-m$ with $\epsilon_1$, and put $a=h+m$ \cite[Eq.~(4.8)]{Mstrings}.
\[
 \widehat Z_1=D_{-a}(\epsilon_1)D_a(\epsilon_2),\qquad
 D_a(v)=\frac{\theta(v+a)}{\theta(v)} .
\]
Preserving the relative divisor in the second factor fixes the extension:
\[
 \mathcal O([-a]-[0])\simeq\mathcal L_P
 \quad\Longleftrightarrow\quad a=-P
 \quad\Longleftrightarrow\quad m=2P-h\quad\text{on }C_\tau .
\]
Under $v\mapsto v+\tau$, $D_{-P}(v)$ gains phase $e^{2\pi iP}$ (and is periodic under $v\mapsto v+1$); the other oscillator has inverse phase. Exchanging fermions replaces $a$ by $h-m$, zero at the mark. Since $\mathcal L_P$ is topologically trivial, the labelled relative divisor is extra holomorphic data.

Through $(h,m)=(P,P)$ the paths $m=h$ and $m=2P-h$ preserve, respectively, the mass zero and the labelled flat line ($-P=2P$ on $C_\tau$). For periodic spin structure their selected half-spin characters $h-m$ and $h+m$ are constant in $\langle P\rangle$ \cite[Eqs.~(2.4)--(2.6)]{Mstrings}; they trivialize on the cyclic degree-three cover defined by the kernel of the order-three holonomy character. The index is computed on the original torus.

On $m=1-P-h=2P-h$ define
\[
 N_P=\frac{\theta'(0)^2}{\theta(P)\theta(-P)},\qquad
 Q_H(x)=\frac{\epsilon_2\theta'(0)\theta(\epsilon_2-P)}{\theta(\epsilon_2)\theta(-P)},\qquad
 x=2\pi i\epsilon_2 .
\]
At fixed generic $\epsilon_2$ the equivariant poles at $\epsilon_1=0$ are simple and double at windings one and two, respectively. We normalize by $N_P$ so the resulting series has constant term one, continuing in $\epsilon_2$ to zero only after taking the limit.

\begin{lem}[Pole in the rotation parameter along $m=2P-h$]\label{lem:marked-residue}
On $m=h$ one has $\widehat Z_1=1$ and $\widehat Z_2=0$. On $m=1-P-h$ one has $Q_H(0)=1$ and
\begin{equation}\label{eq:rotation-orientation}
 \lim_{\epsilon_1\to0}N_P\epsilon_1\epsilon_2\,\widehat Z_1=Q_H(x),\qquad
 \lim_{\epsilon_1\to0}2(N_P\epsilon_1\epsilon_2)^2\widehat Z_2=Q_H(x)^2 .
\end{equation}
\end{lem}
\begin{proof}
On $m=h$ the rotation denominators cancel at winding number one; the row and column of \S~\ref{sec:refined-line} contribute $\mp\theta(2e)/\theta(2h)$ and sum to zero. Along $m=2P-h$ the first limit follows by expanding $D_P(\epsilon_1)$ at zero (the signs from shifting $a$ by one cancel). For fixed generic $\epsilon_2$ both diagrams have a pole from $\theta(\epsilon_1)$, but only the row has the additional pole from $\theta(2\epsilon_1)$. In its ratio to $\widehat Z_1^2$, the numerators coincide in the limit $h+2e\to e$, leaving $\theta(\epsilon_1)/\theta(2\epsilon_1)\to1/2$ and $\theta(h-e)/\theta(2h)\to1$. The column ratio tends to zero. Meromorphic continuation gives the identity of germs.
\end{proof}

\begin{rem}[Which orientation the pole measures]
\leavevmode
\begin{mathparts}
\item[(i)] \remparthead{Dependence on the continuation.} The product of $Q_H$ over Chern roots gives the multiplicative characteristic class. Equation~\eqref{eq:rotation-orientation} recovers $Q_H$ by the square root with constant term one over $\mathbb C$. Holding $m=P$ instead gives the even numerator $\theta(\epsilon_2/2-P)\theta(\epsilon_2/2+P)$ at $\epsilon_1=0$ and a normalized residue with zero linear coefficient.
\item[(ii)] \remparthead{Integral coordinate.} The theta product identifies $Q_H$ with the level-three Hirzebruch series \cite[Eq.~(5)]{vB}. Its formal exponential is $f_H(x)=x/Q_H(x)$. The elliptic function $f_H(2\pi i v)^3$ has divisor $3[0]-3[P]$ \cite[\S~7.1]{HBJ}, that of $1/y(v)$ in the flex model of Proposition~\ref{thm:flex-response}. From $f_H(x)\sim x$ and $y(v)\sim-1/(-2\sqrt3\,\pi v)^3$ we obtain
\[
 f_H(2\pi i v)^3=c^3/y(v),\qquad c={\tfrac{1}{\sqrt3}}i .
\]
Thus $-f_H/c$ is the cube root of $-1/y$ with leading term $z_{\rm W}=-x_{\rm aff}/y$ (here $x_{\rm aff}$ is the affine cubic coordinate). This root exists over the $2$-local formal neighborhood, since $(-1/y)/z_{\rm W}^3$ has constant term one and three is a unit.
\item[(iii)] \remparthead{Hazewinkel generators.} Since $\epsilon_2/\theta(\epsilon_2)$ is even, the mixed derivative $\mathcal C(P)$ is given by the third logarithmic derivative of the characteristic series
\[
 (2\pi i)^3(\log Q_H)^{(3)}(0)=L_\theta^{(3)}(-P)=\mathcal C(P).
\]
Since $T\mathbb{CP}^j\oplus\mathbf1\simeq\mathcal O(1)^{\oplus(j+1)}$, the genus of $\mathbb{CP}^j$ is $w_j=[x^j]Q_H^{j+1}$. The first two Hazewinkel relations \cite[pp.~2856--2857]{vB} give $\phi(v_1)=w_1$, $2\phi(v_2)=w_3-w_1^3$. With $Q_H=1+\alpha x+\beta x^2+\gamma x^3+O(x^4)$,
$w_1=2\alpha$, $w_2=3(\beta+\alpha^2)$ and $w_3=4\gamma+12\alpha\beta+4\alpha^3$. Hence
\[
 (\log Q_H)^{(3)}(0)=6\gamma-6\alpha\beta+2\alpha^3
 =\phi(3v_2+4v_1^3)-4w_1w_2 .
\]
The theta expansion gives $\alpha=-L_\theta'(P)/(2\pi i)$ and $(2\pi i)^2(2\beta-\alpha^2)=-\wp(P)$. The flex identity $\wp(P)=3L_\theta'(P)^2$ then gives $w_2=0$. Dividing by $c^3$ recovers $\phi_{\rm wt}(3v_2+4v_1^3)$ in \eqref{eq:mixed-response}.
\end{mathparts}
\smallskip
This identifies the comparison in the chosen Hirzebruch coordinate of Theorem~\ref{thm:exact-weight-five} with the series measured along $m=2P-h$; the coefficients $3,4$ are the target of Proposition~\ref{prop:triplet-comparison}.
\end{rem}

\begingroup
\subsection{Winding independence of the normalized odd derivatives}
At $h=P$ each hook length divisible by three gives a double denominator zero. At winding $3k+2$ the diagrams of maximal pole order reduce by $k$ rim hooks of three boxes to the winding-two diagrams. We use $Z_n^{\mathcal K}(m;h)$ at $(h,-h)$ with fivebrane factors removed and insertion $1-(\det\mathcal T)^{-1}$ on $\operatorname{Hilb}^n(\mathbb C^2)$. Replacing $(-Q_f)^n$ of \S~\ref{sec:two-strings} by $Q_f^n$ changes $A_k$ by $(-1)^k$ but preserves its normalized mass expansion.

\begin{thm}[Odd logarithmic mass derivatives at winding $3k+2$]\label{thm:winding-core}
Let $k\ge0$ and $h=P+\rho$. First extract the coefficient of $\rho^{-2k}$ at fixed $m$, then expand it at $m=P$.
\begin{mathparts}
\item \parthead{Pole in the rotation parameter and leading coefficient.} The pole order is at most $2k$, with equality for generic $m$. In characteristic zero,
\begin{equation}\label{eq:winding-core}
 \begin{aligned}
 A_k(m)&:=[\rho^{-2k}]Z_{3k+2}^{\mathcal K}(m;P+\rho)
   =\tfrac{1}{3^k k!}Z_P^{\mathcal K}(m)G(m)^{2k},\\
 G(m)&=\frac{\theta(m)\theta(m+P)\theta(m-P)}{\theta'(0)\theta(P)^2}.
 \end{aligned}
\end{equation}
\item \parthead{Order of the mass zero and normalized expansion.} The zero of $A_k(P+u)$ has order $2k+1$. The unit $E_P(u)=G(P+u)/u$ is even with $E_P(0)=1$. The normalized additive mass germ is
\[
 \widehat R_k(u)=\frac{A_k(P+u)}{u^{2k+1}[v^{2k+1}]A_k(P+v)}
 =R_P(u)E_P(u)^{2k}.
\]
\item \parthead{Odd derivatives.} All odd logarithmic derivatives at zero coincide with those of $R_P$ in \eqref{eq:relative-two}. With the constant-term normalization of Theorem~\ref{thm:two},
\[
 K_1^{(3k+2)}=\mathbf E_1,\qquad K_3^{(3k+2)}=\mathbf E_3,\qquad K_5^{(3k+2)}=\mathbf E_1^2\mathbf E_3.
\]
\end{mathparts}
\end{thm}

\begin{proof}
\emph{Fixed points.} For a box $\square=(i,j)$ of $\lambda$ (indices starting at one), write its content as $c_\square=j-i$, its hook length as $d_\square=\lambda_i-j+\lambda^\vee_j-i+1$. Write the total content as $c_\lambda=\sum_\square c_\square$ and the hook product as $H_\lambda=\prod_\square d_\square$. At opposite rotations the two denominator arguments in \cite[Eqs.~(4.6)--(4.7)]{Mstrings} are both $d_\square h$. Reversing the order within each numerator row replaces $\lambda_i-j-i+1$ by $j-i$. The tautological monomial $x^{j-1}y^{i-1}$ has weight $T^{j-i}$, so the determinant contributes $T^{c_\lambda}$. Thus
\[
 Z_n^{\mathcal K}(m;h)=\sum_{\lambda\vdash n}W_\lambda,\qquad
 W_\lambda=(1-T^{-c_\lambda})\prod_{\square\in\lambda}
 \frac{\theta(m+c_\square h)\theta(m-c_\square h)}{\theta(d_\square h)^2}.
\]

\smallskip\noindent
\emph{Maximal poles.} A rim hook of length three is a connected border strip of three boxes whose removal leaves a partition. On the three runners of the abacus, place beads at $\lambda_i-i$ according to their residues modulo three. Sliding a bead from $b$ to a vacant $b-3$ removes a rim hook of length three with consecutive contents. Packing all runners gives the $3$-core $\gamma$. The bead displacements in runner steps give the ordered quotient partitions $\mu_0,\mu_1,\mu_2$, which together with $\gamma$ recover $\lambda$ uniquely \cite{HanJi}. The vacancies are $j-1-\lambda^\vee_j$. The positive bead--vacancy differences correspond precisely to boxes $\square=(i,j)$ of $\lambda$, with
\[
 (\lambda_i-i)-(j-1-\lambda^\vee_j)=d_\square .
\]
A hook is divisible by three precisely when its bead and vacancy lie on the same runner. Dividing these differences by three gives the hooks of the quotient partitions with multiplicity. Thus the number of divisible hooks is
\[
 \sum_a|\mu_a|=\tfrac13(|\lambda|-|\gamma|)\le k
 \qquad |\lambda|=3k+2.
\]
Only these hooks give double denominator zeros at $P$. Equality requires a two-box core, either $(2)$ or $(1,1)$.

\smallskip\noindent
\emph{Leading coefficient.} Fix either two-box core. Put $N_c(m)=\theta(m+cP)\theta(m-cP)$. Since $3P=1$, the two signs from theta antiperiodicity cancel, giving $N_{c+3}=N_c$. Each rim hook of length three has three consecutive contents, so its removal preserves the total content modulo three and removes the numerator factor $N_0N_1N_2=[\theta(m)\theta(m+P)\theta(m-P)]^2$ at $P$. For $d=3r$ we have $\theta(dh)=(-1)^r d\theta'(0)\rho+O(\rho^3)$. The remaining $2k+2$ hooks satisfy $\theta(dP)^2=\theta(P)^2$. Keeping $m$ fixed therefore gives
\[
 [\rho^{-2k}]W_\lambda(m;P+\rho)
 = W_\gamma(m;P)\,\frac{G(m)^{2k}}{3^{2k}}\prod_{a=0}^2H_{\mu_a}^{-2}.
\]
The irreducible $S_r$-module indexed by $\mu$ has dimension $r!/H_\mu$ by the hook-length formula. Summing squared dimensions gives the dimension $r!$ of the regular representation, hence $\sum_{\mu\vdash r}H_\mu^{-2}=1/r!$. Each runner thus contributes $e^x$ with $H_\varnothing=1$. The runners are ordered, so the scalar for each core is
\[
 3^{-2k}\!\sum_{\sum_a|\mu_a|=k}\prod_a H_{\mu_a}^{-2}
 =3^{-2k}[x^k]e^{3x}=\frac{1}{3^kk!}.
\]
The two cores have identical weights before insertion and Euler multipliers summing to $2-\zeta-\zeta^{-1}=3$. Their sum is $Z_P^{\mathcal K}(m)$, generically nonzero. This proves \eqref{eq:winding-core}, including the asserted generic order.

\smallskip\noindent
\emph{Mass normalization.} By \eqref{eq:det-twist} and \eqref{eq:relative-two}, $Z_P^{\mathcal K}(P+u)=c_PuR_P(u)$ with $c_P\ne0$ and $R_P(0)=1$. Since $\theta(2P+u)=\theta(P-u)$,
\[
 E_P(u)=\frac{\theta(u)}{u\theta'(0)}
 \frac{\theta(P+u)\theta(P-u)}{\theta(P)^2}
\]
is even with constant term one. Hence $A_k$ vanishes to order $2k+1$. The scalar $1/(3^kk!)$, generally nonintegral at two, cancels upon normalization in characteristic zero. Since $\log\widehat R_k=\log R_P+2k\log E_P$ and the last term is even, Theorem~\ref{thm:two} gives (iii).
\end{proof}


\smallskip
\noindent\emph{Example at winding five.}
The first higher winding covered by
Theorem~\ref{thm:winding-core} is five, corresponding
to $k=1$. Of the seven Young diagrams with five boxes,
six contribute to the leading double pole at $h=P$.
The remaining diagram $(3,1,1)$ has no hook length
divisible by three. Removing a three-box rim hook
from each of the six diagrams leaves either the row
or the column of winding two, each occurring three
times. Consequently,
\[
 A_1(m)=\tfrac13 Z_P^{\mathcal K}(m)G(m)^2,
 \qquad
 \widehat R_1(u)=R_P(u)E_P(u)^2.
\]
The additional factor $G(m)^2$ raises the order of
the mass zero from one to three. After normalization,
however, the extra factor $E_P(u)^2$ is even and hence
contributes nothing to the odd logarithmic derivatives.

\smallskip
Thus the same weight-five modular form $K_5$ and
the same integral lift $d_{\mathrm M}$ are recovered
at every winding $3k+2$, provided the leading Laurent
coefficient in the rotation parameter is extracted
before normalization in the mass.

\par\endgroup

\section{Integral separation of the two fixed-point weights}
\label{sec:refined-line}

At opposite rotations the row and column amplitudes coincide, so the genus with insertion detects only the sum of their Euler weights. Can we recover them separately? We use independent rotations to test which observables admit integral fixed-point weights, then ask whether a scalar function of the gauge holonomy realizes the insertion. Integrality here means that local expansions have coefficients in $\mathcal O=\Z_{(2)}[\zeta]$, excluding division by two.

\subsection{Separation by spatial twists}
Varying $e=(\epsilon_1+\epsilon_2)/2$ at fixed $h=(\epsilon_1-\epsilon_2)/2$ shifts both angles equally. The mass zeros of the row and column then separate. By following the zero of one contribution we isolate the other.

\smallskip 
The determinant distinguishes the action on points from the dual action on coordinate functions. We give $x,y$ weights $\epsilon_1=e+h,\epsilon_2=e-h$. Relative to \cite[Eqs.~(2.11), (3.63)--(3.66)]{Mstrings}, reversing both angles exchanges the matter summands and preserves the uninserted genus. Infinitesimal deformations of $I$ form the Hilbert scheme tangent space $\operatorname{Hom}_{\mathbb C[x,y]}(I,\mathbb C[x,y]/I)$. For the row $I=(x^2,y)$, maps from the generators to $1,x$ have weights given by target minus source, namely $-2\epsilon_1,-\epsilon_1,-\epsilon_2,\epsilon_1-\epsilon_2$. The matter weights are $\pm e,\pm(e+\epsilon_1)$ after removing the mass character. Exchange $\epsilon_1,\epsilon_2$ for the column. The two determinant characters are $e^{2\pi i\epsilon_1},e^{2\pi i\epsilon_2}$, hence $T,T^{-1}$ at $e=0$.

\smallskip 
We normalize by the slope of one contribution at opposite rotations. For $U_h=e^{2\pi i(m-h)}-1$, \S~\ref{sec:insertion}.3 and Theorem~\ref{thm:integral} give $\sigma(h)=[U_h]B_h=\theta'(0)/(2\pi i\theta(2h))$ and $\sigma(P)=\mathcal B_3/\delta=s_{\mathcal K}/3$. We use $\mathcal B_3$ as the formal cube root of $\mathbf E_3$ with constant term one at the Tate cusp (Proposition~\ref{prop:full-flex}), without assuming global weight-one modularity.

\begin{lem}[Separation of the fixed-point contributions]\label{prop:spatial-separation}
Fix $h$ with $\theta(2h)\ne0$.
\begin{mathparts}
\item[(i)] \parthead{Splitting.} Over $\mathbb C$ the row and column have local zero branches $m=h+2e$ and $m=h-2e$, respectively. Their unweighted sum has the unique local zero branch $m=h$.
\item[(ii)] \parthead{Spatial-twist separation.} Compare the row ($R$) and column ($C$) at the same mass and opposite average rotations along $L_s:\ (m,e)=(h+2\nu,s\nu)$, $s=\pm1$. Then
\[
\begin{array}{c|cc}
 & R&C\\ \hline
 L_-&H_h(\nu)&0\\
 L_+&0&H_h(\nu)
\end{array}
\qquad H_h(\nu)=\frac{\theta(h+3\nu)\theta(4\nu)}{\theta(h-\nu)\theta(2h-2\nu)}.
\]
\item[(iii)] \parthead{Normalized contribution.} For $S_\nu=e^{2\pi i\nu}$, the quotient $H_h(\nu)/(S_\nu^4-1)$ tends to $\sigma(h)$. At $h=P$ it is a unit in $\mathcal O[[q,S_\nu-1]]$.
\end{mathparts}
\end{lem}
\begin{proof}
Put $P_m(k)=\theta(m+k)\theta(m-k)$. In the winding convention of \eqref{eq:two-charge}, the two-box formula \cite[Eqs.~(4.6)--(4.7)]{Mstrings} gives
\[
 Z_{R,C}(m,e,h)=\frac{P_m(e)P_m(h\pm2e)}
 {\theta(h+e)\theta(h-e)\theta(2h)\theta(2h\pm2e)},
\]
with upper sign for the row. Only the matter factors $\theta(m-h\mp2e)$ vanish near $(h,0)$, giving the two simple zeros. At $m=h$ the terms $\mp\theta(2e)/\theta(2h)$ cancel for all small $e$. Since the mass derivative of the sum at $(h,0)$ is $4\pi i\,\sigma(h)\ne0$, its unique local zero branch remains $m=h$. Substitution gives (ii).

On either path the surviving term is displaced by $4\nu$ from its own zero. We divide out the corresponding multiplicative factor $S_\nu^4-1$. Since $\theta(4\nu)/(S_\nu^4-1)\to\theta'(0)/(2\pi i)$, the quotient tends to $\sigma(h)$. At $h=P$ its trigonometric factor is
\[
 \frac{T S_\nu^{-5}(TS_\nu^3-1)}{(TS_\nu^{-1}-1)(T^2S_\nu^{-2}-1)} .
\]
The factors with constant terms $\zeta-1$ or $\zeta^2-1$ are $2$-local units, as are the oscillator products in $q$. Hence the quotient is a unit in the stated ring.
\end{proof}

\paragraph{Realization by spatial twists.}
Of the four complex planes transverse to the M2, two lie along the M5 and two are normal to both branes. Their rotation angles are $(e+h,e-h,m-e,-m-e)$ \cite[Eqs.~(2.11)--(2.12)]{Mstrings}. Keep the temporal angles $(h,-h,h,-h)$ with $h$ real. A symmetry line along Euclidean time imposes a spatial twist \cite{GKS}. Choosing spatial components $e_A=sa$, $h_A=0$, $m_A=2a$ for real $a$ gives
\[
 L_s(a):\quad (sa,sa,2a-sa,-2a-sa),\qquad s=\pm1 .
\]
Lift the path from the identity through $\mathrm{Spin}(8)\to\mathrm{SO}(8)$. Each full turn lifts to $-1$, so the zero sum of the integral weights ensures closure at $a=1$. The angles sum to zero separately on both cycles, giving trivial phase to the supercharges of weights $\pm\tfrac12(1,1,1,1)$. With the convention $\theta_B+\tau\theta_A$ of \S~\ref{sec:character}.1, we obtain $(m,e)=(h+2\nu,s\nu)$ for $\nu=\tau a$ and continue holomorphically in $h,\nu$.

\begin{figure}[!htb]
\centering
\begin{tikzpicture}[font=\footnotesize,>=stealth]
\node[font=\small\bfseries] at (0,2.45) {(a) Splitting over $\mathbb C$};
\node[font=\small\bfseries] at (6.5,2.45) {(b) Intersection modulo two};
\draw[black!25] (3.25,-1.85)--(3.25,2.57);
\begin{scope}[scale=.78]
\draw[->] (-2.77,0)--(3.54,0) node[right] {$e$};
\draw[->] (0,-1.84)--(0,2.02) node[above] {$\Delta m$};
\draw[blueFig,thick] (-2.55,-1.7)--(2.55,1.7);
\draw[orangeFig,thick,dashed] (-2.55,1.7)--(2.55,-1.7);
\draw[dotted] (-3.39,1.1)--(2.7,1.1) node[right] {$2\nu$};
\draw[dotted] (-3.39,-1.1)--(-1.65,-1.1);
\draw[<->] (-3.36,-1.1)--(-3.36,1.1) node[midway,fill=white] {$4\nu$};
\foreach \x/\t/\shadept in {-1.65/{-\nu}/orangeFig,1.65/{\nu}/blueFig}{
 \fill[\shadept] (\x,1.1) circle(2pt);
 \draw[gray,dotted] (\x,1.1)--(\x,0) node[below,black] {$\t$};}
\node[align=center] at (-2.05,2.24) {\textcolor{orangeFig}{$L_-$}\\row survives};
\node[align=center] at (2.05,2.24) {\textcolor{blueFig}{$L_+$}\\column survives};
\node[blueFig] at (-2.25,-2.09) {Row zero};
\node[orangeFig] at (2.25,-2.09) {Column zero};
\end{scope}
\begin{scope}[shift={(-1.3,0)}]
\node at (7.8,1.76) {$X_m=S_e^2,\qquad X_m=S_e^{-2}$};
\draw[->] (7.8,1.44)--(7.8,.96);
\node at (7.8,.68) {$S_e^4-1=(S_e-1)^4=\xi_e^4$};
\node at (7.8,.02) {Basis over $k[[q]]$};
\foreach \x/\t in {5.85/1,7.15/{\xi_e},8.45/{\xi_e^2},9.75/{\xi_e^3}}
 \node[draw=blueFig,fill=blueFig!6,font=\small,minimum width=1.08cm,minimum height=.74cm] at (\x,-.63) {$\t$};
\node[font=\small] at (7.8,-1.56) {$k[[q,\xi_e]]/(\xi_e^4),\quad k=\mathcal O/2$};
\end{scope}
\end{tikzpicture}
\caption{\footnotesize Separation and intersection of the fixed-point contributions. (a) The row and column zeros split as $e$ varies, while their sum vanishes at $\Delta m=m-h=0$. Following either zero isolates the other contribution. (b) At $h=P$ write $X_m=e^{2\pi i(m-P)}$, $S_e=e^{2\pi i e}$. The intersection has multiplicity four modulo two, explaining the fourth-order coefficient in Corollary~\ref{cor:ordered-weights}.}\label{fig:branches}
\end{figure}
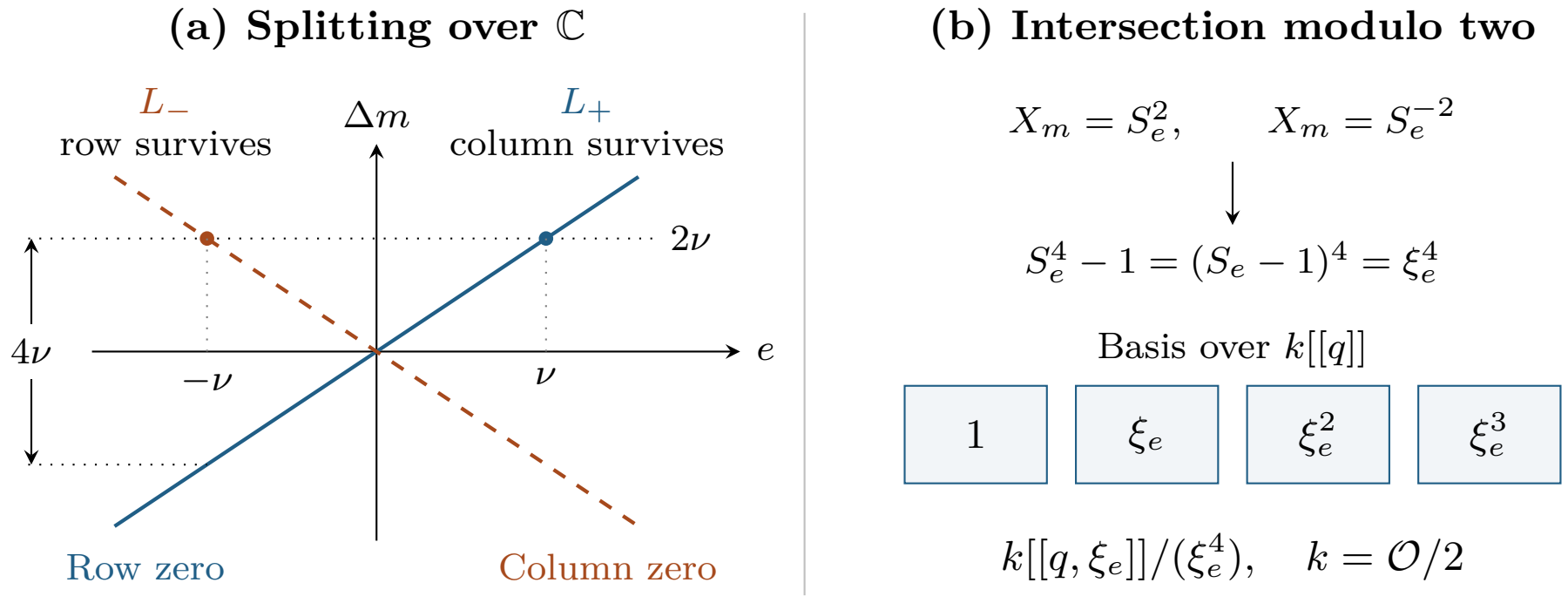

Over $\mathbb C$, $S_\nu^4-1=8\pi i\nu+O(\nu^2)$. In the integral coordinate $\xi_\nu=S_\nu-1$ we have $(1+\xi_\nu)^4-1\equiv\xi_\nu^4\pmod2$. The unit in Lemma~\ref{prop:spatial-separation}(iii) thus gives exact order four after reduction at $P$ (Figure~\ref{fig:branches}).

The separated amplitudes determine both contributions at general mass. For generic small $e$ put $m_\pm=h\pm2e$ and suppress $h$. Normalizing each contribution at the other's zero gives the following ratios $K_R,K_C$ of mass-dependent factors whenever the denominators are nonzero.
\begin{align}
 Z_R(m,e)&=K_R(m,e)H_h(-e),&
 K_R(m,e)&=\frac{P_m(e)P_m(m_+)}{P_{m_-}(e)P_{m_-}(m_+)},\label{eq:row-interp}\\
 Z_C(m,e)&=K_C(m,e)H_h(e),& K_C(m,e)&=\frac{P_m(e)P_m(m_-)}{P_{m_+}(e)P_{m_+}(m_-)}.\label{eq:col-interp}
\end{align}
\begin{lem}[Factorization of the unweighted sum and integral regularity]\label{thm:mass-interpolation}
Fix $h$ with $\theta(2h)\ne0$. The unweighted sum satisfies
\begin{equation}\label{eq:bare-refined-product}
 Z_2=Z_R+Z_C =\frac{\theta(4e)P_m(e)P_m(h)}
 {\theta(2e)P_h(e)\theta(2h+2e)\theta(2h-2e)} .
\end{equation}
At $e=0$ the two diagrams are regular and coincide with $B_h$. At $h=P$ they belong to $\mathcal O[Y^{\pm1}][[q,S_e-1]]$, where $Y=e^{2\pi i m}$ and $S_e=e^{2\pi i e}$, so reduction modulo two commutes with specialization at $S_e=1$.
\end{lem}
\begin{proof}
For generic small $e$, after removing $P_m(e)$ both terms have the same theta transformation law in $m$. Their sum is a degree-two theta section with two zeros counted with multiplicity, namely $\pm h$ by Lemma~\ref{prop:spatial-separation}(i) and evenness. Dividing by $P_m(h)$ gives a holomorphic elliptic function, hence a constant in $m$. Evaluation at $m_+$ gives \eqref{eq:bare-refined-product} by meromorphic continuation. At $e=0$ each term gives $B_h$ and $\theta(4e)/\theta(2e)\to2$.
For $h=P$, the common theta prefactors cancel and the half-powers in each diagram combine to $S_e^{\pm1}Y^{-2}$, since $\zeta^3=1$. The trigonometric denominators have factors $\zeta S_e^{\pm1}-1$, $\zeta^2-1$ and $\zeta^2 S_e^{\pm2}-1$, all units at $S_e=1$; the oscillator denominators are $q$-adic units. The theta products therefore lie in the stated ring.
\end{proof}

The factor $\theta(4e)/\theta(2e)$ in \eqref{eq:bare-refined-product} accounts for the denominator in the Wilson-surface weights of Corollary~\ref{prop:surface-contact}(iii).

\paragraph{Testing an insertion.}
An insertion weights each localized contribution by its character at that fixed point. For the resulting observable $F=f_RZ_R+f_CZ_C$ put $F_\pm(\nu)=F(h+2\nu,\pm\nu,h)$.

\begin{cor}[Ordered weights from the two branches of the zero locus]\label{cor:ordered-weights}
\leavevmode
\begin{mathparts}
\item \parthead{Branch limits.} If $f_R,f_C$ are regular at $(m,e)=(h,0)$, their values $w_i=f_i(h,0,h)$ satisfy
\begin{equation}\label{eq:branch-test}
 \lim_{\nu\to0}\left(\frac{F_-(\nu)}{H_h(\nu)},\frac{F_+(\nu)}{H_h(\nu)}\right) =(w_R,w_C).
\end{equation}
\item \parthead{Reduction at the mark.} At $h=P$, assume in addition that the multipliers on both branches have integral expansions in $q$ and $\xi_\nu=e^{2\pi i\nu}-1$ over $\mathcal O=\mathbb Z_{(2)}[\zeta]$. Then
\[
 (\overline w_R,\overline w_C) =\frac{1}{\overline{\sigma(P)}}
   \big([\xi_\nu^4]\overline F_-,[\xi_\nu^4]\overline F_+\big).
\]
\end{mathparts}
\end{cor}
\begin{proof}
By Lemma~\ref{prop:spatial-separation}(ii), division by $H_h(\nu)$ on the minus and plus branches leaves respectively $f_R$ and $f_C$ restricted to those branches. Their limits give (i). At $h=P$, the unit quotient of Lemma~\ref{prop:spatial-separation}(iii) has constant term $\sigma(P)$ in $\xi_\nu$. Since $(1+\xi_\nu)^4-1\equiv\xi_\nu^4\pmod2$, each reduced trace vanishes to order at least four, with fourth coefficient $\overline{\sigma(P)}$ times its weight.
\end{proof}

\noindent Over $\mathbb C$ the first derivatives distinguish the two weights (Remark~\ref{rem:branch-slopes}). Modulo two we recover them instead from the coefficients of $\xi_\nu^4$. For the determinant insertion of \S~\ref{sec:det-euler}, the relation $1+\bar\zeta+\bar\zeta^2=0$ gives $(1-\bar\zeta^{-1},1-\bar\zeta)=(\bar\zeta,\bar\zeta^2)$, so the weights remain distinct in $\F_4$.

\subsection{Integral fixed-point weights and intersection multiplicity}
Which observables admit regular integral weights at both fixed points? All combinations $F=f_RZ_R+f_CZ_C$ with such weights form the ideal $\mathfrak a=(Z_R,Z_C)$. Its structure explains the fourth-order vanishing in Corollary~\ref{cor:ordered-weights} and excludes the bulk-normalized Wilson-surface coefficient $\mathcal W_2$ in \S~7.4 (Proposition~\ref{prop:diagram-obstruction} and Corollary~\ref{prop:surface-contact}).

\begin{prop}[Intersection of the two fixed-point divisors]\label{prop:contact-four}
\leavevmode
\begin{mathparts}
\item[(i)] \parthead{Transversality.} At fixed $h$ with $\theta(2h)\ne0$ the Jacobian of $(Z_R,Z_C)$ in $(m,e)$ at $(h,0)$ has determinant $4(2\pi i\sigma(h))^2$. Every complex analytic germ vanishing there has the form $F=f_RZ_R+f_CZ_C$. Its first derivatives determine the two multiplier values uniquely, although the germs need not be unique.

\smallskip 
\item[(ii)] \parthead{Integral ideal.} At $h=P$ put $X_m=e^{2\pi i(m-P)}=1+U$, $S_e=e^{2\pi i e}$; $\mathcal R=\mathcal O[[q,X_m-1,S_e-1]]$. There are units $u_R,u_C$ such that
\[
 Z_R=(X_m-S_e^2)u_R,\quad Z_C=(X_m-S_e^{-2})u_C,\quad u_R(1,1)=u_C(1,1)=\sigma(P).
\]
Consequently
\begin{equation}\label{eq:diagram-ideal}
 \mathfrak a=(Z_R,Z_C)=(X_m-S_e^2,S_e^4-1)\subset\mathcal R.
\end{equation}
For $F\in\mathcal R$, membership in $\mathfrak a$ is equivalent to $S_e^4-1\mid F(S_e^2,S_e)$.

\item[(iii)] \parthead{Intersection multiplicity in characteristic two.} For $k=\mathcal O/2$ and $\xi_e=S_e-1$,
\[
 \mathcal R/(2,\mathfrak a)\cong k[[q,\xi_e]]/(\xi_e^4).
\]
The intersection is finite flat of rank four over $k[[q]]$. Its coordinate ring has basis $1,\xi_e,\xi_e^2,\xi_e^3$.
\end{mathparts}
\end{prop}
\begin{proof}
\begin{mathparts}
\item The linear terms $2\pi i\sigma(h)(m-h\mp2e)$ give the stated determinant. Hence $Z_R,Z_C$ are local coordinates and the linear part of $F$ fixes both values. Replacing $(f_R,f_C)$ by $(f_R+gZ_C,f_C-gZ_R)$ leaves $F$ unchanged for any regular $g$.
\item The vanishing theta factors have arguments $m-P\mp2e$. In the products their trigonometric zeros give $X_m-S_e^{\pm2}$ up to units. The half-powers combine to integral powers, the remaining sine factors are units at the mark and the oscillator denominators are $q$-adic units. At $S_e=1$, both factors are $X_m-1$; the coefficient of this variable is $\sigma(P)$, giving the stated unit values. Subtraction gives $S_e^2-S_e^{-2}=S_e^{-2}(S_e^4-1)$. The quotient by $X_m-S_e^2$ is evaluation at $X_m=S_e^2$, proving the criterion.
\item At the cusp at infinity, multiplying the holonomy angle by four gives the $4$-series of the multiplicative formal group,
\[
 S_e^4-1=[4]_{\widehat{\mathbb G}_m}(\xi_e)=(1+\xi_e)^4-1\equiv\xi_e^4\pmod2.
\]
Thus the branches $X_m=S_e^{\pm2}$ agree through cubic order and first differ in degree four. Division by $\xi_e^4$ gives the basis. This height-one calculation is distinct from the supersingular specialization in Proposition~\ref{prop:supersingular-transfer}.\qedhere
\end{mathparts}
\end{proof}

Since inversion preserves vanishing order, this multiplicity explains the fourth-order term on both branches $S_e=S_\nu^{\pm1}$ in Corollary~\ref{cor:ordered-weights}. There we require integrality on each branch separately. Proposition~\ref{prop:diagram-obstruction} asks whether a single pair of multipliers in $\mathcal R$ realizes the observable near the intersection.

\begin{rem}[First derivatives at the intersection]\label{rem:branch-slopes}
For $F=f_R Z_R+f_C Z_C$ as in Corollary~\ref{cor:ordered-weights}, set $\Sigma_j=(2\pi i)^{-1}\partial_j F|_{(m,e)=(h,0)}$ for $j=m,e$ at fixed $h$. Since both contributions vanish there, the mass derivative measures the sum of the weights and the rotation derivative twice their difference, up to the common slope (Proposition~\ref{prop:contact-four}(i)).
\[
 \vcenter{\hbox{\scalebox{0.85}{$\begin{pmatrix}\Sigma_m\\\Sigma_e\end{pmatrix}$}}}
 =\sigma(h)\vcenter{\hbox{\scalebox{0.85}{$\begin{pmatrix}1&1\\-2&2\end{pmatrix}$}}}
 \vcenter{\hbox{\scalebox{0.85}{$\begin{pmatrix}w_R\\w_C\end{pmatrix}$}}},\qquad
 w_{R,C}=\frac{1}{\sigma(h)}\big(\tfrac12\Sigma_m\mp\tfrac14\Sigma_e\big).
\]
The matrix has determinant four. At $h=P$ suppose $\Sigma_m,\Sigma_e\in\mathcal O[[q]]$. Since $\sigma(P)$ is a unit,
\[
 w_R,w_C\in\mathcal O[[q]]
 \quad\Longleftrightarrow\quad
 2\Sigma_m\pm\Sigma_e\in4\mathcal O[[q]]\quad\text{for both signs}.
\]
For $\mathcal K$ the slopes $\Sigma_m=3\mathcal B_3/\delta$ and $\Sigma_e=-2\mathcal B_3$ satisfy this criterion, whereas for $\mathcal W_2$ it fails already at order $q$ (Corollary~\ref{prop:surface-contact}(ii)). The criterion tests the values at the intersection, while Proposition~\ref{prop:diagram-obstruction} treats the full multiplier germs.
\end{rem}

\subsection{Determinant characters and elliptic descent}

\begin{rem}[Determination of the determinant-character shift]
Shifting both vacuum charges by $j\in\Z$ gives $d^j(1-d^{-1})$. Proposition~\ref{thm:vacuum} selects $j=0$ by the family index and mass slope. The branch ratio tests this independently, cancelling any common nonvanishing factor. By Corollary~\ref{cor:ordered-weights}(i),
\begin{equation}\label{eq:vacuum-reading}
 \mathcal V_j(h)=\lim_{\nu\to0}\frac{F_-(\nu)}{F_+(\nu)}
 =\frac{T^j(1-T^{-1})}{T^{-j}(1-T)}=-T^{2j-1},\qquad \frac{1}{2\pi i}\frac{\partial_h\mathcal V_j}{\mathcal V_j}=2j-1 .
\end{equation}
At $P$ the ratio determines $j$ only modulo three since $T^3=1$. The logarithmic derivative recovers $j$ uniquely.
\end{rem}

At the row and column poles in \S~\ref{sec:residue}.1 the gauge eigenvalues are $-e,-2e\mp h$. The dual gauge determinant has holonomy $z_{\det}=-(\phi_1+\phi_2)=3e\pm h$. Removing the common shift $2e$ gives the tautological determinant angles $e\pm h$. Can a scalar multiplier of $z_{\det}$ alone reproduce \eqref{eq:vacuum-reading}? Large gauge transformations require invariance under both $z_{\det}\mapsto z_{\det}+1$ and $z_{\det}\mapsto z_{\det}+\tau$ \cite[\S~2.3]{BEHT}.

\begin{prop}[Obstruction to scalar elliptic descent]\label{thm:descent}
Fix $\tau$ and $j\in\Z$. No single meromorphic function $f_\tau(z_{\det})$ on $C_\tau$, independent of the varying parameters $m,e,h$, can reproduce \eqref{eq:vacuum-reading} on a neighborhood of $P$ using only the two residues at Young-diagram poles.
\end{prop}
\begin{proof}
As $e\to0$ the ratio becomes $f_\tau(h)/f_\tau(-h)$, an elliptic function. Agreement near $P$ extends meromorphically to the universal cover. Yet $\mathcal V_j(h+\tau)=q^{2j-1}\mathcal V_j(h)$ with $q^{2j-1}\ne1$ since $2j-1$ is odd.
\end{proof}

Although we can interpolate the two weights at $h=P$, no single elliptic function of the determinant holonomy reproduces their ratio as $h$ varies. We therefore turn to a Wilson surface, whose independent mass parameter $M$ allows us to isolate the row and column contributions by taking residues in $M$ (\S~\ref{sec:residue}.1).

%

\section{Wilson-surface residues and the Real transfer}
\label{sec:residue}

Can the determinant insertion of \S~\ref{sec:insertion} be recovered from a physical defect 
observable? To address this question, we introduce a Wilson surface with an
independent mass parameter $M$. Its dependence on $M$ allows us to separate the two fixed-point contributions by taking residues. We first restrict to the ordinary
Young-diagram poles and recover the determinant insertion.
We then include the additional defect poles required for
the full Wilson-surface index and determine which
features of the correspondence survive.
After bulk division this index retains the normalized mass expansion at the mark and detects the polarization sign one momentum order later.

\smallskip 
We consider an elementary Wilson surface, a two-dimensional defect carrying the minuscule fundamental weight of the six-dimensional $A_1$ theory. Note that $M$ is independent of the bulk mass $m$ coupled to $U(1)_m$. At winding $k$ we integrate over the $U(k)$ gauge holonomies $\phi_1,\ldots,\phi_k$ of the $\mathcal N=(0,4)$ quiver \cite[\S\S~3.2--3.3.1]{AKKS}. The Jeffrey--Kirwan prescription selects poles whose charge cones contain the chosen positive covector. We assume completeness of the pole list in \cite[Eqs.~(3.10)--(3.13)]{AKKS}. Neither the Main Correspondence Theorem nor Theorem~\ref{thm:winding-core} requires this assumption.

\smallskip 
In the type-IIA brane description we remove the common D6--D4$'$ factor $\theta(M-m)/\eta(\tau)$ and the pure-momentum factor to normalize winding zero to one \cite[Eqs.~(3.13)--(3.14)]{AKKS}. We count momentum by $q=e^{2\pi i\tau}$ and winding by $w=-\mathfrak n$, where $\mathfrak n=w_1^{\rm AKKS}/w_2^{\rm AKKS}=(w_1^{\rm AKKS})^2$ \cite[Eqs.~(3.15), (3.18)]{AKKS}. Lemma~\ref{lem:complete-contour} fixes the sign. With periods $1,\tau$ we have $Z_1=P_m(e)/P_h(e)$.

\smallskip 
Write $\mathcal Z$ for the bulk partition function. The Young-diagram poles give the $y$-observable $\widehat{\mathcal Y}$. Adding the defect poles completes it to the $qq$-character $\mathcal C_{\rm surf}$, cancelling the poles in $M$ through winding two.
\[
 \mathcal Z=\sum_{k\ge0}w^k Z_k,\quad
 \widehat{\mathcal Y}=\sum_{k\ge0}w^k\widehat Y_k(M),\quad
 \mathcal C_{\rm surf}=\sum_{k\ge0}w^k C_k.
\]
Each winding coefficient is a Fourier series in $q$. Dividing by $\mathcal Z$ before extracting it removes the bulk contribution and mixes winding sectors in the normalized expectation values
\[
 Y_k(M)=[w^k]\frac{\widehat{\mathcal Y}}{\mathcal Z},\qquad
 \mathcal W_k=[w^k]\frac{\mathcal C_{\rm surf}}{\mathcal Z}.
\]

\subsection{Young-diagram residues and determinant reconstruction}
\label{sec:y-residues}\label{sec:ordinary-mass-germ}

Two residues in $M$ isolate the individual diagrams in $Y_2$. A single regular value of $M$ suffices to recover the normalized mass expansion from $\widehat Y_2$ under the hypothesis of Proposition~\ref{prop:ordinary-mass-germ}.

Write $Z_+=Z_R$ and $Z_-=Z_C$. Each gauge eigenvalue contributes a defect one-loop determinant $F_e^{\rm def}(\phi_i-M)$ with fermionic numerator and bosonic denominator. At the poles $-e,-2e-sh$ for $s=\pm1$, evenness gives the multiplier \cite[Eqs.~(3.9)--(3.10)]{AKKS}
\[
 F_e^{\rm def}(u)=\frac{\theta(u+h)\theta(u-h)}{\theta(u+e)\theta(u-e)},\quad
 W_s^{\rm ord}(M)=F_e^{\rm def}(M+e)F_e^{\rm def}(M+2e+sh)
 =\frac{\theta(M+e-sh)\theta(M+2e+2sh)}{\theta(M)\theta(M+3e+sh)} .
\]
Besides the common pole at zero, each multiplier has a pole at $M=-3e-sh$ absent from the other for generic rotations.

\begin{prop}[Determinant reconstruction from two defect-mass residues]\label{thm:y-residues}
\leavevmode
\begin{mathparts}
\item \parthead{Isolation.} Choose lifts $\mu_s=-3e-sh$ and set $\rho_s=\operatorname{Res}_{M=\mu_s}W^{\rm ord}_s(M)\,dM$. For generic rotations and every bulk mass,
\[
 \rho_s^{-1}\operatorname{Res}_{M=\mu_s}Y_2(M)\,dM=Z_s.
\]
\Needspace{6\baselineskip}
\item \parthead{Euler insertion.} Put $\xi_M=e^{2\pi iM}$ and $x(M)=S_e^2\xi_M$. The factor $S_e^2$ compensates for the shift between the gauge and tautological determinant angles in \S~\ref{sec:refined-line}.3. Weighting the residues by $1-x(\mu_s)=1-e^{-2\pi i(e+sh)}$ gives
\begin{equation}
 Z^{\mathcal K}(m,e,h)= \sum_{s=\pm1}
 \frac{\operatorname{Res}_{M=\mu_s}\!\big[(1-x(M))Y_2(M)\,dM\big]} {\operatorname{Res}_{M=\mu_s}\!\big[W^{\rm ord}_s(M)\,dM\big]}.
 \label{eq:y-residue-reconstruction}
\end{equation}
The identity extends meromorphically in the parameters after the residues are taken.
\item \parthead{Opposite rotations.} As $e\to0$ near $h=P$ the ordered terms tend to
$((1-T^{-1})B_h(m),(1-T)B_h(m))$. At $P$ their sum is $3B_P(m)=Z_P^{\mathcal K}(m)$ by Proposition~\ref{prop:det-insertion}.
\end{mathparts}
\end{prop}
\begin{proof}
\begin{mathparts}
\item Expanding the bulk quotient gives
\[
 Y_2=\sum_{s=\pm1} Z_s W^{\rm ord}_s-Z_1^2 F^{\rm def}_e(M+e)+Z_1^2-Z_2 .
\]
For generic rotations $\mu_\pm$ are distinct modulo periods and avoid $0,-2e$, the possible poles of the correction term. Thus only the $s$-summand contributes at $\mu_s$. For any $g$ holomorphic there,
\[
 \rho_s^{-1}\operatorname{Res}_{M=\mu_s}\!\big[g(M)Y_2(M)\,dM\big]=g(\mu_s)Z_s,\qquad
 \rho_s=\frac{\theta(-2e-2sh)\theta(-e+sh)}{\theta(-3e-sh)\theta'(0)}\ne0.
\]
For $g=1$, division by $\rho_s$ removes the defect factor and leaves $Z_s$, even at its zeros.
\item The nonconstant basis vectors of the row and column algebras have weights $e+h$ and $e-h$. Since $\mu_s+2e=-e-sh$, taking $g=1-x$ inserts $1-\mathcal D^{-1}$ at each fixed point, proving \eqref{eq:y-residue-reconstruction}.
\item Near $h=P$ the selected poles remain distinct as $e\to0$, with $\rho_s\to\theta(2sh)/\theta'(0)\ne0$ and $Z_s\to B_h(m)$. Now use $\zeta+\zeta^{-1}=-1$.\qedhere
\end{mathparts}
\end{proof}

\begin{rem}[Choice of lift and order of residues]
We take gauge residues at generic rotations, then residues in $M$, and only then set $e=0$. Keeping $e$ variable in \eqref{eq:y-residue-reconstruction} retains the rotation derivative $\Sigma_e(P)=-2\mathcal B_3$ of Remark~\ref{rem:branch-slopes}. Since $M\mapsto M+\tau$ changes $1-x(M)$ to $1-qx(M)$, the construction uses chosen lifts of the additional mass, consistent with Proposition~\ref{thm:descent}.
\end{rem}

At a regular $M$ the lower-winding subtraction generally removes the mass zero required in \S~\ref{sec:insertion}. Indeed, at $e=0$, $m=h=P$ both $Z_s$ vanish and $Z_1=1$, giving
\[
 \widehat Y_2(M)=0,\qquad Y_2(M)=1-F^{\rm def}_0(M).
\]
We therefore use $\widehat Y_2$ at fixed $M$.

\smallskip 
Geometrically, at $e=0$ the monomial of box $b=(i,j)$ has weight $a_b=(j-i)h$ and gauge pole $\phi_b=-a_b$ \cite[Eq.~(3.10)]{AKKS}. The numerator of $F_0^{\rm def}$ contributes $T,T^{-1}$ and the denominator subtracts two trivial characters. This gives the virtual class $L_M^{-1}\otimes\mathcal T^\vee\otimes(T+T^{-1}-2)$ on $\operatorname{Hilb}^k(\mathbb C^2)$, with $L_M$ of character $\xi_M$. Evenness allows dualization. Its rank and $c_1$ vanish and $\ch_2=k c_1(T)^2$, identifying $T$ with its equivariant line.

\smallskip 
Can we recover the same mass dependence without taking
residues in the defect mass? The following result shows
that a suitable fixed value of $M$ suffices. To ensure
that the defect denominators remain invertible modulo
two, we choose the exponentiated defect mass
$\xi_M=e^{2\pi iM}$ to be a unit whose reduction is
not a cube root of unity.
We also set $e=0$ and $h=P$, and let $\mathcal O'$ be the ring of
integers of a finite unramified extension of $\mathbb Q_2$
containing $\zeta$. Expand first in $q$ at the cusp and
then specialize $x=\xi_M\in(\mathcal O')^\times$ with
$\bar x\notin\mathbb F_4$.

\Needspace{9\baselineskip}
\begin{prop}[Recovery of the bulk mass expansion at fixed defect mass]\label{prop:ordinary-mass-germ}
If $\bar x\notin\mathbb F_4$, then
\[
 \widehat Y_2(M)=\mathcal U_{\rm ord}(M,q)Z_P^{\mathcal K}(m),\qquad
 \mathcal U_{\rm ord}(M,q)\in\mathcal O'[[q]]^\times .
\]
Since the unit is independent of the bulk mass $m$,
it cancels upon normalization, so that the expansion
about $m=P$ agrees with the normalized mass expansion
of Theorem~\ref{thm:integral},
$
 {\widehat Y_2}/{U[U]\widehat Y_2}=S.
$
 On the unit probe,
\[
 \frac{[U^2]\widehat Y_2}{[U]\widehat Y_2}=\alpha_{\mathcal K}=\frac{\mathbf E_1-\delta}{2\delta},
 \qquad [b_1]\Rtr(v_1^2v_2)=[q]\left(\frac{[U^2]\overline{\widehat Y_2}}{[U]\overline{\widehat Y_2}}\right).
\]
\end{prop}
\begin{proof}
The two contributions give $\widehat Y_2=B_P(m)C_{\rm ord}$. By antiperiodicity and $3P=1$,
\[
 C_{\rm ord}=F^{\rm def}_0(M)\bigl(F^{\rm def}_0(M+P)+F^{\rm def}_0(M-P)\bigr)
 =-\frac{b_M^3+c_M^3}{a_Mb_Mc_M},
\]
where $(a_M,b_M,c_M)=(\theta(M),\theta(M+P),\theta(M-P))$. The theta product gives
\[
 C_{\rm ord}(x;0)=\frac{2+5x+2x^2}{1+x+x^2},\qquad
 \overline{C_{\rm ord}(x;0)}=\frac{\bar x}{1+\bar x+\bar x^2}.
\]
Since $\mathbb F_4^\times=\langle\bar\zeta\rangle$, the hypothesis is equivalent to $x,1-x,1-x\zeta,1-x\zeta^{-1}$ being units. Hence the theta ratios are integral and the reduced constant term is nonzero. For example, take a primitive fifth root of unity in the unramified extension with residue field $\mathbb F_{16}$. By \eqref{eq:det-twist}, $\mathcal U_{\rm ord}=C_{\rm ord}/3$.The remaining identities follow from Theorem~\ref{thm:integral}(ii)--(iii).
\end{proof}

\subsection{Defect-pole cancellation and the full Wilson-surface index}
\label{sec:complete}
We use the pole prescription of \S~\ref{sec:residue} throughout. The additional gauge-holonomy poles cancel the poles in $M$ of \S~\ref{sec:y-residues}, allowing us to choose $M$ freely through winding two, here and in Theorem~\ref{thm:adjacent}. Expanding $\mathcal Z^{-1}=1-wZ_1+w^2(Z_1^2-Z_2)+O(w^3)$ gives
\[
 \mathcal W_2=C_2-Z_1C_1+Z_1^2-Z_2.
\]
We show that all its bulk-mass dependence lies in $Z_1C_1$.

\paragraph{Residue conventions.}
Write $F=F_e^{\rm def}$ as in \S~\ref{sec:y-residues} and put
\[
 Q(u)=\frac{\theta(u+m)\theta(u-m)}{\theta(u+e)\theta(u-e)},\qquad
 A=\frac{\theta'(0)\theta(2e)}{P_h(e)}.
\]
The D6 bulk and D4$'$ defect factors are $Q(\phi)$ and $F(\phi-M)$, respectively \cite[Eqs.~(3.8)--(3.9)]{AKKS}.\footnote{For the two-term character in \cite[Eqs.~(3.25)--(3.26)]{AKKS} we use the rescaled vacuum $L_{\rm qq}(M)=\theta(M)/\eta(\tau)$. Using $\theta(M-m)/\eta(\tau)$ in both terms would introduce a spurious pole at $M=m$ at winding one.}
Each eigenvalue carries the same normalization $A\operatorname{Res}$ and orientation in both sectors.\footnote{With $\Phi=2\pi i\phi$ we have $d\Phi/(2\pi i)=d\phi$. Since $\theta'(0)=2\pi\eta(\tau)^3$ and $P_h(e)=-\theta(\epsilon_1)\theta(\epsilon_2)$, the measure prefactor is $-A/(2\pi)$. A positive loop gives $-iA\operatorname{Res}$, so $w=-iw_{\rm raw}$. The character normalization below independently fixes $w=-\mathfrak n$.}
Here $\operatorname{Res}_a f$ denotes the residue of $f(u)\,du$ at $a$.

\begin{lem}[Cancellation of the defect-mass poles]\label{lem:complete-contour}
The full coefficients $C_1,C_2$ are independent of $M$ and satisfy
\begin{equation}\label{eq:complete-jk}
\begin{aligned}
 C_1=Z_1F(M+e)-Q(M+e)=\frac{P_m(h)}{P_h(e)},
 \qquad 
 C_2=\sum_{s=\pm1}Z_sW_s^{\rm ord}(M)-Z_1\frac{Q(M+e)}{F(M+3e)}.
\end{aligned}
\end{equation}
\end{lem}
\begin{proof}
\begin{mathparts}
\item \textup{Winding one.} At generic parameters the selected poles are $\phi=-e,M+e$. Both arguments have derivative $+1$, and
\[
 A\operatorname{Res}_{-e}Q=Z_1,\qquad A\operatorname{Res}_{e}F=-1.
\]
With $u=M+e$ the sum is $Z_1F(u)-Q(u)$. The simple poles of the two terms cancel at $e$ and by evenness at $-e$. The resulting holomorphic elliptic function is constant, so evaluation at $u=h$ gives the first line of \eqref{eq:complete-jk}.

At zero momentum sine subtraction gives $[q^0](C_1-Z_1)=-1$. Comparing $1-w+O(w^2)$ with the lowest-weight normalized character $1+\mathfrak n$ in \cite[Eq.~(3.18)]{AKKS} fixes $w=-\mathfrak n$.

\item \textup{Winding two.} Both orderings of the gauge eigenvalues contribute to the NS5 interaction at separation $d=\phi_2-\phi_1$, giving
\[
 V(d)=\frac{\theta(d)^2\theta(d+2e)\theta(d-2e)}
 {\prod_{\lambda,\nu=\pm1}\theta(d+\lambda e+\nu h)}
 =\frac1{F(d-e)F(d+e)}.
\]
Starting at $-e$, the diagram $s$ adds a pole at separation $d=-e-sh$. Taking the residue in $d$ gives
\[
 Z_s=\frac{AZ_1Q(-2e-sh)}{F(-2e-sh)F'(-sh)}
 =\frac{Z_1P_m(2e+sh)}{\theta(2sh)\theta(2e+2sh)},
\]
as in Lemma~\ref{prop:spatial-separation}. The defect multiplies this by $W_s^{\rm ord}(M)$. The mixed pair $(-e,M+e)$ occupies one ordinary and one defect pole \cite[Eq.~(3.12)]{AKKS}. Its contribution simplifies to
\[
 -Z_1F(M+e)Q(M+e)V(M+2e)=-Z_1Q(M+e)/F(M+3e).
\]
In each case permutations cancel $1/2!$, giving the second line of \eqref{eq:complete-jk}.

\item \textup{Cancellation.} At $M=\mu_s=-3e-sh$ the second factor of $W_s^{\rm ord}$ has argument $-e$. Since $A\operatorname{Res}_{-e}F=1$ by evenness,
\[
 \rho_s=\frac{F(-2e-sh)}{A},\qquad
 Z_s\rho_s=\frac{Z_1Q(-2e-sh)}{F'(-sh)}.
\]
This is the negative of the mixed residue at $\mu_s$. By Proposition~\ref{thm:y-residues} the only other possible pole of $W_s^{\rm ord}$ is at $M=0$. In the mixed term the zero of $1/F(M+3e)$ cancels the pole of $Q(M+e)$ at $M=-2e$. The only possible remaining pole of $C_2$ is simple at zero. Its residue must vanish since the sum of residues on the torus is zero. Hence $C_2$ is holomorphic and constant in $M$. The identities extend meromorphically.\qedhere
\end{mathparts}
\end{proof}

We resolve $Z_s/Z_1$ in the basis $Z_1,C_1$ with coefficients $-s\alpha_{\rm rot},\lambda_s$ and denote the factor left after bulk division by $\mathcal A$. Put $\alpha_{\rm rot}=\theta(2e)/\theta(2h)$ as in Lemma~\ref{prop:spatial-separation} and
\[
 \lambda_s=\frac{\theta(h+se)\theta(h+3se)} {\theta(2h)\theta(2h+2se)},\qquad
 \mathcal A(e,h)=\frac{\lambda_+-\lambda_-}{\alpha_{\rm rot}}-1-\lambda_+-\lambda_- .
\]
The quotient at $e=0$ is defined by continuation.

\begin{prop}[Factorization of the full winding-two coefficient]\label{prop:refined-factor}
\leavevmode
\begin{mathparts}
\item \parthead{Factorization.} Assuming completeness of the pole list in \cite[Eqs.~(3.10)--(3.13)]{AKKS}, at generic rotations we obtain
\begin{equation}\label{eq:refined-factor}
 C_2=-Z_1^2+\frac{\lambda_+-\lambda_-}{\alpha_{\rm rot}}\,Z_1 C_1,\qquad \mathcal W_2=\mathcal A(e,h)Z_1 C_1 .
\end{equation}
In particular $C_2(h,e,h)=-1$ and $\mathcal W_2(h,e,h)=0$.

\smallskip 
\item \parthead{First Fourier coefficient.} With $\chi(d)=d+d^{-1}$, $Y=e^{2\pi im}$,
$S_e=e^{2\pi i e}$ and $T=e^{2\pi ih}$, one has
\begin{equation}\label{eq:refined-one}
 \mathcal W_2=q\bigl(\chi(Y)-\chi(S_e)\bigr) \bigl(\chi(Y)-\chi(T)\bigr)(1+S_e^2+S_e^{-2})+O(q^2).
\end{equation}
\end{mathparts}
\end{prop}
\begin{proof}
After cancellation $Z_s/Z_1$, $Z_1$ and $C_1$ have the same theta transformation law in $m$. Their degree-two line bundle has two independent sections by Riemann--Roch. Since $(Z_1,C_1)$ takes the values $(1,0)$ and $(0,-1)$ at $m=h,e$, these sections form a basis. Evaluating $Z_s/Z_1$ there gives $-s\alpha_{\rm rot}$ and $-\lambda_s$, so
\[
 Z_s=-s\alpha_{\rm rot} Z_1^2+\lambda_s Z_1C_1.
\]
Independence of $M$ (Lemma~\ref{lem:complete-contour}) lets us set $M=h-e$. The zero $F(h)=0$ removes the $s=+1$ term and cancels the simple pole of the second factor for $s=-1$. Since
\[
 F'(h)\operatorname{Res}_{e}F=-1/\alpha_{\rm rot},\qquad 1/F(2e+h)=\lambda_+/\alpha_{\rm rot},\qquad Q(h)=-C_1,
\]
we obtain $C_2=(-Z_-+\lambda_+Z_1C_1)/\alpha_{\rm rot}$. Substitution and bulk division using $Z_2=Z_++Z_-$ give \eqref{eq:refined-factor}.

Up to a common factor, $\theta(u)=\sin(\pi u)(1-\chi(e^{2\pi iu})q+O(q^2))$. Writing $S_s=S_e^s$ and denoting constant terms by a subscript $0$, we find
\[
\begin{aligned}
 \lambda_{s,0}&=\frac{T(1-TS_s^3)}{S_s(1-T^2)(1+TS_s)},&
 \alpha_{\rm rot,0}&=\frac{T(1-S_e^2)}{S_e(1-T^2)},\\
 \frac{[q]\lambda_s}{\lambda_{s,0}}&=\chi(T^2)+\chi(T^2S_s^2)-\chi(TS_s)-\chi(TS_s^3),&
 \frac{[q]\alpha_{\rm rot}}{\alpha_{\rm rot,0}}&=\chi(T^2)-\chi(S_e^2).
\end{aligned}
\]
Substitution gives
\[
 \mathcal A_0=0,\qquad [q]\mathcal A=(\chi(T)-\chi(S_e))^2(1+S_e^2+S_e^{-2}).
\]
At $e=0,h=P$ this gives $[q]\mathcal A(0,P)=(-1-2)^2\cdot3=27$, the unit used in Proposition~\ref{prop:diagram-obstruction}. The sine ratios in $Z_1C_1$ cancel the squared factor, giving \eqref{eq:refined-one}. Since $w^2=\mathfrak n^2$, this agrees with the winding-two term of the normalized loop in \cite[Eq.~(2.30)]{AKKS}.
\end{proof}

Thus \eqref{eq:refined-factor} confines the mass dependence to $Z_1C_1$ at generic rotations. We compare the rotation character in \eqref{eq:refined-one} with the symmetric square in \S~\ref{sec:triplet}.

\subsection{Reconstruction of the marked curve and the Real transfer}
At opposite rotations the two winding-one indices have the same mass transformation law. Their ratio is elliptic, and comparing it at three translated masses detects three-torsion. We reconstruct the marked curve from this ratio and the determinant insertion from their product.

\begin{prop}[Reconstruction of the marked curve from winding one]\label{prop:full-flex}
Set $e=0$.
\begin{mathparts}
\item \parthead{Three-torsion.} For $2h\ne0$ on $C_\tau$, put
\[
 f_h(m)=\frac{C_1(m)}{Z_1(m)}=\frac{\theta(m+h)\theta(m-h)}{\theta(m)^2}.
\]
The product $f_h(m)f_h(m+h)f_h(m-h)$ is constant in the bulk mass $m$ precisely when $3h=0$.
\item \parthead{Marked Weierstrass model.} At $h=P=1/3$ write $f=f_P$ and use the product $\mathcal B_3$ of \S~\ref{sec:refined-line}. The marked embedding of Proposition~\ref{thm:flex-response} is
\begin{equation}\label{eq:complete-cubic}
 x=-{\tfrac19}\mathcal B_3^2 f(m),\qquad y={\tfrac1{27}}\mathcal B_3^3\frac{f(m)}{f(m-P)}
 \qquad\Longrightarrow\qquad y^2+\mathbf E_1xy+{\tfrac1{27}}\mathbf E_3 y=x^3 .
\end{equation}
It sends $P$ to $(0,0)$ and pulls the invariant differential back to $-2\sqrt3\,\pi\,dm$.
\item \parthead{Determinant insertion.} At $h=P$ we have
\[
 Z_1(m)C_1(m)=B_P(m),\qquad Z_P^{\mathcal K}(m)=3Z_1(m)C_1(m).
\]
\end{mathparts}
\end{prop}
\begin{proof}
\begin{mathparts}
\item By \eqref{eq:complete-jk} the ratio is $f_h$, and cancellation gives
\[
 \prod_{j=-1}^{1} f_h(m+jh)=
 \frac{\theta(m+2h)\theta(m-2h)}{\theta(m+h)\theta(m-h)}.
\]
Its divisor vanishes precisely when $\{\pm2h\}=\{\pm h\}$ as multisets, hence when $3h=0$. This detects the locus of Theorem~\ref{thm:two} using winding one alone.

\item At $P$ the product is one by antiperiodicity. The sum
\[
 d=\frac1{f(m)}+\frac1{f(m+P)}+\frac1{f(m-P)}
\]
is invariant under translation by $P$. Since $\operatorname{div}(f)=[P]+[-P]-2[0]$, its only possible poles lie at $0,\pm P$. At zero the simple poles cancel by evenness of $f$, so $d$ is constant. To obtain Weierstrass coordinates with poles of orders two and three, set $X_0=-f(m)$ and $Y_0=f(m)/f(m-P)$. The product and sum identities give
\[
 Y_0^2+dX_0Y_0+Y_0=X_0^3.
\]
These poles occur only at zero, so $1,X_0,Y_0$ span $H^0(C_\tau,\mathcal O(3[0]))$ and embed the curve with $P$ at $(0,0)$. Scaling as in \eqref{eq:complete-cubic} gives coefficients $a_1=d\mathcal B_3/3$ and $a_3=\mathcal B_3^3/27$. Since $f'(P)=\theta'(0)/\theta(P)=2\pi\mathcal B_3/\sqrt3$ by the theta product, the local parameter satisfies
\[
 -x/y=(3/\mathcal B_3)f(m-P)=-2\sqrt3\,\pi m+O(m^2).
\]
The scaling thus matches the differential of Proposition~\ref{thm:flex-response}. Uniqueness of the marked flex form \cite[Props.~3.1--3.2]{MR} and Proposition~\ref{thm:flex-response} now give $d=3\mathbf E_1/\mathcal B_3$ and $\mathcal B_3^3=\mathbf E_3$.

\item Substituting $Z_1=\theta(m)^2/\theta(P)^2$ and $C_1=P_m(P)/\theta(P)^2$ into the product gives $B_P$ by \eqref{eq:two-charge} and $\theta(2P)=\theta(P)$. Apply \eqref{eq:det-twist}.\qedhere
\end{mathparts}
\end{proof}
Part~(iii) factors the two-string index into winding-one observables, leaving open the corresponding relation between state spaces. Their first mass derivatives recover the two modular factors of $K_5$.

\begin{cor}[Reconstruction of $K_5$ from winding-one derivatives]\label{cor:winding-slopes}
At $e=0,h=P$ the first mass derivatives satisfy
\[
 \delta D_mZ_1(P)=\mathbf E_1,\qquad \delta D_mC_1(P)=\mathcal B_3,\qquad
 K_5=\bigl(\delta D_mZ_1(P)\bigr)^2\bigl(\delta D_mC_1(P)\bigr)^3.
\]
\end{cor}
\begin{proof}
Differentiation gives $D_mZ_1(P)=\theta'(P)/(\pi i\theta(P))$ and $D_mC_1(P)=\theta'(0)/(2\pi i\theta(P))$. Apply Propositions~\ref{thm:flex-response} and~\ref{prop:full-flex}(ii), using $\delta=i\sqrt3$ and $K_5=\mathbf E_1^2\mathbf E_3$.
\end{proof}
Corollary~\ref{cor:connected-slopes} gives the corresponding reconstruction from connected indices.

\begin{prop}[The Wilson-surface correction at three-torsion]\label{prop:full-slope}
Set $e=0,h=P$.
\begin{mathparts}
\item \parthead{Exact factorization.} After bulk division,
\begin{equation}\label{eq:complete-response}
 \mathcal W_2(m)=\mathcal R_W Z_P^{\mathcal K}(m),\qquad
 \mathcal R_W=\frac{\mathbf E_1}{\mathcal B_3}-1
 =9q\prod_{n\ge1}\left(\frac{1-q^{9n}}{1-q^n}\right)^3 .
\end{equation}
\item \parthead{First mass derivative.} At the mark,
\[
 D_m\mathcal W_2(P)=\frac{3}{\delta}(\mathbf E_1-\mathcal B_3)
 =\frac{27q}{\delta}\prod_{n\ge1}\frac{(1-q^{9n})^3}{1-q^{3n}}.
\]
\end{mathparts}
\end{prop}
\begin{proof}
Both diagrams contribute $Z_1C_1$, and \eqref{eq:complete-jk} gives $Q(M)=Z_1f(M)-C_1$. Applying the translated product identity to the second line of \eqref{eq:complete-jk} gives
\[
 C_2=-Z_1^2+Z_1C_1\left(\frac1{f(M)}+\frac1{f(M+P)}+\frac1{f(M-P)}\right)
 =-Z_1^2+dZ_1C_1.
\]
Since $Z_2=2Z_1C_1$, bulk division gives $\mathcal W_2=(d-1-2)Z_1C_1$. Thus the auxiliary cubic coefficient $d$ in Proposition~\ref{prop:full-flex}(ii) determines
\[
 \mathcal R_W={\tfrac13}(d-3)=\frac{\mathbf E_1}{\mathcal B_3}-1.
\]
Since $Z_1(P)=1$ and $C_1(P)=0$, Corollary~\ref{cor:winding-slopes} gives the derivative in (ii).

For the cubic theta identity see \cite[\S~2]{BBG}. In the sine expansion of $\theta$, the factor $2\cos((2j+1)\pi/3)-1$ vanishes unless $j=3k+1$. Hence
\[
 \mathbf E_1-\mathcal B_3=
 \frac{9q}{\prod_{n\ge1}(1-q^{3n})}
 \sum_{k\ge0}(-1)^k(2k+1)q^{9k(k+1)/2}.
\]
The Jacobi triple product evaluates the sum as $\prod_{n\ge1}(1-q^{9n})^3$, proving (ii). Dividing the difference by $\mathcal B_3$ gives \eqref{eq:complete-response}.
\end{proof}
The factor $\mathcal R_W=9q+O(q^2)$ is independent of $m$. Thus the indices share a normalized mass expansion, but the Wilson surface detects the transfer one momentum order later. Removing $q$ restores an invertible mass slope. Equation~\eqref{eq:complete-response} also determines the charge support in Theorem~\ref{thm:flavor-support} and the connected index in Proposition~\ref{prop:marked-distribution}(ii).

\begin{cor}[Recovery of the transfer coefficient at order $q^2$]\label{cor:wilson-shift}
At $h=P,e=0$ use $U=e^{2\pi i(m-P)}-1$. Then $\mathcal W_2/q\in U\mathcal O[[q,U]]$ has invertible linear coefficient in $U$.
On the unit probe one has
\begin{equation}\label{eq:wilson-shift}
 [b_1]\Rtr(v_1^2v_2)=\frac{[q^2U^2]\overline{\mathcal W}_2}{[qU]\overline{\mathcal W}_2}=1.
\end{equation}
\end{cor}
\begin{proof}
By \eqref{eq:complete-response}, $\mathcal R_W/q$ is a unit in $\mathcal O[[q]]$. Thus $\mathcal W_2/q$ has the normalized germ $S$ of Theorem~\ref{thm:integral}. Proposition~\ref{prop:full-slope}(ii) gives $[U]\mathcal W_2=(27q/\delta)(1+O(q^3))$, so $[q^2U]\mathcal W_2=0$. Since $[U^2]\mathcal W_2=\alpha_{\mathcal K}[U]\mathcal W_2$ and $[q]\alpha_{\mathcal K}=3/\delta$,
\[
 [qU]\mathcal W_2=27/\delta,\qquad [q^2U^2]\mathcal W_2=81/\delta^2=-27.
\]
Since $[q^2U]\mathcal W_2=0$, the denominator contributes no linear correction after removing $q$ in \eqref{eq:short-reading}. Reduction modulo two gives \eqref{eq:wilson-shift}.
\end{proof}

Table~\ref{tab:shift} compares the common normalized expansion with the distinct rotation derivatives.

\begin{table}[!hb]\centering\small\renewcommand{\arraystretch}{1.05}
\rowcolors{2}{tabshade}{white}
\begin{tabular}{lcc}\hline\noalign{\vskip 2pt}
\textbf{Quantity}&\textbf{Determinant insertion}&\textbf{Bulk-normalized Wilson index}\\\noalign{\vskip 1pt}\hline\noalign{\vskip 2pt}
Index & $Z_P^{\mathcal K}$ & $\mathcal W_2$\\
Relative factor & $1$ & $\mathcal R_W$\\
Leading Fourier order & $q^0$ & $q^1$\\
First mass derivative & $3\mathcal B_3/\delta$ & $3(\mathbf E_1-\mathcal B_3)/\delta$\\
Average-rotation derivative $\Sigma_e$ & $-2\mathcal B_3$ & $0$\\[3pt]
Normalized mass germ & $S$ & $S$\\
Normalized fifth logarithmic derivative & $K_5$ & $K_5$\\[3pt]
Integral normalization & Direct & After removing $q$\\
Momentum order detecting the transfer & Order $q$ & Order $q^2$\\\hline
\end{tabular}
\caption{\footnotesize Determinant and Wilson-surface indices at $e=0,h=P$. Derivatives at $m=P$ use the conventions of Remark~\ref{rem:branch-slopes}. The Wilson-surface rotation derivative follows from Proposition~\ref{prop:refined-factor}(i).}\label{tab:shift}
\end{table}

\subsection{The obstruction to integral fixed-point weights}
At opposite rotations \eqref{eq:complete-response} makes $\mathcal W_2$ a multiple of the determinant-inserted genus. Can we extend this relation to independent rotations using integral fixed-point weights? Even uniformly bounded powers of two in the denominators do not suffice. We determine all factors $g$ that allow such a realization.

\begin{prop}[Obstruction to integral fixed-point weights]\label{prop:diagram-obstruction}
Fix $h=P$ and use $\mathcal R=\mathcal O[[q,X_m-1,S_e-1]]$ and $\mathfrak a=(Z_R,Z_C)$ of Proposition~\ref{prop:contact-four}.
\begin{mathparts}
\item \parthead{Integral factorization.} We have $\mathcal W_2=q(X_m-1)u$ for some $u\in\mathcal R^\times$.

\smallskip 
\item \parthead{Fixed-point realization.} For $g\in\mathcal R$ there exist $f_R,f_C\in\mathcal R$ with $g\mathcal W_2=f_RZ_R+f_CZ_C$ if and only if
\begin{equation}\label{eq:diagram-colon}
g\in(\mathfrak a:\mathcal W_2):=\{r\in\mathcal R:r\mathcal W_2\in\mathfrak a\}=(X_m-S_e^2,1+S_e^2).
\end{equation}
Thus $1+S_e^2$ suffices, whereas no power of two does. In particular no such weights for $\mathcal W_2$ exist over $\mathcal R[1/2]$.
\end{mathparts}
\end{prop}
\begin{proof}
\leavevmode
\begin{mathparts}
\item By \eqref{eq:refined-factor},
\[
 \frac{\mathcal W_2}{q(X_m-1)}
 =\frac{\mathcal A(e,P)}q\,Z_1\frac{C_1}{X_m-1}.
\]
The last two factors are integral units by the theta products, with values $1,\sigma(P)$ at $X_m=S_e=1$. The same products give $\lambda_+(S_e)\in\mathcal O[[q,S_e-1]]$ and $\alpha_{\rm rot}/(S_e-S_e^{-1})$ a unit. The formal difference quotient shows that $S_e-S_e^{-1}$ divides $\lambda_+(S_e)-\lambda_+(S_e^{-1})=\lambda_+-\lambda_-$. Thus $\mathcal A$ is integral. Its constant Fourier term vanishes and $[q]\mathcal A(0,P)=27$ by Proposition~\ref{prop:refined-factor}, so $\mathcal A/q$ is a unit.
\item By \eqref{eq:diagram-ideal} and (i),
\[
 \begin{aligned}
 g\mathcal W_2\in\mathfrak a
 &\iff S_e^4-1\mid q(S_e^2-1)g(S_e^2,S_e)\\
 &\iff 1+S_e^2\mid g(S_e^2,S_e).
 \end{aligned}
\]
Indeed, after cancelling $S_e^2-1$, multiplication by $q$ is injective modulo $1+S_e^2$ by coefficientwise comparison. This proves \eqref{eq:diagram-colon}. If $2^j=(1+S_e^2)H$ with $j>0$, reduction modulo two forces $H$ to be divisible by two since $(S_e-1)^2$ is a nonzero divisor in $k[[q,S_e-1]]$. Iteration would make $1+S_e^2$ a unit. Clearing a common denominator proves the assertion over $\mathcal R[1/2]$.\qedhere
\end{mathparts}
\end{proof}

The class $[\mathcal W_2]\in\mathcal R/\mathfrak a$ measures the failure of integral realization. Its annihilator is the ideal in \eqref{eq:diagram-colon}, so
\[
 \mathcal R\cdot[\mathcal W_2]\cong
 \mathcal R/(X_m-S_e^2,1+S_e^2)\cong
 \mathcal O[[q,S_e-1]]/(1+S_e^2).
\]
In $\mathcal R[1/2]$ the powers of two in the denominators are uniformly bounded. In $\operatorname{Frac}(\mathcal O)[[q,X_m-1,S_e-1]]$ they may grow with the expansion order, so $1+S_e^2$ is invertible. The obstruction is already visible in the vanishing orders under the spatial twists of \S~\ref{sec:refined-line}.1.

\begin{cor}[Vanishing orders and the denominator of the fixed-point weights]\label{prop:surface-contact}
\leavevmode
\begin{mathparts}
\item \parthead{Characteristic-two obstruction.} In $B=\mathcal R/(2,\mathfrak a)\cong k[[q,\xi_e]]/(\xi_e^4)$, with $\xi_e=S_e-1$, the class
\[
 [\overline{\mathcal W}_2]=q\xi_e^2\bar u\ne0,\qquad
 \operatorname{Ann}_B([\overline{\mathcal W}_2])=(\xi_e^2)
\]
is square-zero. On either branch of \eqref{eq:branch-test} the reduced coefficient has order two in $\xi_\nu$, whereas integral fixed-point combinations have order at least four.
\item \parthead{Values at the intersection.} At $X_m=S_e=1$ the complex multiplier values are uniquely determined and satisfy
\[
 w_R=w_C={\tfrac32}\mathcal R_W={\tfrac{27}{2}}q+O(q^2).
\]
\item \parthead{Equal integral weights.} For some $v\in\mathcal R^\times$,
\[
 (1+S_e^2)\mathcal W_2=qvZ_2=qvZ_R+qvZ_C.
\]
Thus $\mathcal W_2/Z_2=qv/(1+S_e^2)$ in the fraction field of $\mathcal R$.
\end{mathparts}
\end{cor}
\begin{proof}
\leavevmode
\begin{mathparts}
\item In $B$, $X_m-1=S_e^2-1=\xi_e^2$. Thus $q\xi_e^2\bar u$ survives by Proposition~\ref{prop:diagram-obstruction}(i), but its square vanishes since $\xi_e^4=0$. Since $q$ is a nonzero divisor and $\bar u$ is a unit, the annihilator is $(\xi_e^2)$. On each branch $X_m=(1+\xi_\nu)^2$, so the order is two. The bound for integral combinations follows from Proposition~\ref{prop:contact-four}.
\item Proposition~\ref{prop:contact-four}(i) gives existence of local complex weights and uniqueness of their values. By Propositions~\ref{prop:refined-factor}(i) and~\ref{prop:full-slope}(ii), $\Sigma_e=0$ and $\Sigma_m=3\sigma(P)\mathcal R_W$. Remark~\ref{rem:branch-slopes} gives the stated values. Its divisibility criterion fails already at order $q$, since $[q]\mathcal R_W=9$ and $\sigma(P)$ is a unit.
\item By \eqref{eq:bare-refined-product}, $Z_2=(1+S_e^2)(X_m-1)v_0$ with $v_0\in\mathcal R^\times$. Indeed $\theta(4e)/\theta(2e)$ is $S_e+S_e^{-1}$ times a unit. After cancellation of common theta prefactors, the only remaining zero comes from $\theta(m-P)$ and contributes $X_m-1$, as in Lemma~\ref{thm:mass-interpolation}. Take $v=u/v_0$.\qedhere
\end{mathparts}
\end{proof}

For a concrete specialization take $X_m=-1,S_e=i$. Both diagrams vanish by Proposition~\ref{prop:contact-four}(ii), while \eqref{eq:refined-one} gives $[q]\mathcal W_2=-2$. This evaluation is defined in the completed $2$-adic extension containing $\zeta,i$ since $-2$ and $i-1$ are topologically nilpotent.

\paragraph{The spacetime correction.}
The obstruction leaves the recovery of $K_5$ from the normalized mass expansion intact. In fact, $\mathcal R_W$ also determines the modular image of the spacetime correction $3+4t$ in \S~\ref{sec:triplet}. Indeed $(1+\mathcal R_W)^3=\mathbf E_1^3/\mathbf E_3$ by Propositions~\ref{prop:full-flex}(ii) and~\ref{prop:full-slope}(i). With $F_0=\phi_{\rm wt}(-v_1^2v_2)$, Theorem~\ref{thm:exact-weight-five} gives
\begin{equation}\label{eq:surface-correction}
 \frac{F_0}{K_5}=\frac{4(1+\mathcal R_W)^3-1}{3},\qquad
 \phi_{\rm wt}(3+4t)=-\frac{K_5}{F_0}=\frac{3}{1-4(1+\mathcal R_W)^3}.
\end{equation}

\subsection{Momentum and \texorpdfstring{$U(1)_m$}{U(1)m}-charge support}
\label{sec:charge-momentum}

Which charges occur at each momentum in the Wilson-surface index? At $e=0,h=P$ write $\mathcal W_2=\sum_{N,\ell}c(N,\ell)q^NY^\ell$, with $Y=e^{2\pi im}$, momentum $N$ and $U(1)_m$-charge $\ell$. These are signed index coefficients, so a zero can reflect cancellation between states. The first two sectors detect the polarization sign and constrain microscopic models.

\begin{thm}[Exact momentum--charge support and quadratic mass identity]\label{thm:flavor-support}
\leavevmode
\begin{mathparts}
\item \parthead{Support and signs.} Put $d_\ell=\operatorname{dist}(\ell-2,4\mathbb Z)\in\{0,1,2\}$. Then
\begin{equation}\label{eq:flavor-support}
 N_{\min}(\ell)={\tfrac18}\bigl(4+\ell^2+3d_\ell^2\bigr),\qquad
 c(N,\ell)\ne0\iff N-N_{\min}(\ell)\in3\mathbb Z_{\ge0}.
\end{equation}
Every nonzero coefficient has sign $(-1)^\ell$ and is divisible by three, with
\[
 c\bigl(N_{\min}(\ell),\ell\bigr)=3(-1)^\ell\bigl(1+\mathbf 1_{4\mid\ell}\bigr).
\]
On the support $\ell^2\equiv2N-1\pmod3$. Thus $3\nmid N$, and $3\mid\ell$ exactly when $N\equiv2\pmod3$.
\item \parthead{First two momenta.} We have
\begin{equation}\label{eq:flavor-pair}
 [q]\mathcal W_2=3(Y^2+Y^{-2}-Y-Y^{-1}),\qquad
 [q^2]\mathcal W_2=3(1-Y^3)(1-Y^{-3}).
\end{equation}
Thus charges $\pm3$ first occur at momentum two, and by (i) the entire momentum-three coefficient vanishes.
\item \parthead{Quadratic mass identity.} For $U=Y/\zeta-1$, Proposition~\ref{prop:full-slope}(ii) gives $[U]\mathcal W_2\in q\mathcal O[[q^3]]$. Its square is therefore supported at momenta $2\bmod3$. Writing $\Pi_{2\bmod3}$ for projection onto these momenta, we have
\begin{equation}\label{eq:flavor-square}
 [U^2]\Pi_{2\bmod3}\mathcal W_2=\tfrac19\big([U]\mathcal W_2\big)^2 .
\end{equation}
\end{mathparts}
\end{thm}
\begin{proof}
\emph{Product formula.} Put $L(q)=\prod_{n\ge1}(1-q^n)$. By the Jacobi triple product,
\[
 J(Y,q)=L(q)\Theta(Y;q)=\sum_{k\in\mathbb Z}(-1)^kY^kq^{k(k-1)/2}.
\]
With $Y=\zeta y$ and $\mathcal P_3=L(q^3)/L(q)$, the theta product in the proof of Theorem~\ref{thm:integral} gives
$Z_P^{\mathcal K}={\tfrac13}Y^{-2}L(q)^3J(Y,q)J(Y^3,q^3)/L(q^3)^5$. Multiplying by $\mathcal R_W$ in \eqref{eq:complete-response} gives
\begin{equation}\label{eq:flavor-product}
 \mathcal W_2=3qY^{-2}\frac{L(q^9)^3}{L(q^3)^5} J(Y,q)J(Y^3,q^3).
\end{equation}

\emph{Support and signs.} The theta factors fix the charge. The oscillator factor $L(Q^3)^3/L(Q)^5$ with $Q=q^3$ adds multiples of three to the momentum and has strictly positive coefficients by its factors $(1+Q^n+Q^{2n})^3/(1-Q^n)^2$. For theta indices $k,r$ in \eqref{eq:flavor-product} and $d=k-r$,
\[
 \begin{aligned}
 N&=1+{\tfrac12}k(k-1)+{\tfrac32}r(r-1)+3j,&\ell&=k+3r-2,\qquad j\ge0,\\
 8N&=4+\ell^2+3d^2+24j,&d&\equiv\ell+2\pmod4.
 \end{aligned}
\]
At fixed charge the common sign $(-1)^{k+r}=(-1)^\ell$ prevents cancellation. The smallest absolute difference $|k-r|$ is $d_\ell$, and admissible squares differ by multiples of eight. Positivity now gives \eqref{eq:flavor-support}. At the minimum $j=0$ and the minimizing $d$ is unique except when $4\mid\ell$, when both $\pm2$ occur. This gives the initial coefficient and \eqref{eq:flavor-pair}. Shifting $(k,r)$ to $(k+1,r+1)$ gives the index-two elliptic law $c(N+\ell+2,\ell+4)=c(N,\ell)$.

\emph{Quadratic identity.} Since $N\equiv1+k(k-1)/2\pmod3$, the projection selects $k=3s-1$. Then $k(k-1)/2=1+9s(s-1)/2$, so
\[
 \Pi_{2\bmod3}\mathcal W_2=-3q^2Y^{-3}\frac{L(q^9)^3}{L(q^3)^5}J(Y^3,q^9)J(Y^3,q^3).
\]
As $J(Y^3,Q)=-3U L(Q)^3+O(U^2)$, the quadratic coefficient is $-27q^2 L(q^9)^6/L(q^3)^2$. Proposition~\ref{prop:full-slope}(ii) and $\delta^2=-3$ give \eqref{eq:flavor-square}.
\end{proof}

At $Y=\zeta(1+U)$, \eqref{eq:flavor-pair} gives $[qU]\mathcal W_2=27/\delta$ and $[q^2]\mathcal W_2=-27U^2+O(U^3)$, recovering Corollary~\ref{cor:wilson-shift} directly. Modulo two, squaring a series squares its coefficients and doubles its exponents. Thus \eqref{eq:flavor-square} gives for $j\ge0$
\[
 [q^{6j+2}U^2]\overline{\mathcal W}_2=\bigl([q^{3j+1}U]\overline{\mathcal W}_2\bigr)^2,\qquad
 [q^{6j+5}U^2]\overline{\mathcal W}_2=0.
\]
The unbounded charge support constrains microscopic realizations in Proposition~\ref{prop:charged-osc}. Can we recover the same index without an explicit defect? We turn to M-strings in adjacent intervals.

\setlength{\abovedisplayskip}{5.5pt plus 2pt minus 2pt}\setlength{\belowdisplayskip}{5.5pt plus 2pt minus 2pt}
\section{Connected M-string indices in adjacent intervals}\label{sec:adjacent}

Adding a third parallel M5-brane allows us to realize the Wilson-surface index through winding two by placing a single M-string in the neighboring interval. Under the pole prescriptions below, subtracting disconnected contributions amounts to dividing by the bulk index, and the first mass derivatives of the two connected indices at the mark recover $K_5$, its integral lift and the polarization sign.

\subsection{Wilson-surface indices from adjacent M-strings}
\begin{figure}[!htb]\centering
\begin{tikzpicture}[font=\footnotesize,line join=round]
\foreach \a/\leftcount/\rightcount/\tag/\charge in {0/2/0/a/{2,0},5.2/1/1/b/{1,1},10.4/2/1/c/{2,1}}{
\begin{scope}[shift={(\a,0)}]
\node[font=\small\bfseries] at (1.92,2.38) {(\tag) Charge $(\charge)$: $Z_{\charge}$};
\foreach \x/\j in {0/1,1.92/2,3.84/3}{
\path[draw=blueFig,fill=blueFig!9,line width=.6pt] (\x-.26,0)--++(.52,.34)--++(0,1.38)--++(-.52,-.34)--cycle;
\node at (\x,1.93) {M5$_{\j}$};}
\foreach \i in {1,...,\leftcount}{
\pgfmathsetmacro{\yy}{.72+(\i-(\leftcount+1)/2)*.56}
\path[draw=orangeFig!90,fill=orangeFig!17] (-.18,\yy)--++(.36,.235)--++(1.92,0)--++(-.36,-.235)--cycle;
\draw[orangeFig,line width=1.2pt] (-.18,\yy)--++(.36,.235) ;
\begin{scope}[shift={(1.74,\yy)}]
\fill[blueFig!20] (-.08,0)--(-.08,.235)--(.36,.235)--(0,0)--cycle;
\draw[blueFig,line width=.6pt] (-.08,-.04)--(-.08,.28);
\draw[hiddenMtwo] (0,0)--(.36,.235);
\end{scope}}
\ifnum\rightcount=1
\path[draw=orangeFig!90,fill=orangeFig!17] (1.74,{.25*\leftcount+.25})--++(.36,.235)--++(1.92,0)--++(-.36,-.235)--cycle;
\draw[orangeFig,line width=1.2pt] (1.74,{.25*\leftcount+.25})--++(.36,.235) ;
\begin{scope}[shift={(3.66,{.25*\leftcount+.25})}]
\fill[blueFig!20] (-.08,0)--(-.08,.235)--(.36,.235)--(0,0)--cycle;
\draw[blueFig,line width=.6pt] (-.08,-.04)--(-.08,.28);
\draw[hiddenMtwo] (0,0)--(.36,.235);
\end{scope}
\fi
\foreach \x/\j in {.96/1,2.88/2}{
\draw[quietFig,|<->|] (\x-.86,-.12)--(\x+.86,-.12);
\node at (\x,-.38) {$I_{\j}\ (w_{\j})$};}
\end{scope}}
\end{tikzpicture}
\caption{\footnotesize Two strings in $I_1$ (a) and one in each interval (b) give \eqref{eq:marked-chain}. In (c) two strings couple to a neighboring string, giving \eqref{eq:chain} after connected subtraction. Dots mark M2 boundaries behind M5 sheets.}\label{fig:chain}
\end{figure}
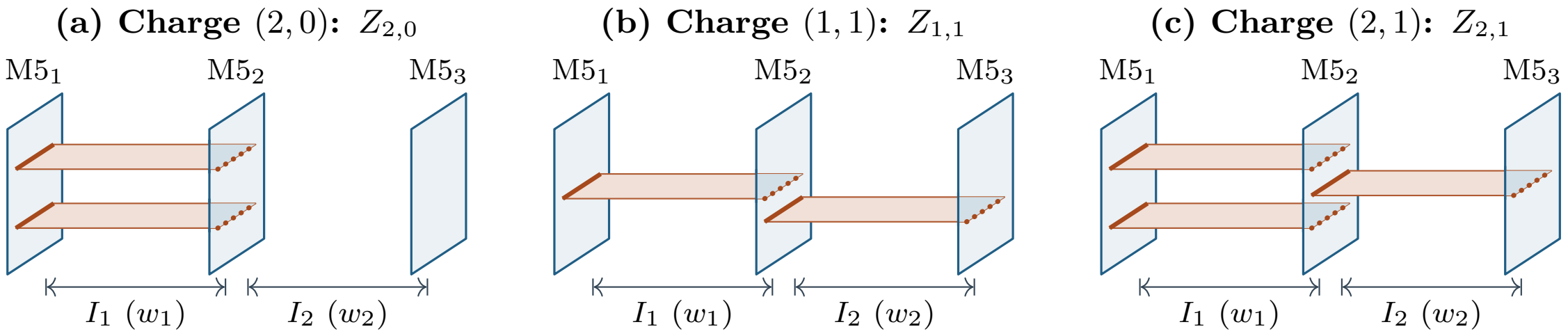

The three branes bound two successive intervals $I_1,I_2$ (Figure~\ref{fig:chain}). Suspended M2-branes give two species of M-strings coupled through the middle M5-brane \cite{AKKS,Mstrings,HIR}. Write $Z_{k,r}$ for the index with $k$ strings in $I_1$ and $r$ in $I_2$. Fixing $r=1$ gives a $U(k)\times U(1)$ quiver. The fields coupling the nodes contribute a one-loop determinant depending on the difference of their gauge holonomies.

The external D6--D4$'$ singlet factor $\theta(M-m)/\eta(\tau)$ removed in \S~\ref{sec:residue} is absent here. Set $Z_{0,0}=C_0=1$, $Z_{k,0}=Z_k$ and choose the signs of $w_1,w_2$ so that $Z_{1,0}=Z_{0,1}=Z_1=P_m(e)/P_h(e)$. To isolate contributions connected to the neighboring string, we divide out configurations supported entirely in $I_1$. Thus
\[
 \mathcal Z_{\rm adj}=\sum_{k,r\ge0}Z_{k,r}w_1^kw_2^r,\qquad
 \mathcal Z(w_1)=\mathcal Z_{\rm adj}(w_1,0),\qquad
 \sum_{k\ge0}\mathcal F_{k,1}w_1^k=\frac{[w_2]\mathcal Z_{\rm adj}}{\mathcal Z(w_1)}.
\]
A configuration contributing to $Z_{k,1}$ may contain strings in the first interval that are disconnected
from the neighboring string. Such contributions factor through the bulk partition function $\mathcal Z$.
Dividing by $\mathcal Z$ removes them and leaves the connected contribution $\mathcal F_{k,1}$. Since the
vacuum coefficient is $\mathcal Z(0)=1$, its formal inverse is obtained recursively without introducing
denominators.
Expanding $\mathcal Z_{\rm adj}=\mathcal Z+w_2\sum_k Z_{k,1}w_1^k+O(w_2^2)$ identifies the quotient with $[w_2]\log\mathcal Z_{\rm adj}$ over a $\mathbb Q$-algebra. At every charge $(k,1)$ the ordinary and plethystic logarithms agree whenever defined. This charge is primitive, so higher covers (Adams terms) involve $w_2^d$ with $d>1$ and cannot contribute.
In the positive Jeffrey--Kirwan chamber we use the adjacent Young-diagram poles of \cite[Eq.~(3.11)]{AKKS} and assume the complete Wilson-surface prescription of \S~\ref{sec:residue}. Use $F,Q$ from \S~\ref{sec:complete} and let $Z_\lambda$ denote the unweighted contribution of $\lambda$. Box $b=(i,j)$, $i,j\ge1$, has weight $a_b=(j-1)\epsilon_1+(i-1)\epsilon_2$, equal to $(j-i)h$ at $e=0$.

\begin{thm}[Fixed-charge and connected realizations of the Wilson-surface index]\label{thm:adjacent}
Under these pole prescriptions, the following identities hold for $k=0,1,2$.
\begin{mathparts}
\item \parthead{Fixed-point formula.} The full Wilson-surface coefficient is independent of $M$ and satisfies
\[
 C_k=\sum_{|\lambda|=k}Z_\lambda\prod_{b\in\lambda}F(m+a_b).
\]
\item \parthead{Fixed-charge realization.} A single string in the neighboring interval gives $Z_{k,1}=Z_1C_k$.
\item \parthead{Connected realization.} The corresponding connected coefficient satisfies
\begin{equation}\label{eq:chain}
 \mathcal F_{k,1}=Z_1\mathcal W_k,\qquad
 \mathcal W_k=[w_1^k]\frac{\mathcal C_{\rm surf}(w_1)}{\mathcal Z(w_1)} .
\end{equation}

\end{mathparts}
\end{thm}
\begin{proof}
\leavevmode
\begin{mathparts}
\item After singlet removal, set $M=m-e$ in the meromorphically continued coefficients of Lemma~\ref{lem:complete-contour} before taking $e=0$. Since $Q(m)=0$ and $F(m+2e)$ is generically finite and nonzero, \eqref{eq:complete-jk} gives
\[
 C_1=Z_1F(m),\qquad C_2=F(m)\sum_{s=\pm1}Z_sF(m+e+sh).
\]
The first box has weight zero and the second has weight $e+sh$. The empty diagram gives $C_0=1$.
\item At $\phi_b=-e-a_b$, $\psi=m-e$ \cite[Eq.~(3.11)]{AKKS} the inter-node and defect factors have the same argument. By oddness of $\theta$, \cite[Eq.~(3.10)]{AKKS} gives
\[
 d_b=\psi-\phi_b=M-\phi_b=m+a_b,\qquad
 \frac{\theta(d_b+h)\theta(-d_b+h)}{\theta(d_b-e)\theta(-d_b-e)}=F(m+a_b).
\]
These factors are generically regular. Including Weyl factors, the nodes contribute $Z_\lambda$ and the neighboring string's own index $Z_1$. Summing gives $Z_1C_k$ by (i), including $Z_{0,1}=Z_1$.
\item By (ii), $[w_2]\mathcal Z_{\rm adj}=Z_1\mathcal C_{\rm surf}(w_1)+O(w_1^3)$. Dividing by $\mathcal Z(w_1)$ and comparing coefficients gives \eqref{eq:chain}.\qedhere
\end{mathparts}
\end{proof}

\subsection{Integral reconstruction from connected indices}
At $e=0,h=P$ the theta product gives $Z_1(P)=1$, so division by $Z_1\in\mathcal O[[q,U]]^\times$ in \eqref{eq:chain} preserves integrality. Multiplying the defining series for the connected indices by $\mathcal Z(w_1)$ gives
\[
 \mathcal F_{0,1}=Z_1,\qquad
 \mathcal F_{k,1}=Z_{k,1}-\sum_{j=1}^k Z_j\mathcal F_{k-j,1}\qquad(k\ge1).
\]
Subtracting the $j$ strings confined to $I_1$ needs no division and commutes with reduction modulo two for integral inputs.
\begin{equation}\label{eq:connected-pair}
 \mathcal F_{1,1}= Z_{1,1}-Z_1^2,\qquad \mathcal F_{2,1}= Z_{2,1}-Z_1 Z_{1,1}+(Z_1^2-Z_2)Z_1 .
\end{equation}
Here $Z_1^2$ is the index of two isolated strings \cite[Eq.~(4.18)]{HIR}. We cancel theta factors before specialization.

\begin{prop}[Fixed and connected adjacent-interval indices]\label{prop:marked-distribution}
Assume the conventions and pole prescription of Theorem~\ref{thm:adjacent}. In (i)--(ii) set $e=0,h=P$ and $U=Y/\zeta-1$.
\begin{mathparts}
\item \parthead{Two strings.} The distributions in Figure~\ref{fig:chain} satisfy
\begin{equation}\label{eq:marked-chain}
 Z_{2,0}=2Z_{1,1},\qquad Z_P^{\mathcal K}=3Z_{1,1}=Z_{2,0}+Z_{1,1}.
\end{equation}
The insertion thus sums both indices. Modulo two only the split distribution survives, $\overline Z_P^{\mathcal K}=\overline Z_{1,1}$.
\item \parthead{Connected indices.} With $\mathcal R_W$ as in \eqref{eq:complete-response},
\[
 \mathcal F_{1,1}=Z_1(C_1-Z_1),\qquad
 \mathcal F_{2,1}=3\mathcal R_W Z_1 Z_{1,1}.
\]
Since $Z_{2,1}=-1+O(U^2)$, the first derivative comes entirely from subtracting lower-charge products,
\[
 \delta[U]Z_{2,1}=0,\qquad \delta[U]\mathcal F_{2,1}=3(\mathbf E_1-\mathcal B_3).
\]
\item \parthead{Marked curve.} For $e=0$, $2h\ne0$ on $C_\tau$, the coupled index divided by the isolated product gives $f_h=Z_{1,1}/Z_1^2$ with $\mathcal J_h=D_m\log f_h$. Its translated product detects three-torsion and $f_P$ recovers \eqref{eq:complete-cubic}.
\end{mathparts}
\end{prop}
\begin{proof}
At the mark, Theorem~\ref{thm:adjacent} and Proposition~\ref{prop:full-flex}(iii) give $Z_{1,1}=Z_1C_1=B_P$. Each unweighted diagram contributes $B_P$, giving \eqref{eq:marked-chain}. The germ $Z_{1,1}(P+u)=\tfrac13 W_{\mathcal K}(U)$ is integral by Theorem~\ref{thm:integral}, so reduction gives (i).

Equations~\eqref{eq:chain} and~\eqref{eq:complete-response} give the connected formulas. Substitution in \eqref{eq:connected-pair} yields
\[
 Z_{2,1}=3(1+\mathcal R_W)Z_1Z_{1,1}-Z_1^3.
\]
At $m=P$ the factors $Z_1,Z_{1,1}$ have values $1,0$ and scaled derivatives $\mathbf E_1,\mathcal B_3$ by Corollary~\ref{cor:winding-slopes}. By \eqref{eq:complete-response}, $\delta[U]Z_{2,1}=3((1+\mathcal R_W)\mathcal B_3-\mathbf E_1)=0$, giving (ii). For general $h$, $Z_{1,1}/Z_1^2=C_1/Z_1$ meromorphically. Apply Propositions~\ref{prop:mass-current} and~\ref{prop:full-flex} for (iii).
\end{proof}

\begin{table}[!htb]\centering\small\renewcommand{\arraystretch}{1.05}
\rowcolors{2}{tabshade}{white}
\begin{tabular}{lcll}\hline\noalign{\vskip 2pt}
\textbf{Index}&\textbf{Value at $P$}&\textbf{Scaled mass derivative $\delta[U]$}&\textbf{Fourier expansion}\\\noalign{\vskip 1pt}\hline\noalign{\vskip 2pt}
$Z_1$&$1$&$\mathbf E_1$&$1+6q+O(q^2)$\\
$Z_{1,1}$&$0$&$\mathcal B_3$&$1-3q+O(q^2)$\\
$Z_{2,0}$&$0$&$2\mathcal B_3$&$2-6q+O(q^2)$\\
$Z_{2,1}$&$-1$&$0$&$0$\\[2pt]\hline\noalign{\vskip 2pt}
$\mathcal F_{1,1}$&$-1$&$\mathcal B_3-2\mathbf E_1$&$-1-15q+O(q^2)$\\
$\mathcal F_{2,1}$&$0$&$3(\mathbf E_1-\mathcal B_3)$&$27q+O(q^4)$\\\hline
\end{tabular}
\caption{\footnotesize Fixed-charge and connected indices at $e=0,h=P$. The last column expands the scaled mass derivative at $m=P$ in momentum. At charge $(2,1)$ this derivative vanishes before connected subtraction.}\label{tab:adj-slopes}
\end{table}
We normalize the derivatives so the change of variables has determinant $-1$ and an integral inverse.
\begin{cor}[Integral reconstruction from connected mass derivatives]\label{cor:connected-slopes}
Under the hypotheses of Theorem~\ref{thm:adjacent}, set $e=0,h=P$.
\begin{mathparts}
\item \parthead{Unimodular inversion.} Put
\[
 S_{1,1}=-\delta[U]\mathcal F_{1,1},\qquad
 S_{2,1}={\tfrac13}\delta[U]\mathcal F_{2,1}.
\]
Then $\mathbf E_1=S_{1,1}-S_{2,1}$ and $\mathcal B_3=S_{1,1}-2S_{2,1}$.

\smallskip 
\item \parthead{Reconstruction of $K_5$.} By Theorem~\ref{thm:exact-weight-five}, the following formula determines $d_{\mathrm M}$ in the fixed Hirzebruch coordinate.
\begin{equation}\label{eq:connected-K5}
 K_5=(S_{1,1}-S_{2,1})^2(S_{1,1}-2S_{2,1})^3 .
\end{equation}
\item \parthead{Characteristic two.} Either scaled derivative recovers $\overline K_5$ and the first transfer coefficient on the unit probe,
\begin{equation}\label{eq:connected-transfer}
 \overline K_5=\overline S_{1,1}^{\,3}=(1+\overline S_{2,1})^3,\qquad [b_1]\Rtr(v_1^2v_2)=[q]\overline S_{1,1}=[q]\overline S_{2,1}=1 .
\end{equation}
\end{mathparts}
\end{cor}
\begin{proof}
The formula for $Z_{2,1}$ in the proof of Proposition~\ref{prop:marked-distribution} is integral since $Z_1,Z_{1,1}$ are integral and $\mathcal B_3$ is a unit. Thus \eqref{eq:connected-pair} gives integral connected germs. The derivatives in Table~\ref{tab:adj-slopes} give
\[
 \vcenter{\hbox{\scalebox{0.85}{$\begin{pmatrix} S_{1,1}\\ S_{2,1}\end{pmatrix}$}}}
 =\vcenter{\hbox{\scalebox{0.85}{$\begin{pmatrix}2&-1\\1&-1\end{pmatrix}$}}}
 \vcenter{\hbox{\scalebox{0.85}{$\begin{pmatrix}\mathbf E_1\\ \mathcal B_3\end{pmatrix}$}}}.
\]
The determinant is $-1$ and $1/3$ is a unit at two, so inversion avoids the division by two in Remark~\ref{rem:branch-slopes}. This gives (i) and hence \eqref{eq:connected-K5} by $K_5=\mathbf E_1^2\mathcal B_3^3$.

The Fourier expansion in \S~\ref{sec:character} gives $\overline{\mathbf E}_1=1$, so $\overline S_{1,1}=1+\overline S_{2,1}=\overline{\mathcal B}_3$. Thus the two scaled derivatives agree in every positive Fourier degree modulo two. Cubing $\overline S_{1,1}$ preserves its first Fourier coefficient since its constant term is one. Corollary~\ref{cor:response-transfer} now gives \eqref{eq:connected-transfer}.
\end{proof}

\vspace{-2mm} 
\paragraph{Normalization and the spacetime correction.}
A common mass-independent unit cancels in the ratio of the derivatives. Since $S_{1,1}(0)=1$ and $S_{2,1}(0)=0$, we have $r=S_{2,1}/S_{1,1}\in q\mathcal O[[q]]$. Corollary~\ref{cor:connected-slopes}(i) gives
\[
 1+\mathcal R_W=\frac{\mathbf E_1}{\mathcal B_3}=\frac{1-r}{1-2r},
 \qquad \mathcal R_W=\frac{r}{1-2r}.
\]
Thus $\overline{\mathcal R}_W=\bar r$. The ratio determines the modular image of $3+4t$ by \eqref{eq:surface-correction}, while absolute normalization recovers each modular factor. We next explain the geometric origin of $3$ and $4$.

\section{Geometric origin of the integral lift and microscopic constraints}
\label{sec:triplet}
\begingroup
\setlength{\abovedisplayskip}{3pt plus 1pt minus 1pt}
\setlength{\belowdisplayskip}{3pt plus 1pt minus 1pt}
\setlength{\belowdisplayshortskip}{2pt}

Where do the coefficients of $d_{\mathrm M}=3v_1^2v_2+4v_1^5$ in Theorem~\ref{thm:exact-weight-five} and Corollary~\ref{cor:connected-slopes} come from? A single Dolbeault family realizes them as the dimension and relative quadratic index of the $\mathrm{SU}(2)$ triplet. We then ask how momentum and charge further constrain a microscopic realization.

\subsection{The \texorpdfstring{$\mathrm{SU}(2)$}{SU(2)} triplet and the integral lift}
Recall from Theorem~\ref{thm:flag} that the fibers of $\pi:Y_A=\mathbb P(V_A)\to S_A^4$ parametrize lines $\ell$ in the instanton doublet. On the unit probe, $z_A=[V_A]-2$ removes the rank and retains the unit instanton charge. With $L=\ell^\vee=\mathcal D|_{Y_A}$, the condition $\det V_A=1$ gives
$T_\pi Y_A\simeq\operatorname{Hom}(\ell,\pi^*V_A/\ell)\simeq L^2$.
The three holomorphic sections of $\mathcal O(2)$ on each fiber transform as $\operatorname{Sym}^2\mathbf 2=\mathbf 3$, the complexified adjoint representation.

\smallskip 
The Dolbeault index is the difference of even and odd zero-mode bundles over $S_A^4$. As $H^0(\mathbb P^1,\mathcal O(-1))=H^1(\mathbb P^1,\mathcal O(-1))=0$, all $L^2+cL^{-1}$ ($c\in\Z$) have the same index. On a single fiber, $L$ has characters $d=T^{\pm1}$ at the two fixed flags (Remark~\ref{rem:single-fiber}). At $h=P$, $d=\zeta^{\pm1}$ gives $d^2+cd^{-1}=(1+c)d^{-1}$, so vanishing there selects $L^{-1}(L^3-1)$ within this family.

\begin{prop}[Family-index realization of the integral lift]\label{prop:triplet-comparison}
\leavevmode
\begin{mathparts}
\item \parthead{Family index.} For a rank-two ${\rm SU}(2)$ bundle on $S_A^4$ the vertical Dolbeault index is
\begin{equation}\label{eq:triplet-index}
 G_{\rm tr}:=\pi_!^K(L^2-L^{-1}) =[\operatorname{Sym}^2 V_A^\vee]=3+4z_A .
\end{equation}

\smallskip 
\item \parthead{Elliptic representatives.} On the unit probe, $1,z_A$ form a basis of $K^0(S_A^4)_{(2)}$. To compare with the worldsheet, we send the rank to the marked class~\eqref{eq:flag-push} and the reduced instanton component to the Bott evaluation of \S~\ref{sec:marked}. Define $\mathcal L$ by $\Z_{(2)}$-linearity in $E^0(C\times S_A^4)$ via
\[
 \mathcal L(1)={\mathcal{E}_A},\qquad
 \mathcal L(z_A)=-{\tfrac13}v_1^2c_2^E(x_A),\qquad x_A=(\mathcal L_C-1)z_A .
\]
Then $\mathcal L(G)=(n+\beta t){\mathcal{E}_A}$ for $G=n+\beta z_A$.

\smallskip 
\item \parthead{Coefficient isomorphism and rank parity.} Framed integration gives an additive isomorphism
\[
 \Phi_1\colon K^0(S_A^4)_{(2)}\xrightarrow{\ \cong\ }\mathcal H_{10},\qquad
 G\longmapsto\int_X\mathcal L(G)\,\overline{{\mathcal{E}_B}}=n v_1^2v_2+\beta v_1^5 .
\]
In the Hirzebruch coordinate of Remark~\ref{rem:flex-orientation},
\begin{equation}\label{eq:triplet-lift}
 \Phi_1(G_{\rm tr})=3v_1^2v_2+4v_1^5=(3+4t)v_1^2v_2=d_{\mathrm M}.
\end{equation}
Moreover, $[b_1]\Rtr(\Phi_1(G))=n\bmod 2$. Thus $\Psi_1(G)\in\mathcal I_{10}$ exactly when $G$ has even rank.
\end{mathparts}
\end{prop}
\begin{proof}
\begin{mathparts}
\item Only the quadrics $H^0(\mathbb P^1,\mathcal O(2))$ contribute. By self-duality, the trivial determinant and $z_A^2=0$,
\[
 [\operatorname{Sym}^2V_A^\vee]=[V_A^\vee]^2-[\Lambda^2 V_A^\vee]
 =[V_A]^2-1=(2+z_A)^2-1=3+4z_A .
\]
The doublet roots $\pm x$ give triplet roots $2x,0,-2x$, hence $c_2(\operatorname{Sym}^2V_A^\vee)=4c_2(V_A)$. Thus $3$ is the rank and the instanton charge ratio is the relative Dynkin index $I(\mathbf 3)/I(\mathbf 2)=2/(1/2)=4$.
\item The class $x_A$ in \eqref{eq:probe-charges} pulls back from $-\beta_6$. Reduced products vanish on $S^6$, so the Whitney formula gives additivity on integral multiples. The calculation in the proof of Theorem~\ref{thm:image} gives
\[
 -{\tfrac13}v_1^2c_2^E(x_A)=v_1^3c_1^E(\mathcal L_C)c_2^E(V_A)=t{\mathcal{E}_A}.
\]
\item The pairing in \S~\ref{sec:marked} sends ${\mathcal{E}_A},t{\mathcal{E}_A}$ to the basis $v_1^2v_2,v_1^5$ of $\mathcal H_{10}$, giving \eqref{eq:triplet-lift} by \eqref{eq:triplet-index}. These transfer to $b_1,b_2$ respectively by Corollary~\ref{cor:separation}, proving the parity criterion.\qedhere
\end{mathparts}
\end{proof}

The triplet's relative quadratic index gives the coefficient $4$. Its odd dimension gives the polarization sign $-1$ on the unit probe since $\Rtr(d_{\mathrm M})=3b_1+4b_2=b_1$. The flag rotation $T=e^{2\pi ih}$ and worldsheet refinement $S_e=e^{2\pi i e}$ give identical weight multiplicities in $T^2+1+T^{-2}$ and $S_e^2+1+S_e^{-2}$ in \eqref{eq:refined-one}. It would be interesting to 
work out their microscopic relation.

\smallskip 
The family index determines the integers $3,4$ independently of the elliptic coordinate. The marked
normalization and Bott evaluation identify the rank and reduced instanton components with $v_1^2v_2$
and $v_1^5$, respectively. This identification is
additive by construction. The assignment $z_A\mapsto t$
cannot preserve products, since $z_A^2=0$ whereas
$t^2\ne0$. Does the worldsheet determine this
identification uniquely, even after normalization?

\begin{cor}[Uniqueness of the normalized coefficient identification]\label{rem:calibration}
Let $\Phi\colon K^0(S_A^4)_{(2)}\to\mathcal H_{10}$ be $\Z_{(2)}$-linear with $\Phi(1)=v_1^2v_2$.
\begin{mathparts}
\item \parthead{Uniqueness from normalized Fourier coefficients.} If $\Phi(z_A)\in\Z_{(2)}v_1^5$ and $\Rtr\circ\Phi=\Rtr\circ\Phi_1$, then
\[
 \Phi(n+\beta z_A)=n v_1^2v_2+u\beta v_1^5,\qquad u\in\Z_{(2)}^\times .
\]
Among these maps, $\Phi_1$ alone gives the first Fourier coefficient $3$ after normalizing $\phi_{\rm wt}(\Phi(G_{\rm tr}))$ to constant term $1$.
\item \parthead{Uniqueness from the full modular form.} Without either extra hypothesis in (i), $\phi_{\rm wt}(\Phi(G_{\rm tr}))=K_5$ forces $\Phi=\Phi_1$.
\end{mathparts}
\end{cor}
\begin{proof}
\begin{mathparts}
\item Since $\Rtr(v_1^5)=b_2$ has order two,
agreement of the Real transfers is equivalent to
$u\equiv1\pmod2$. Thus the transfer leaves an ambiguity
by an odd unit. Put
\[
 d_u=\Phi(G_{\rm tr})=3v_1^2v_2+4u v_1^5.
\]
The constant term of $\phi_{\rm wt}(d_u)$ is
$a_u=4u-3$, a unit in $\Z_{(2)}$. If the first two
normalized Fourier coefficients are $(1,3)$,
Theorem~\ref{thm:exact-weight-five}(i) gives
\[
 \frac{d_u}{a_u}=d_{\mathrm M}
 =3v_1^2v_2+4v_1^5.
\]
Comparing the coefficients of $v_1^2v_2$ gives
$a_u=1$, hence $u=1$. Conversely, $\Phi_1$ gives $K_5$
by Proposition~\ref{prop:triplet-comparison}.

\item By Theorem~\ref{thm:exact-weight-five}(ii),
the equality of modular forms implies
$\Phi(G_{\rm tr})=d_{\mathrm M}$. Since
$G_{\rm tr}=3+4z_A$ and $\Phi(1)=v_1^2v_2$, we obtain
\[
 4\Phi(z_A)=4v_1^5.
\]
The module $\mathcal H_{10}$ is torsion-free, so
cancellation gives $\Phi(z_A)=v_1^5$ and hence
$\Phi=\Phi_1$.\qedhere
\end{mathparts}
\end{proof}

\smallskip
\noindent\emph{Sharpness.}
The restriction on the image of $z_A$ in Corollary~\ref{rem:calibration}(i) is essential.
Keep $\Phi(1)=v_1^2v_2$ and set
\[
 \Phi(z_A)=6v_1^2v_2+9v_1^5.
\]
Then $\Rtr\circ\Phi=\Rtr\circ\Phi_1$, while $\Phi(G_{\rm tr})=9d_{\mathrm M}$. Dividing by the
constant term $9$ recovers the entire modular form $K_5$, although $\Phi\ne\Phi_1$. Thus mixing the
reduced instanton component with the rank can leave even the complete normalized Fourier series
unchanged.

\subsection{Charge support and the obstruction to neutral oscillators}
Can neutral oscillators acting on ground states of uniformly bounded $U(1)_m$-charge reproduce the Wilson-surface index? The factorization~\eqref{eq:complete-response} gives a test complementary to Proposition~\ref{prop:diagram-obstruction}.

\begin{prop}[First occurrence of charged sectors at winding two]\label{prop:charged-osc}
At $e=0,h=P$, $q^NY^\ell$ records momentum $N$ and charge $\ell$. Write $N_{\min}(\ell)$ as in \eqref{eq:flavor-support} and $\operatorname{ord}_q$ for the first momentum with nonzero coefficient.
\begin{mathparts}
\item \parthead{First occurrence of each charge.} For every $\ell\in\Z$,
\[
 \operatorname{ord}_q\bigl([Y^\ell](Z_1C_1)\bigr)=N_{\min}(\ell)-1,\qquad
 [q^{N_{\min}(\ell)-1}Y^\ell](Z_1C_1)
 ={\tfrac19}(-1)^\ell\bigl(1+\mathbf 1_{4\mid\ell}\bigr).
\]
\item \parthead{Obstruction.} Suppose the ground-state Laurent polynomials carry all $Y$-dependence, including that of the bulk subtraction, and have uniformly bounded charge support. Then $U(1)_m$-neutral oscillator factors cannot reproduce $\mathcal W_2$.
\item \parthead{Winding-two bound.} The first violation of $|\ell|\le2$ occurs at momentum two. In the theta-product realization, both coefficients $[q^2Y^{\pm3}]\mathcal W_2=-3$ arise from the first oscillator correction to $Z_1C_1$.
\end{mathparts}
\end{prop}
\begin{proof}
By Proposition~\ref{prop:full-flex}(iii) and \eqref{eq:complete-response}, $\mathcal W_2=3\mathcal R_W Z_1C_1$. The neutral factor $3\mathcal R_W=27q+O(q^2)$ raises each initial momentum by one and multiplies its coefficient by $27$. Dividing the leading coefficient in Theorem~\ref{thm:flavor-support}(i) by $27$ gives (i). The resulting $1/9$ reflects normalization, so these coefficients need not count states.

Neutral oscillators multiply ground-state polynomials by series in $q$ alone, preserving their charge bound. Yet \eqref{eq:flavor-support} exhibits every integer charge, proving (ii).

The theta pair in the numerator of $Q$ in \S~\ref{sec:complete} has ground-state charges in $\{0,\pm1\}$, and the poles are independent of $m$. With one pair per eigenvalue, the ground-state bound at winding $k$ is $|\ell|\le k$. Windings and charges add, so the bound persists in products in the bulk subtraction. Equation~\eqref{eq:flavor-pair} gives the first violation at winding two. Indeed, $N_{\min}(\pm3)=2$, so (i) gives
\[
 [qY^{\pm3}](Z_1C_1)=-{\tfrac19},\qquad
 [q^2Y^{\pm3}]\mathcal W_2=27\bigl(-{\tfrac19}\bigr)=-3.\qedhere
\]
\end{proof}

Thus the factor $Z_1C_1$ accounts for the full range of $U(1)_m$-charges, while $3\mathcal R_W$ shifts the
first occurrence of each charge by one unit of momentum. Together with Proposition~\ref{prop:triplet-comparison}, this gives two complementary constraints on a microscopic
realization of the correspondence. The triplet family
index accounts for the integral coefficients $3$ and $4$,
while the momentum dependence of the worldsheet index
requires charged excitations whenever the ground-state
charges are uniformly bounded.

\paragraph{Outlook.}
It would be interesting to determine whether a local boundary operator can realize the correction $3+4t$ in \eqref{eq:surface-correction}. A microscopic construction could clarify the relation between the flag rotation and the refinement symmetry and explain the momentum--charge relation of Theorem~\ref{thm:flavor-support} through the factorization in Proposition~\ref{prop:charged-osc}. A further question is whether the Real transfer admits a tertiary-index interpretation. The level-three modular representative of the $f$-invariant of the framed toroidal corner has leading term $\tfrac12 q$ \cite[Eq.~(3.22)]{SatiFramedMBranes}. Such an interpretation would require a framed corner construction retaining the divisor--instanton data and respecting the divided-congruence indeterminacy \cite[\S~3.5]{SatiFramedCorners}. It would also be interesting to determine whether the Cohomotopy descriptions of M-brane charge quantization in \cite{BSSFlux,SSMf} retain the separate divisor and instanton data needed to overcome the obstruction of Theorem~\ref{thm:image}.

\endgroup
\vspace{-6pt}\section*{Statements and Declarations}
\addcontentsline{toc}{section}{Statements and Declarations}
\vspace{-2mm}
\paragraph{Acknowledgment and funding.} The author thanks Igor Kriz for enjoyable early collaboration \cite{KS,KSMod,KSIIB} and Matthew Ando and Jack Morava for subsequent discussions. The author's IgorFest lecture \cite{SatiIgorFest} provided an occasion to revisit these topics and to write the idea 
in this paper he has had for many years. The author acknowledges support by Tamkeen under the NYU Abu Dhabi
Research Institute grant CG008.
\vspace{-4mm}
\paragraph{Competing interests.}
The author declares no competing interests.
\vspace{-4mm}
\paragraph{Data availability.}
No datasets were generated.
\vspace{-4mm}
\paragraph{Use of generative AI.}
The author used ChatGPT (OpenAI) to assist in preparing diagrams, checking calculations and technical arguments, and editing the manuscript. The author assumes full responsibility for the content of this article.

\end{document}